\documentclass[11pt]{article}

\usepackage{fullpage}
\usepackage{amsmath,amssymb,amsthm}
\usepackage{graphicx}
\usepackage{xcolor}
\usepackage{hyperref}
\usepackage{tikz}
\usepackage{authblk}

\hypersetup{
    colorlinks=true,
    citecolor=blue,
    urlcolor=black,
    linkbordercolor={1 0 0}
}

\allowdisplaybreaks[1]

{
    \theoremstyle{plain}
    \newtheorem{theorem}{Theorem}
    \newtheorem{assumption}[theorem]{Assumption}
    \newtheorem{proposition}[theorem]{Proposition}
    \newtheorem{lemma}[theorem]{Lemma}

    \theoremstyle{definition}
    \newtheorem{definition}[theorem]{Definition}
}

\theoremstyle{remark}
\newtheorem{notation}[theorem]{Notation}

\numberwithin{equation}{section}
\numberwithin{theorem}{section}

\DeclareMathOperator{\range}{range}

\newcommand{\ket}[1]{|#1\rangle}
\newcommand{\bra}[1]{\langle #1|}
\newcommand{\inner}[2]{\langle #1 | #2 \rangle}

\newcommand{\Motz}{\mathcal M}

\title{All colored Motzkin chains are gapped for
any area weight \(t<1\)}
\date{}

\begin{document}

\author[1]{Fan Wang\thanks{wangf15@uci.edu}}
\affil[1]{Department of Computer Science, University of California,Irvine, USA}
\author[2]{Marius Lemm\thanks{marius.lemm@uni-tuebingen.de} }
\affil[2]{Department of Mathematics, University of T\"ubingen, 72076 T\"ubingen, Germany}

\maketitle

\begin{abstract}
    Andrei, Movassagh, and the second author proved that Motzkin spin-$1$ chains are gapped for any area weight $t<1$. This is the regime in which they satisfy an area law. Zhang-Ahmadain-Klich conjectured that the gap extends to all integer spin values $s\in\mathbb Z_+$. Here, we prove this conjecture. The combinatorial aspects of the proof are straightforward generalizations of the spin-$1$ case. The main new insight is that the convergence of the ratios of normalization factors, previously proved by an ad-hoc spin-$1$-based induction,  can be obtained by a quantitative Perron-Frobenius argument.
\end{abstract}

\tableofcontents

\section{Introduction}

In this paper, we study the spectral gap of so-called
Motzkin spin chains \cite{bravyi2012criticality,movassagh2016supercritical,zhang2017novel,levine2017gap,barbiero2017haldane,movassagh2017entanglement,movassagh2017entanglement,udagawa2017finite,sugino2018renyi,sugino2018area,dell2019long,alexander2019exact,tong2021shor,menon2024symmetries,hao2023exact,menon2026symmetries}, which are one-dimensional frustration-free spin chains with two parameters. Motzkin spin chains are closely related to Fredkin spin chains \cite{salberger2017entangled,salberger2017deformed,movassagh2016gap,zhang2017entropy} and possess higher-dimensional variants \cite{zhang2023coupled,zhang2024quantum,zhang2026sequential} . Motzkin chains were first introduced  in 2012 by Bravyi et al.\ \cite{bravyi2012criticality}. Movassagh-Shor \cite{movassagh2016supercritical} and Zhang-Ahmadain-Klich \cite{zhang2017novel} discovered that they display  ground state entanglement entropy larger than the log-correction for free fermions, which had previously been believed impossible for quantum matter (ground states of local Hamiltonians). 
Since then, Motzkin spin chains have risen in prominence from a toy model with curious entanglement behavior to presenting a new paradigmatic model of quantum matter, reflected by  experimental simulations \cite{mukherjee2026quantum} and proposed uses for quantum error-correction \cite{brandao2019quantum,movassagh2020constructing}. 

Motzkin spin chains, as introduced by Zhang-Ahmadain-Klich (ZAK) in \cite{zhang2017novel}, are equipped with two  parameters --- spin $s\in\mathbb Z_+$ and area weight $t>0$. ZAK studied the entanglement properties of these models in different parameter regimes. They rigorously established volume-law entanglement for $s\geq 2$ and $t>1$ and area-law entanglement for $s\geq 1$ and $t<1$. They conjectured that in the latter case, the models also exhibit a spectral gap above the ground state sector in line with \cite{HastingsAnAreaLaw,Arad2013arealawsubexponentialalgorithm}. 

We recall that the size of the spectral gap above the ground-state energy is one of the central quantities in the
analysis of quantum many-body systems. 
It plays a pivotal role in the description of quantum phase transitions as a uniformly positive gap in the thermodynamic limit is
associated with a stable quantum phase \cite{hastings2005quasiadiabatic,Bachmann}. A gap also has strong  consequences for the ground state complexity such as exponential clustering \cite{hastings2006spectral,nachtergaele2006lieb} and an area law for the entanglement entropy \cite{HastingsAnAreaLaw,Arad2013arealawsubexponentialalgorithm,anshu2022area}. 

For spin $s=1$, the ZAK gap conjecture \cite{zhang2017novel} was resolved in the paper \cite{andrei2022spin} by Andrei, Movassagh  and the second author for the case of $s=1$ and any $t<1$. The case $s\geq 2$ has remained open and we now resolve it here.

\subsection{Proof strategy and comparison to \cite{andrei2022spin}}
Our overall proof strategy follows the one in \cite{andrei2022spin}, with important differences that we point out below.

First, the Motzkin spin  chains come with a pair of boundary projectors, which are important for the ground state entanglement, but complicate the gap analysis. We remove these by an application of the projection lemma, meaning that we reduce the gap problem to one for open Motzkin chains. This step is simple and exactly as in \cite{andrei2022spin}.

The gap proof of the open Motzkin chains goes by verifying a finite-size criterion based on the Fannes-Nachtergaele-Werner angle lemma \cite{fannes1992finitely}, which was also used for AKLT gaps in \cite{abdul2020class,pomata2019aklt,pomata2020demonstrating}. For other finite-size criteria, see the works \cite{knabe1988energy,lemm2019spectral,lemm2019gapped,lemm2020finite,gosset2016local,lemm2019gaplessness,lemm2020existence,jauslin2022random,hunter2025two,rai2026hierarchy}. We recall the Fannes-Nachtergaele-Werner criterion in Section \ref{sec:finite_size_criterion}. An important aspect of its use in the Motzkin context, both here and in \cite{andrei2022spin}, is that the finite-size system that we apply it to depends on $t$ and its size diverges as $t\to 1$, where the gap closes. This indicates a fundamental limitation of numerical methods and shows the power of having the finite-system size as an additional parameter in analytic proofs.

Verifying a finite-size criterion always requires a good effective description of the finite-volume ground states. The ground states for any Motzkin spin chain are described by probabilistic objects: Motzkin walks with $s$ colors. However, a more computationally efficient description is needed to check the finite-size criterion. Such a description was achieved for $s=1$ in \cite{andrei2022spin} and its extension to $s>1$ constitutes the bulk of the paper here. 

The overarching strategy to analytically verify the finite-size criterion is as in \cite{andrei2022spin} and summarized in Section \ref{sec:colored_analytical_overview}: We split the paths into low-imbalance and high-imbalance cases. We treat these in Sections \ref{sec:colored_low_imbalance} and \ref{sec:colored_high_imbalance} respectively,  always based on the intuition that at low-$t$ paths ``want'' to have small area. The additional color degeneracy that arises here compared to \cite{andrei2022spin} does not present
a substantial obstacle. Roughly speaking, this is because for a subpath of length $n$, the degeneracy only enters polynomially, because one only modifies two path steps leading to $s\binom{n}{2}$, whereas the achieved area suppression is exponential $t^n$. As a consequence, the combinatorial considerations in \cite{andrei2022spin} extend to colors $s>1$, though, the details are quite cumbersome. Moreover,  there are a few additional cases related to color mismatches that newly  arise for $s>1$; see Section \ref{app:colored_improper_sector}.

However, the main roadblock to extending the $s=1$ result lies in Appendix A of \cite{andrei2022spin}, where a certain exponential convergence of ratios of normalization factors was proved. This convergence is essential in the main text in the low-imbalance approximation. The  proof in Appendix A of \cite{andrei2022spin} used an extremely cumbersome sequence of ad-hoc elementary inductions whose constants were motivated by  numerical calculations. Clearly, this approach was completely unfeasible for general $s>1$ and so any extension required a much more conceptual proof of this convergence. This is what is achieved in this paper, by mapping the convergence of normalization factors to a quantitative Perron-Frobenius gap. This is the content of Section \ref{app:colored_rank_one_normalization} and we consider this the core technical novelty of our paper.

Finally, we emphasize that this detailed understanding also allows to calculate many more properties. In \cite{andrei2022spin}, it was used to calculate the string order parameter whose positivity was numerically found by DMRG calculations \cite{barbiero2017haldane} and to answer an open question about the boundary-dependence of the gap scaling  in the gapless $t>1$ phase raised in \cite{zhang2017entropy}. Here, we focus fully on using the new ground state description to resolve the spectral gap problem for any $s\geq 2$, thereby confirming the ZAK conjecture \cite{zhang2017novel} completely. We expect that our ground state description can be used to identify higher-spin order parameters as suggested in \cite{barbiero2017haldane}.

\section{The colored Motzkin Hamiltonian and the open-chain reduction}
\label{sec:colored_open_reduction}

We define the area-weighted \(s\)-colored Motzkin Hamiltonian following
\cite{zhang2017novel} and characterize its open-chain ground space by the
ordered colors of the unbalanced steps. We then prove a uniform boundary
penalty on every unbalanced sector and use the projection lemma to reduce the
full-chain gap to the open-chain gap.

\subsection{The colored Motzkin Hamiltonian}
\label{subsec:colored_hamiltonian}

Fix an integer \(s\ge 1\) and an area weight \(t\in(0,1)\).  We write
\([s]=\{1,\dots,s\}\).

The local Hilbert space \(\mathcal H_j\) has orthonormal basis
\[
    \bigl\{
        \ket{0},\ket{u^1},\dots,\ket{u^s},
        \ket{d^1},\dots,\ket{d^s}
    \bigr\}.
\]
Here \(u^a\) and \(d^a\) denote an up-step and a down-step of color \(a\),
respectively. Thus the local space has dimension \(2s+1\).

To assign a height and area to an arbitrary colored word, we use the
minimal-height convention from the spin-one argument
\cite{andrei2022spin}. After forgetting the colors, a word
\(w=w_1\cdots w_n\) determines a height profile by assigning increments
\(+1,0,-1\) to \(u^a,0,d^a\), respectively. We translate this profile
vertically so that its minimum vertex height is zero. If
\(h_0,\ldots,h_n\) are the resulting vertex
heights, the area below the piecewise-linear walk is
\begin{equation}
\label{eq:colored_area_definition}
    A(w):=\sum_{j=1}^n\frac{h_{j-1}+h_j}{2}.
\end{equation}
For example, \(A(u^a0)=\frac12+1=\frac32\).  The translated walk touches
height zero at least once and never goes below zero.

For matching, an up-step starting at height \(h\) is
paired with the first later down-step that returns the walk to height \(h\).
A non-flat step is called balanced if it belongs to such a pair and unbalanced
otherwise.  Flat steps are always balanced.

\begin{figure}[t]
    \centering
    \includegraphics[width=0.78\textwidth]{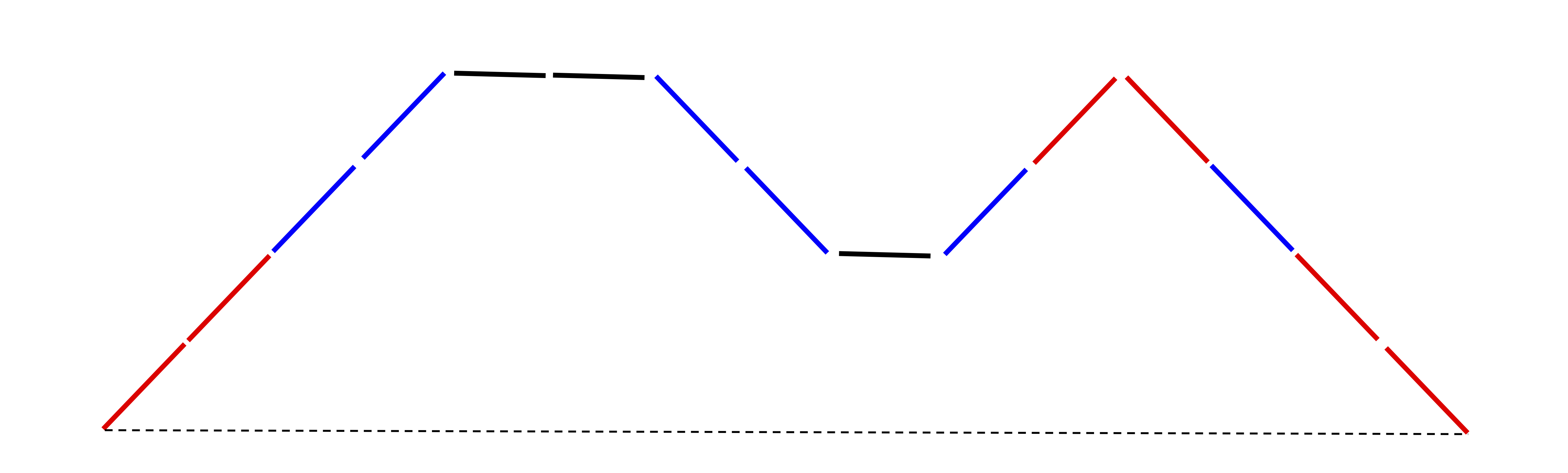}
 \caption{
    A properly colored balanced Motzkin walk.  The walk is drawn in the
    minimal-height convention, so its minimum height is zero.  Here color \(1\)
    is shown in \textcolor{red}{red} and color \(2\) is shown in
    \textcolor{blue}{blue}; each balanced up-step/down-step pair has the same
    color.
    }
    \label{fig:balanced_colored_walk}
\end{figure}

The coloring rule of \cite{zhang2017novel} requires every matched pair to have
a common color. A walk satisfying this rule is properly colored, and it is
balanced if all of its steps are balanced. Equivalently, in the minimal-height convention, it starts at height
zero and returns to height zero at the right endpoint.  Let
\(\Motz_n^{(s)}\) be the set of properly colored balanced Motzkin walks of
length \(n\).  See Figure~\ref{fig:balanced_colored_walk} for an example.

\begin{notation}[Area-weighted walk states]
\label{not:area_weighted_walk_states}
Let \(I\) be a finite interval and let \(Z\) be a set of colored words on
\(I\).  We write
\[
    \ket{Z}
    :=
    \sum_{w\in Z} t^{A(w)}\ket{w}_I
\]
for its unnormalized area-weighted state.  Here \(A(w)\) is computed using the
minimal-height convention on \(I\).  We denote its squared norm by
\[
    N(Z)
    :=
    \langle Z|Z\rangle
    =
    \sum_{w\in Z} t^{2A(w)}.
\]
When \(N(Z)>0\), we write
\[
    \ket{\widehat Z}
    :=
    \frac{\ket{Z}}{\sqrt{N(Z)}}
\]
for the normalized state.  Thus a hat on a set of colored words denotes the
normalized version of its area-weighted state.  When \(I=[1,n]\), we omit the
interval subscript on the computational-basis vectors.
\end{notation}

The open-chain Hamiltonian is
\[
    H_{n,\mathrm{open}}^{(s)}
    =
    \sum_{j=1}^{n-1} h_{j,j+1}^{(s)}(t),
\]
where the two-site interaction is
\[
\begin{aligned}
    h_{j,j+1}^{(s)}(t)
    =
    \sum_{a=1}^s \frac{1}{1+t^2}
    \bigg[
    &\left(
        t\ket{0u^a}-\ket{u^a0}
    \right)
    \left(
        t\bra{0u^a}-\bra{u^a0}
    \right)  \\
    &+
    \left(
        t\ket{d^a0}-\ket{0d^a}
    \right)
    \left(
        t\bra{d^a0}-\bra{0d^a}
    \right)  \\
    &+
    \left(
        t\ket{00}-\ket{u^a d^a}
    \right)
    \left(
        t\bra{00}-\bra{u^a d^a}
    \right)
    \bigg]_{j,j+1}  \\
    &+
    \sum_{\substack{a,b=1\\a\neq b}}^s
    \left(
        \ket{u^a d^b}\bra{u^a d^b}
    \right)_{j,j+1}.
\end{aligned}
\]
Here the subscript \(j,j+1\) means that the displayed two-site operator acts
on sites \(j\) and \(j+1\). The first three families of projectors correspond
to the spin-one local moves, applied separately to each color:
\begin{equation}
\label{eq:colored_weighted_moves}
    0u^a \leftrightarrow u^a0,
    \qquad
    d^a0 \leftrightarrow 0d^a,
    \qquad
    00 \leftrightarrow u^a d^a .
\end{equation}
Each of these moves changes the area by one.
For example, if
\[
    \psi=\sum_w \psi(w)\ket{w}
\]
is a zero-energy state, then the first term enforces
\[
    \psi(Lu^a0R)=t\,\psi(L0u^aR)
\]
for all left and right contexts \(L,R\). The other two move families give
similar weighted relations. The final family of projectors enforces the
coloring rule by penalizing mismatched peaks
\[
    u^a d^b,
    \qquad a\neq b.
\]

The full colored Motzkin Hamiltonian is obtained by adding boundary projectors
which forbid down-steps at the left endpoint and up-steps at the right endpoint:
\[
    H_n^{(s)}
    =
    H_{n,\mathrm{open}}^{(s)}
    +
    \Pi_{\mathrm{bdry}}^{(s)},
\]
where
\[
    \Pi_{\mathrm{bdry}}^{(s)}
    =
    \sum_{a=1}^s
    \left(\ket{d^a}\bra{d^a}\right)_1
    +
    \sum_{a=1}^s
    \left(\ket{u^a}\bra{u^a}\right)_n .
\]
As follows from Lemmas~\ref{lem:colored_open_ground_space} and
\ref{lem:colored_boundary_estimate}, the full Hamiltonian \(H_n^{(s)}\) is
frustration-free and has a unique zero-energy ground state.  In the notation
above, this state is
\[
    \ket{\widehat{\Motz}_n^{(s)}}
    =
    \frac{1}{\sqrt{N\!\left(\Motz_n^{(s)}\right)}}
    \sum_{w\in \Motz_n^{(s)}} t^{A(w)}\ket{w}.
\]

\subsection{Open-chain ground spaces}
\label{subsec:colored_open_ground_spaces}

Without the boundary projectors, \(H_{n,\mathrm{open}}^{(s)}\) admits ground
states supported on walks with unbalanced steps. The local moves preserve the
ordered colors of these steps, which label the open-chain ground-state
sectors.

\begin{figure}[t]
    \centering
    \includegraphics[width=0.78\textwidth]{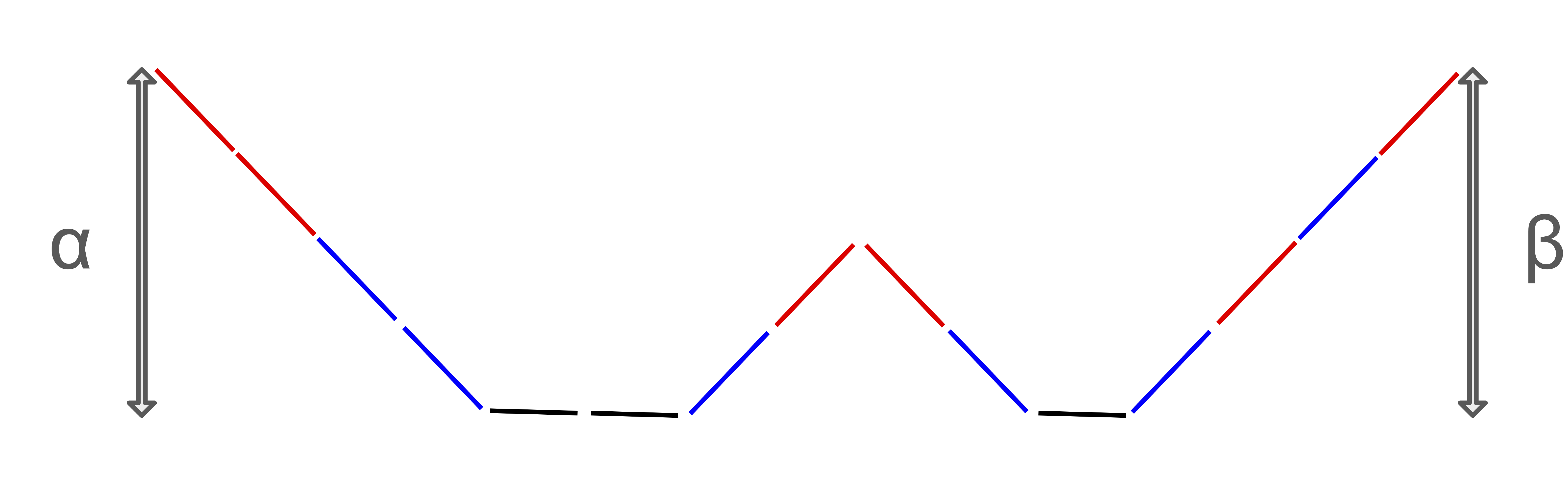}
    \caption{
    A properly colored open-chain walk in the sector with unbalanced color words
    \(\alpha=(1,1,2,2)\) and \(\beta=(2,1,2,1)\). Color \(1\) is shown in
    \textcolor{red}{red} and color \(2\) is shown in
    \textcolor{blue}{blue}. Between the unbalanced down- and up-steps are
    three flat steps and one properly colored balanced excursion.
    }
    \label{fig:colored_walk}
\end{figure}

We use the convention \([s]^0=\{\varnothing\}\).  Let
\[
    \alpha=(a_1,\dots,a_p)\in [s]^p,
    \qquad
    \beta=(b_1,\dots,b_q)\in [s]^q,
\]
with \(p+q\le n\).  The word \(\alpha\) records the colors of the unbalanced
down-steps, and the word \(\beta\) records the colors of the unbalanced
up-steps.  We define the representative word
\[
    g^n_{\alpha,\beta}
    =
    d^{a_1}\cdots d^{a_p}
    0^{n-p-q}
    u^{b_1}\cdots u^{b_q}.
\]
In the minimal-height convention, this representative starts at height \(p\),
descends to height zero, stays flat for \(n-p-q\) steps, and then rises to
height \(q\).  Figure~\ref{fig:colored_walk} shows an example of a properly colored
open-chain walk with unbalanced color data \((\alpha,\beta)\).

We use the underlying local moves in
\eqref{eq:colored_weighted_moves} to define equivalence classes: two colored
words are equivalent if they are connected by a sequence of these moves. The
weights do not enter this equivalence relation; they determine the relative
amplitudes within each class.

The moves preserve the ordered colors of both the unbalanced down-steps and
the unbalanced up-steps. Hence \((\alpha,\beta)\) is constant on each
equivalence class. For each pair \((\alpha,\beta)\), let
\[
    G^{(s),n}_{\alpha,\beta}
\]
be the equivalence class of \(g^n_{\alpha,\beta}\). As shown below, this class
consists exactly of the properly colored words whose unbalanced down-steps
have color word \(\alpha\) and whose unbalanced up-steps have color word
\(\beta\). Each such word has a unique
decomposition into balanced pieces separated by unbalanced steps:
\[
    w
    =
    m_0 d^{a_1} m_1 \cdots d^{a_p} m_p
    u^{b_1} m_{p+1} \cdots u^{b_q} m_{p+q},
\]
where each \(m_i\) is a properly colored balanced Motzkin word, possibly empty.

By Notation~\ref{not:area_weighted_walk_states},
\(\ket{G^{(s),n}_{\alpha,\beta}}\) denotes the corresponding unnormalized
area-weighted state, and
\(\ket{\widehat{G}^{(s),n}_{\alpha,\beta}}\) denotes its normalized version.
The balanced sector is
\[
    (\alpha,\beta)=(\varnothing,\varnothing).
\]
In this case
\[
    G^{(s),n}_{\varnothing,\varnothing}
    =
    \Motz_n^{(s)},
\]
and therefore
\[
    \ket{G^{(s),n}_{\varnothing,\varnothing}}
    =
    \ket{\Motz_n^{(s)}},
    \qquad
    \ket{\widehat{G}^{(s),n}_{\varnothing,\varnothing}}
    =
    \ket{\widehat{\Motz}_n^{(s)}}.
\]

The following lemma is the colored version of the open-chain ground-space
decomposition for the spin-one Motzkin chain in
\cite{andrei2022spin}. The local-move argument is unchanged; the ordered
color-word labels and projectors penalizing mismatched peaks are the new
ingredients.

\begin{lemma}[Open-chain ground-space decomposition]
\label{lem:colored_open_ground_space}
The open-chain ground space decomposes orthogonally as
\[
    \ker H_{n,\mathrm{open}}^{(s)}
    =
    \bigoplus_{\substack{\alpha,\beta\\ |\alpha|+|\beta|\le n}}
    \mathbb C\,\ket{G^{(s),n}_{\alpha,\beta}}.
\]
\end{lemma}

\begin{proof}

The projectors associated with the local moves in
\eqref{eq:colored_weighted_moves} have nonzero off-diagonal matrix elements
only between computational-basis words related by one of these moves.
The projectors penalizing mismatched peaks are diagonal in the computational
basis. Hence the subspace spanned by each equivalence class is invariant under
\(H_{n,\mathrm{open}}^{(s)}\), and we can determine the kernel one class at a
time. Fix \(G^{(s),n}_{\alpha,\beta}\), and let \(\psi\) be a
zero-energy vector supported on it. Since \(H_{n,\mathrm{open}}^{(s)}\) is a
sum of positive local terms, every local term annihilates \(\psi\). If two
words \(w,w'\) differ by one of the moves in
\eqref{eq:colored_weighted_moves}, their amplitudes therefore satisfy the
same linear relation as \(t^{A(w)}\) and \(t^{A(w')}\). Connectedness of the
class implies that the amplitudes are proportional to \(t^{A(w)}\).
Thus the only possible
zero-energy vector supported on this class is a scalar multiple of
\(\ket{G^{(s),n}_{\alpha,\beta}}\). Conversely, the area weights satisfy all
weighted local-move relations, and every projector penalizing a mismatched
peak annihilates \(\ket{G^{(s),n}_{\alpha,\beta}}\) because this state is
supported on properly colored words. Hence
\(\ket{G^{(s),n}_{\alpha,\beta}}\in
\ker H_{n,\mathrm{open}}^{(s)}\).

Every properly colored word with unbalanced-step color words
\((\alpha,\beta)\) belongs to this class.  Indeed, flattening innermost
matched pairs recursively and commuting the resulting flat steps past the
unbalanced steps reduces it to the representative
\(g^n_{\alpha,\beta}\); reversing those moves recovers the original word.

It remains to show that no improperly colored class contributes to the
kernel. Fix an improperly colored word and choose an innermost mismatched
pair. Every non-flat step strictly between its endpoints then belongs to a
correctly colored matched pair. Flatten these inner pairs successively using
\(u^c d^c\leftrightarrow00\), and commute the resulting flat steps away from
the two endpoints. The resulting word contains an adjacent peak
\(u^a d^b\) with \(a\ne b\), so the mismatch projector
\(\ket{u^a d^b}\bra{u^a d^b}\) forces the amplitude of this word to vanish.
The weighted local-move relations propagate this zero amplitude throughout the
equivalence class. Hence only properly colored classes contribute to the
kernel.

Finally, the unbalanced color words \(\alpha\) and \(\beta\) are invariant
under the local moves.  Distinct pairs \((\alpha,\beta)\) therefore have
disjoint computational-basis support, so the corresponding one-dimensional
ground-state subspaces are orthogonal.
\end{proof}

For fixed lengths \(|\alpha|=p\) and \(|\beta|=q\), the squared norm of
\(\ket{G^{(s),n}_{\alpha,\beta}}\) is independent of the particular colors in
\(\alpha\) and \(\beta\).  We therefore define
\[
    M^n_{p,q}
    :=
    N\!\left(G^{(s),n}_{\alpha,\beta}\right),
    \qquad |\alpha|=p,\ |\beta|=q.
\]
This is the colored version of the spin-one normalization factor: internal
balanced pairs may carry any of the \(s\) colors. Independence from the
particular color words follows from an area-preserving bijection between any
two sectors with the same lengths \(p,q\): replace the prescribed colors of
the unbalanced steps while leaving the color of every balanced matched pair
unchanged.

\subsection{The boundary estimate on the open-chain ground space}
\label{subsec:colored_boundary_estimate}

The next lemma shows that the boundary term gives a uniform penalty to
every unbalanced open-chain sector.

\begin{lemma}[Boundary estimate on open-chain ground states]
\label{lem:colored_boundary_estimate}
Let \(\Pi_{n,\mathrm{open}}^{(s)}\) be the orthogonal projection onto
\(\ker H_{n,\mathrm{open}}^{(s)}\), and let
\[
    \Pi_{\mathrm{bal}}
    =
    \ket{\widehat{G}^{(s),n}_{\varnothing,\varnothing}}
    \bra{\widehat{G}^{(s),n}_{\varnothing,\varnothing}}.
\]
Here \(\Pi_{\mathrm{bal}}\) is the projection onto the balanced open-chain
ground-state subspace. Then
\[
    \Pi_{n,\mathrm{open}}^{(s)}
    \Pi_{\mathrm{bdry}}^{(s)}
    \Pi_{n,\mathrm{open}}^{(s)}
    \ge
    (1-t^2)
    \bigl(
        \Pi_{n,\mathrm{open}}^{(s)}-\Pi_{\mathrm{bal}}
    \bigr).
\]
\end{lemma}

\begin{proof}
We adapt the boundary-penalty argument for the spin-one Motzkin chain from
\cite[Proposition~2.7]{andrei2022spin}. The same counting idea applies in each fixed color sector.
In the colored model, one must check that the distinguished-step map preserves
the ordered color words and that the color-summed boundary projector detects
the distinguished step.

Because \(\Pi_{\mathrm{bdry}}^{(s)}\) is diagonal in the computational basis
and distinct sectors have disjoint computational-basis support, its compression
to \(\ker H_{n,\mathrm{open}}^{(s)}\) has no matrix elements between distinct
sectors. Thus this compression is block diagonal with respect to the orthogonal
decomposition in Lemma~\ref{lem:colored_open_ground_space}:
\[
    \ker H_{n,\mathrm{open}}^{(s)}
    =
    \bigoplus_{\substack{\alpha,\beta\\ |\alpha|+|\beta|\le n}}
    \mathbb C\,\ket{G^{(s),n}_{\alpha,\beta}}.
\]
It annihilates the balanced sector
\[
    (\alpha,\beta)=(\varnothing,\varnothing).
\]
Therefore it is enough to prove a uniform lower bound in each unbalanced
sector.

Fix an unbalanced sector
\[
    (\alpha,\beta)\neq(\varnothing,\varnothing).
\]
Suppose first that
\[
    \alpha=(a_1,\dots,a_p)
\]
is nonempty. We distinguish the first unbalanced down-step \(d^{a_1}\).
Because the local moves preserve the ordered unbalanced color words, the
colors and relative order of all other unbalanced steps remain fixed within
the sector. The spin-one counting argument can therefore be applied to
\(d^{a_1}\), with the remaining unbalanced steps carried along.

Let \(B_{\alpha,\beta}\) be the sum of squared amplitudes of those words in
\(G^{(s),n}_{\alpha,\beta}\) whose first letter is \(d^{a_1}\).
Equivalently,
\[
    B_{\alpha,\beta}
    =
    \bra{G^{(s),n}_{\alpha,\beta}}
        \sum_{c=1}^s
        \left(\ket{d^c}\bra{d^c}\right)_1
    \ket{G^{(s),n}_{\alpha,\beta}} .
\]
The color-summed boundary projector detects \(d^{a_1}\), since the color of
the distinguished unbalanced step is fixed in this sector.

We claim that
\[
    N\!\left(G^{(s),n}_{\alpha,\beta}\right)
    \le
    \frac{1}{1-t^2} B_{\alpha,\beta}.
\]
For \(j\ge 1\), consider the subfamily of words for which the distinguished
unbalanced down-step \(d^{a_1}\) occurs at position \(j+1\).  Every such word
has a unique decomposition
\[
    w_L\,d^{a_1}\,w_R,
    \qquad |w_L|=j,
\]
where \(w_L\) is a properly colored balanced Motzkin word.  Define
\[
    w_L\,d^{a_1}\,w_R
    \longmapsto
    d^{a_1}\,w_Lw_R .
\]
The image lies in the same unbalanced sector and has first letter \(d^{a_1}\).
For fixed \(j\), this map is injective.  The remaining unbalanced steps, if
any, are contained in the right context \(w_R\) and are carried along
unchanged.

Moving \(d^{a_1}\) from position \(j+1\) to the first site lowers the height of
the entire prefix \(w_L\) by one, and hence lowers the area by \(j\).  Since
the amplitudes in \(\ket{G^{(s),n}_{\alpha,\beta}}\) are \(t^{A(w)}\), the
squared amplitude of a preimage is \(t^{2j}\) times that of its image.
Since the map is injective, the sum of squared amplitudes of this subfamily
is at most
\[
    t^{2j} B_{\alpha,\beta}.
\]
Summing over \(j\ge 1\), the contribution of all words whose distinguished
unbalanced down-step is not at the first site is at most
\[
    B_{\alpha,\beta}\sum_{j\ge 1}t^{2j}
    =
    \frac{t^2}{1-t^2}B_{\alpha,\beta}.
\]
Thus
\[
    N\!\left(G^{(s),n}_{\alpha,\beta}\right)
    \le
    B_{\alpha,\beta}
    +
    \frac{t^2}{1-t^2}B_{\alpha,\beta}
    =
    \frac{1}{1-t^2}B_{\alpha,\beta}.
\]
It follows that
\[
    \frac{
    \bra{G^{(s),n}_{\alpha,\beta}}
        \Pi_{\mathrm{bdry}}^{(s)}
    \ket{G^{(s),n}_{\alpha,\beta}}
    }{
    N\!\left(G^{(s),n}_{\alpha,\beta}\right)
    }
    \ge
    1-t^2 .
\]

If \(\alpha=\varnothing\), then \(\beta\neq\varnothing\). We distinguish the
last unbalanced up-step. The portion of a word to the right of this step is a
properly colored balanced Motzkin word. Moving the distinguished step across
this suffix to the right boundary leaves the remaining unbalanced steps
unchanged and lowers the area by the length of the suffix. The symmetric
injective map and geometric-series estimate, together with the right boundary
projector
\[
    \sum_{c=1}^s
    \left(\ket{u^c}\bra{u^c}\right)_n,
\]
therefore give the same lower bound \(1-t^2\).

Thus every unbalanced sector has boundary energy at least \(1-t^2\).  Since
the sectors are orthogonal and the compression of
\(\Pi_{\mathrm{bdry}}^{(s)}\) is block diagonal with respect to the sector
decomposition, the claimed operator inequality follows.
\end{proof}

\subsection{Reduction to the open-chain gap}
\label{subsec:colored_gap_reduction}

As in the spin-one case, we combine the boundary estimate with a uniform
open-chain gap. The two bounds control complementary subspaces: the
open-chain gap controls the orthogonal complement of the open-chain ground
space, while the boundary estimate controls the unbalanced part of its
kernel. The projection lemma then combines these bounds.

\begin{lemma}[Reduction of the full colored Hamiltonian to the open-chain gap]
\label{lem:colored_boundary_reduction}
Assume that the open-chain Hamiltonian has a uniform spectral gap: there is a
constant \(\gamma_0>0\), independent of \(n\), such that
\[
    H_{n,\mathrm{open}}^{(s)}
    \ge
    \gamma_0
    \bigl(I-\Pi_{n,\mathrm{open}}^{(s)}\bigr).
\]
Then the full colored Hamiltonian \(H_n^{(s)}\) has a uniform spectral gap
above its unique balanced ground state.  More precisely, there is a constant
\(\gamma>0\), independent of \(n\), such that
\[
    H_n^{(s)}
    \ge
    \gamma
    \left(
        I-
        \ket{\widehat{G}^{(s),n}_{\varnothing,\varnothing}}
        \bra{\widehat{G}^{(s),n}_{\varnothing,\varnothing}}
    \right).
\]
\end{lemma}

\begin{proof}
Set
\[
    \Pi_{\mathrm{open}}:=\Pi_{n,\mathrm{open}}^{(s)},
    \qquad
    \Pi_{\mathrm{bal}}
    :=
    \ket{\widehat{G}^{(s),n}_{\varnothing,\varnothing}}
    \bra{\widehat{G}^{(s),n}_{\varnothing,\varnothing}}.
\]
By Lemma~\ref{lem:colored_boundary_estimate},
\[
    \Pi_{\mathrm{open}}\Pi_{\mathrm{bdry}}^{(s)}\Pi_{\mathrm{open}}
    \ge
    (1-t^2)(\Pi_{\mathrm{open}}-\Pi_{\mathrm{bal}}).
\]
Thus the boundary term is uniformly positive on the unbalanced part of the
open-chain ground space.  Since the balanced vector is annihilated by both
\(H_{n,\mathrm{open}}^{(s)}\) and \(\Pi_{\mathrm{bdry}}^{(s)}\), it is the
unique zero-energy state of the full Hamiltonian.

To combine the boundary estimate with the open-chain gap, we work on
\(\Pi_{\mathrm{bal}}^\perp\) and apply the same projection-lemma argument as
in the spin-one case; see
\cite[Proof of Theorem~1.1]{andrei2022spin}. We recall it briefly.
For \(0<\varepsilon\le 1\), set
\[
    H_{n,\varepsilon}^{(s)}
    :=
    H_{n,\mathrm{open}}^{(s)}
    +
    \varepsilon\Pi_{\mathrm{bdry}}^{(s)} .
\]
Since \(H_n^{(s)}\ge H_{n,\varepsilon}^{(s)}\), it suffices to lower-bound
\(H_{n,\varepsilon}^{(s)}\). We apply the projection lemma on
\(\Pi_{\mathrm{bal}}^\perp\). On this subspace, the kernel of
\(H_{n,\mathrm{open}}^{(s)}\) is
\(\range(\Pi_{\mathrm{open}}-\Pi_{\mathrm{bal}})\). The open-chain gap
controls the orthogonal complement of this kernel:
\[
    H_{n,\mathrm{open}}^{(s)}
    \ge
    \gamma_0(I-\Pi_{\mathrm{open}}),
\]
whereas the boundary estimate controls the kernel itself:
\[
    (\Pi_{\mathrm{open}}-\Pi_{\mathrm{bal}})
    \Pi_{\mathrm{bdry}}^{(s)}
    (\Pi_{\mathrm{open}}-\Pi_{\mathrm{bal}})
    \ge
    (1-t^2)(\Pi_{\mathrm{open}}-\Pi_{\mathrm{bal}}).
\]

These are the two inputs to the projection lemma. Hence, for every
\(0<\varepsilon\|\Pi_{\mathrm{bdry}}^{(s)}\|<\gamma_0\),
\[
    H_{n,\varepsilon}^{(s)}
    \ge
    \left(
        \varepsilon(1-t^2)
        -
        \frac{
            \varepsilon^2\|\Pi_{\mathrm{bdry}}^{(s)}\|^2
        }{
            \gamma_0-\varepsilon\|\Pi_{\mathrm{bdry}}^{(s)}\|
        }
    \right)
    \Pi_{\mathrm{bal}}^\perp .
\]
At each endpoint, the sum over colors in
\(\Pi_{\mathrm{bdry}}^{(s)}\) is an orthogonal projection. Hence
\(\Pi_{\mathrm{bdry}}^{(s)}\) is the sum of two projections, and
\[
    \|\Pi_{\mathrm{bdry}}^{(s)}\|\le 2.
\]
We may therefore choose \(\varepsilon>0\), independent of \(n\), sufficiently
small so that the coefficient above is positive.  Thus there exists
\(\gamma>0\), independent of \(n\), such that
\[
    H_{n,\varepsilon}^{(s)}
    \ge
    \gamma \Pi_{\mathrm{bal}}^\perp .
\]
Since \(H_n^{(s)}\ge H_{n,\varepsilon}^{(s)}\), we conclude that
\[
    H_n^{(s)}
    \ge
    \gamma
    \left(
        I-
        \ket{\widehat{G}^{(s),n}_{\varnothing,\varnothing}}
        \bra{\widehat{G}^{(s),n}_{\varnothing,\varnothing}}
    \right).
\]
Thus the full colored Hamiltonian has a uniform spectral gap above its unique
balanced ground state.
\end{proof}

\section{The finite-size criterion}
\label{sec:finite_size_criterion}

We recall the finite-size criterion used to prove a uniform gap for the
colored open-chain Hamiltonian. The criterion applies to general
frustration-free nearest-neighbor chains; we use the formulation from \cite[Theorem~4.3]{andrei2022spin}.

\subsection{A finite-size criterion for open chains}
\label{subsec:finite_size_criterion_general}

Consider a frustration-free, translation-invariant, nearest-neighbor
Hamiltonian on an open chain,
\[
    H_{n,\mathrm{open}}
    =
    \sum_{i=1}^{n-1} h_{i,i+1},
\]
where each \(h_{i,i+1}\ge 0\) acts only on sites \(i,i+1\).  For an interval
\([a,b]\), let
\[
    \Pi_{[a,b]}
\]
denote the orthogonal projection onto the ground space of the Hamiltonian
restricted to that interval:
\[
    \range \Pi_{[a,b]}
    =
    \ker
    \left(
        \sum_{i=a}^{b-1} h_{i,i+1}
    \right).
\]
When an operator on a subinterval is used on a larger chain, we extend it by
the identity on the remaining sites and retain the same notation.

\begin{theorem}[Finite-size criterion]
\label{thm:finite_size_criterion}
Suppose that there exists an integer \(k\ge 1\) such that
\[
    \left\|
        \Pi_{[k+1,3k]}\Pi_{[1,2k]}
        -
        \Pi_{[1,3k]}
    \right\|
    <
    \frac12 .
\]
Then the open-chain Hamiltonians \(H_{n,\mathrm{open}}\) have a uniform
spectral gap.  That is, there exists a constant \(\gamma>0\), independent of
\(n\), such that
\[
    H_{n,\mathrm{open}}
    \ge
    \gamma\,(I-\Pi_{[1,n]})
\]
for all \(n\ge 2\).
\end{theorem}

For later use, define
\[
    E_k
    :=
    \Pi_{[1,2k]}-\Pi_{[1,3k]}.
\]
Frustration-freeness gives
\[
    \Pi_{[k+1,3k]}\Pi_{[1,3k]}
    =
    \Pi_{[1,3k]},
\]
and hence
\[
    \Pi_{[k+1,3k]}\Pi_{[1,2k]}-\Pi_{[1,3k]}
    =
    \Pi_{[k+1,3k]}E_k.
\]
Then the condition in Theorem~\ref{thm:finite_size_criterion} can be written as
\[
    \left\|
        \Pi_{[k+1,3k]}E_k
    \right\|
    <
    \frac12 .
\]
Thus, to prove a uniform gap for the colored open-chain Hamiltonian, it
suffices to prove this overlap bound for the corresponding colored Motzkin
ground-space projectors.

\subsection{Relations between colored Motzkin ground states on different subchains}
\label{subsec:colored_subchain_relations}

To compare the two overlapping projectors in the finite-size criterion, we
extend the open-chain sector notation to arbitrary subintervals. We follow
\cite[Subsection~4.2]{andrei2022spin}, replacing the imbalance labels by
ordered unbalanced color words.

\begin{notation}[Fixed parameters omitted from the notation]
\label{not:fixed_colored_parameters}
For the rest of the paper, fix an integer \(s\ge 1\) and an area
weight \(t\in(0,1)\).  We omit these fixed parameters from the notation
and write, for example,
\[
    h_{j,j+1}:=h_{j,j+1}^{(s)}(t),
    \qquad
    G^I_{\alpha,\beta}:=G^{(s),I}_{\alpha,\beta}.
\]
We use the same convention for all colored objects introduced below; in
particular, \(\Motz_n:=\Motz_n^{(s)}\).  Dependence of normalization factors,
constants, and error terms on \(s\) and \(t\) is understood.  We retain \(s\)
in expressions such as \([s]^r\) and \(s^r\), which specify the possible
color words or count them.
\end{notation}

Let \(I=[a,b]\) be an interval, and write
\[
    \mathcal H_I
    :=
    \bigotimes_{j=a}^{b}\mathcal H_j
\]
for its Hilbert space.  For color words
\[
    \alpha\in [s]^p,
    \qquad
    \beta\in [s]^q,
    \qquad
    p+q\le |I|,
\]
we denote by
\[
    G^{I}_{\alpha,\beta}
\]
the equivalence class of properly colored computational-basis walks on \(I\)
whose unbalanced down-steps have color word \(\alpha\), and whose unbalanced
up-steps have color word \(\beta\).  By
Notation~\ref{not:area_weighted_walk_states},
\(\ket{G^{I}_{\alpha,\beta}}\) and
\(\ket{\widehat{G}^{I}_{\alpha,\beta}}\) denote its unnormalized and
normalized area-weighted states, respectively.  We also write
\[
    \mathcal H^I_{\alpha,\beta}
    :=
    \operatorname{span}
    \bigl\{\ket w:w\in G^I_{\alpha,\beta}\bigr\}
    \subseteq\mathcal H_I
\]
for the local color-sector Hilbert space. Its ground-state normalization
factor is
\begin{equation}
\label{eq:colored_interval_normalization}
    M^I_{|\alpha|,|\beta|}
    :=
    N\!\left(G^{I}_{\alpha,\beta}\right)
    =\bigl\|\ket{G^I_{\alpha,\beta}}\bigr\|^2.
\end{equation}
This quantity depends only on \((|\alpha|,|\beta|)\): recoloring the
unbalanced steps from left to right gives an area-preserving bijection between
any two sectors with the same pair of lengths.
Distinct local color sectors are orthogonal because their
computational-basis supports are disjoint.

Let
\[
    H_I
    =
    \sum_{j=a}^{b-1} h_{j,j+1}
\]
be the colored open-chain Hamiltonian restricted to \(I\), and let
\(\Pi_I\) be the orthogonal projection onto \(\ker H_I\).  By
Lemma~\ref{lem:colored_open_ground_space}, applied on the interval \(I\),
\[
    \Pi_I
    =
    \sum_{\substack{\alpha,\beta\\ |\alpha|+|\beta|\le |I|}}
    \ket{\widehat{G}^{I}_{\alpha,\beta}}
    \bra{\widehat{G}^{I}_{\alpha,\beta}} .
\]
On the globally properly colored subspace, projecting onto the ground space of
a subinterval cannot change the color words of the unbalanced steps of the
larger walk.

\begin{proposition}[Sector diagonality of subchain projectors]
\label{prop:colored_sector_diagonal}
Let \(S\) be an interval and let \(I\subseteq S\) be a subinterval.  Suppose
\(\psi_{\alpha,\beta}\) is supported on
\(G^{S}_{\alpha,\beta}\), and
\(\chi_{\alpha',\beta'}\) is supported on
\(G^{S}_{\alpha',\beta'}\).  If
\[
    (\alpha,\beta)\neq(\alpha',\beta'),
\]
then
\[
    \bra{\chi_{\alpha',\beta'}}
        \Pi_I
    \ket{\psi_{\alpha,\beta}}
    =
    0 .
\]
\end{proposition}

\begin{proof}
The operator \(\Pi_I\) acts only on the sites in \(I\).  By the
ground-space decomposition on \(I\), it replaces the restriction of a walk to
\(I\) by a linear combination of walks in the same local equivalence class on
\(I\).  Hence every walk appearing in
\(\Pi_I\ket{\psi_{\alpha,\beta}}\) is obtained from a walk in
\(G^{S}_{\alpha,\beta}\) by local moves supported inside \(I\).
These moves are also valid local moves on the larger interval \(S\), and they
preserve the unbalanced color words.  Therefore
\(\Pi_I\ket{\psi_{\alpha,\beta}}\) is still supported on
\(G^{S}_{\alpha,\beta}\).  Since distinct equivalence classes
have disjoint computational-basis support, the claimed orthogonality follows.
\end{proof}

The Hilbert space also contains globally improperly colored computational-basis
walks, which do not belong to any sector \(G^S_{\alpha,\beta}\). We next record
how subchain projectors act on their span.

\begin{lemma}[Subchain projectors do not mix proper and improper colorings]
\label{lem:colored_proper_improper_reduction}
For an interval \(S\), let \(P^S_{\mathrm{prop}}\) be the diagonal projection
onto globally properly colored computational-basis walks on \(S\), and set
\(P^S_{\mathrm{imp}}:=\mathbf 1_{\mathcal H_S}-P^S_{\mathrm{prop}}\). If
\(I\subseteq S\), then
\[
    \Pi_I\bigl(\range P^S_{\mathrm{prop}}\bigr)
    \subseteq\range P^S_{\mathrm{prop}},
    \qquad
    \Pi_I\bigl(\range P^S_{\mathrm{imp}}\bigr)
    \subseteq\range P^S_{\mathrm{imp}}.
\]
Equivalently, \([\Pi_I,P^S_{\mathrm{prop}}]=0\).
\end{lemma}

\begin{proof}
Consider the matrix of \(\Pi_I\) in the computational basis.  For walks
\(w,w'\) on \(S\),
\[
    \bra{w'}\Pi_I\ket w
    =
    \mathbf 1_{\{w_{S\setminus I}=w'_{S\setminus I}\}}
    \sum_{\substack{\gamma,\delta\\
                    |\gamma|+|\delta|\le |I|}}
        \inner{w'_I}{\widehat G^I_{\gamma,\delta}}
        \inner{\widehat G^I_{\gamma,\delta}}{w_I}.
\]
Thus the matrix element can be nonzero only if \(w\) and \(w'\) agree
outside \(I\) and their restrictions to \(I\) belong to the same local color
sector. Such restrictions are related by the moves in
\eqref{eq:colored_weighted_moves}. Commuting a
non-flat step past a flat step preserves the order and pairing of the non-flat
steps, while \(00\leftrightarrow u^a d^a\) inserts or removes an adjacent
matched pair of one color.  Hence the full walks \(w,w'\) are either both
properly colored or both improperly colored.  If \(w_I\) is locally
improperly colored, all terms in the displayed sum vanish.

It follows that the two off-diagonal blocks are zero:
\[
    P^S_{\mathrm{prop}}\Pi_IP^S_{\mathrm{imp}}
    =P^S_{\mathrm{imp}}\Pi_IP^S_{\mathrm{prop}}=0.
\]
Therefore \(\Pi_I\) preserves both subspaces and commutes with
\(P^S_{\mathrm{prop}}\).
\end{proof}

Thus \(\Pi_I\) annihilates a walk whose restriction to \(I\) is improperly
colored. It need not annihilate a globally improper walk, because the mismatch
may cross the boundary of \(I\) or lie outside \(I\). In the latter cases the
subchain projection can be nonzero, but it remains in the globally improper
subspace.

For the finite-size criterion, recall that
\[
    E_k
    :=
    \Pi_{[1,2k]}-\Pi_{[1,3k]}.
\]
By Theorem~\ref{thm:finite_size_criterion}, it is enough to prove
\[
    \left\|
        \Pi_{[k+1,3k]}E_k
    \right\|
    <
    \frac12
\]
for some sufficiently large, fixed block length \(k\).
Lemma~\ref{lem:colored_proper_improper_reduction} first splits this problem
into globally proper and improper colorings.  On the proper subspace,
Proposition~\ref{prop:colored_sector_diagonal} gives a further orthogonal
decomposition by the color words of the unbalanced steps.  We keep the two
length-\(2k\) intervals explicit throughout the finite-size and
high-imbalance arguments.  The letters \(A,B,C\) are reserved for the unequal
three-block decomposition introduced in the low-imbalance analysis.

\subsection{Fixed-sector reduction}
\label{subsec:colored_fixed_sector_reduction}

We first reduce the properly colored part of the finite-size overlap to a
fixed global sector, as in the spin-one case. The improperly colored part is
not labelled by a pair \((\alpha,\beta)\) and is treated separately in
Proposition~\ref{prop:colored_improper_sector_estimate}.

On the length-\(3k\) interval, abbreviate
\[
    P_{\mathrm{prop}}:=P^{[1,3k]}_{\mathrm{prop}},
    \qquad
    P_{\mathrm{imp}}:=P^{[1,3k]}_{\mathrm{imp}}.
\]

For color words \(\alpha,\beta\) with
\(|\alpha|+|\beta|\le 3k\), let
\[
    \phi_{\alpha,\beta}
    \in
    \mathcal H^{[1,3k]}_{\alpha,\beta}
\]
be normalized.  Recall from
Subsection~\ref{subsec:colored_subchain_relations} that this color-sector
space is spanned by the properly colored computational-basis walks in
\(G^{[1,3k]}_{\alpha,\beta}\).  Thus \(\phi_{\alpha,\beta}\) has global
unbalanced color words \((\alpha,\beta)\).

Throughout, an empty supremum of nonnegative quantities is understood to be
zero.

\begin{proposition}[Reduction to fixed color sectors]
\label{prop:colored_fixed_sector_reduction}
One has
\[
    \left\|
        \Pi_{[k+1,3k]}E_kP_{\mathrm{prop}}
    \right\|^2
    =
    \sup_{\substack{\alpha,\beta\\ |\alpha|+|\beta|\le 3k}}
    \;
    \sup_{\substack{
        \phi_{\alpha,\beta}\in
        \mathcal H^{[1,3k]}_{\alpha,\beta}\cap\range E_k\\
        \|\phi_{\alpha,\beta}\|=1
    }}
    \bra{\phi_{\alpha,\beta}}
        \Pi_{[k+1,3k]}
    \ket{\phi_{\alpha,\beta}}.
\]
Equivalently,
\[
    \left\|
        \Pi_{[k+1,3k]}E_kP_{\mathrm{prop}}
    \right\|
    =
    \sup_{\substack{\alpha,\beta\\ |\alpha|+|\beta|\le 3k}}
    \;
    \sup_{\substack{
        \phi_{\alpha,\beta}\in
        \mathcal H^{[1,3k]}_{\alpha,\beta}\cap\range E_k\\
        \|\phi_{\alpha,\beta}\|=1
    }}
    \left\|
        \Pi_{[k+1,3k]}
        \phi_{\alpha,\beta}
    \right\|.
\]
Moreover,
\begin{equation}
\label{eq:colored_proper_improper_norm_split}
    \|\Pi_{[k+1,3k]}E_k\|
    =\max\bigl\{\|\Pi_{[k+1,3k]}E_kP_{\mathrm{prop}}\|,
                   \|\Pi_{[k+1,3k]}E_kP_{\mathrm{imp}}\|\bigr\}.
\end{equation}
\end{proposition}

\begin{proof}
By frustration freeness, every ground state on \([1,3k]\) lies in the ground
space on \([1,2k]\). Hence
\[
    \range \Pi_{[1,3k]}
    \subseteq
    \range \Pi_{[1,2k]}.
\]
Therefore
\[
    E_k=\Pi_{[1,2k]}-\Pi_{[1,3k]}
\]
is the orthogonal projection onto
\[
    \range \Pi_{[1,2k]}
    \cap
    \left(\range \Pi_{[1,3k]}\right)^\perp .
\]
Lemma~\ref{lem:colored_proper_improper_reduction} implies that \(E_k\)
commutes with \(P_{\mathrm{prop}}\).  Hence these are commuting orthogonal
projections, and \(E_kP_{\mathrm{prop}}\) is the orthogonal projection onto
\(\range E_k\cap\range P_{\mathrm{prop}}\).  It follows directly that
\[
    \left\|
        \Pi_{[k+1,3k]}E_kP_{\mathrm{prop}}
    \right\|^2
    =
    \sup_{\substack{
        \phi\in\range E_k\cap\range P_{\mathrm{prop}}\\
        \|\phi\|=1
    }}
    \bra{\phi}
        \Pi_{[k+1,3k]}
    \ket{\phi}.
\]

By Proposition~\ref{prop:colored_sector_diagonal}, the projector
\(\Pi_{[k+1,3k]}\) has no matrix elements between distinct global color
sectors on \([1,3k]\).  The same is true of \(E_k\), since both
\(\Pi_{[1,2k]}\) and \(\Pi_{[1,3k]}\) preserve the global color sector.
Therefore every normalized
\[
    \phi\in\range E_k\cap\range P_{\mathrm{prop}}
\]
has an orthogonal decomposition
\[
    \phi
    =
    \sum_{\alpha,\beta}
    a_{\alpha,\beta}
    \phi_{\alpha,\beta},
\]
where each nonzero \(\phi_{\alpha,\beta}\) is a normalized vector in
\[
    \mathcal H^{[1,3k]}_{\alpha,\beta}\cap\range E_k,
\]
and
\[
    \sum_{\alpha,\beta}
    |a_{\alpha,\beta}|^2
    =
    1.
\]
Since \(\Pi_{[k+1,3k]}\) has no matrix elements between distinct global color
sectors,
\[
    \bra{\phi}
        \Pi_{[k+1,3k]}
    \ket{\phi}
    =
    \sum_{\alpha,\beta}
    |a_{\alpha,\beta}|^2
    \bra{\phi_{\alpha,\beta}}
        \Pi_{[k+1,3k]}
    \ket{\phi_{\alpha,\beta}}.
\]
Thus
\[
    \bra{\phi}
        \Pi_{[k+1,3k]}
    \ket{\phi}
    \le
    \sup_{\substack{\alpha,\beta\\ |\alpha|+|\beta|\le 3k}}
    \;
    \sup_{\substack{
        \phi_{\alpha,\beta}\in
        \mathcal H^{[1,3k]}_{\alpha,\beta}\cap\range E_k\\
        \|\phi_{\alpha,\beta}\|=1
    }}
    \bra{\phi_{\alpha,\beta}}
        \Pi_{[k+1,3k]}
    \ket{\phi_{\alpha,\beta}}.
\]
Taking the supremum over all normalized
\(\phi\in\range E_k\cap\range P_{\mathrm{prop}}\) gives one inequality.

Conversely, every normalized
\[
    \phi_{\alpha,\beta}
    \in
    \mathcal H^{[1,3k]}_{\alpha,\beta}\cap\range E_k
\]
also lies in \(\range P_{\mathrm{prop}}\) and is
therefore included in the global supremum. Taking the supremum over these
vectors and then over the sectors gives the reverse inequality and proves the
first identity.
Finally, since \(\Pi_{[k+1,3k]}\) is an orthogonal projection,
\[
    \bra{\phi_{\alpha,\beta}}
        \Pi_{[k+1,3k]}
    \ket{\phi_{\alpha,\beta}}
    =
    \left\|
        \Pi_{[k+1,3k]}
        \phi_{\alpha,\beta}
    \right\|^2.
\]
Taking square roots gives the equivalent norm formulation.
Lemma~\ref{lem:colored_proper_improper_reduction} shows that both \(E_k\) and
\(\Pi_{[k+1,3k]}\) preserve the orthogonal decomposition
\[
    \mathcal H_{[1,3k]}
    =\range P_{\mathrm{prop}}\oplus\range P_{\mathrm{imp}}.
\]
Consequently, \(\Pi_{[k+1,3k]}E_k\) is block diagonal with respect to these
two subspaces.  The norm of a block-diagonal operator is the maximum of the
norms of its two blocks, which proves
\eqref{eq:colored_proper_improper_norm_split}.
\end{proof}

The improper block is negligible.

\begin{proposition}[Improper-color contribution]
\label{prop:colored_improper_sector_estimate}
For every fixed \(s\ge1\), \(t\in(0,1)\), and \(m\in\mathbb N\),
\[
    \lim_{k\to\infty}
    k^m\|\Pi_{[k+1,3k]}E_kP_{\mathrm{imp}}\|=0.
\]
\end{proposition}

The proof is given in Section~\ref{app:colored_improper_sector}. It bounds
the contribution of a color mismatch spanning the two nonoverlapping outer
\(k\)-site blocks and shows that this contribution is uniformly
superpolynomially small.

\section{Verifying the finite-size criterion: overview}
\label{sec:colored_analytical_overview}

We now control the proper block in
\eqref{eq:colored_proper_improper_norm_split}, equivalently the fixed-sector
supremum in Proposition~\ref{prop:colored_fixed_sector_reduction}. The estimate
must be uniform in the two color words of the unbalanced steps. The following
theorem is the colored version of the key asymptotic in the spin-one chain
\cite[Section~5]{andrei2022spin}.

\begin{theorem}[Proper-sector key asymptotic]
\label{thm:colored_key_asymptotic}
For every fixed integer \(s\ge 1\) and every \(t\in(0,1)\),
\[
    \lim_{k\to\infty}
    \left(
    \sup_{\substack{\alpha,\beta\\ |\alpha|+|\beta|\le 3k}}
    \;
    \sup_{\substack{
        \phi_{\alpha,\beta}\in
        \mathcal H^{[1,3k]}_{\alpha,\beta}\cap\range E_k\\
        \|\phi_{\alpha,\beta}\|=1
    }}
    \bra{\phi_{\alpha,\beta}}
        \Pi_{[k+1,3k]}
    \ket{\phi_{\alpha,\beta}}
    \right)
    =
    0.
\]
\end{theorem}

Our main result is a uniform spectral gap for the full colored chain.

\begin{theorem}[Main result: uniform spectral gap]
\label{thm:colored_uniform_gap}
For every fixed integer \(s\ge 1\) and every \(t\in(0,1)\), there is a
constant \(\gamma=\gamma(s,t)>0\), independent of \(n\), such that
\[
    H_n
    \ge
    \gamma
    \left(
        I-
        \ket{\widehat{\Motz}_n}
        \bra{\widehat{\Motz}_n}
    \right)
\]
for every \(n\ge 2\).
\end{theorem}

\begin{proof}
Propositions~\ref{prop:colored_fixed_sector_reduction} and
\ref{prop:colored_improper_sector_estimate}, together with
Theorem~\ref{thm:colored_key_asymptotic}, give
\[
    \lim_{k\to\infty}
    \left\|
        \Pi_{[k+1,3k]}E_k
    \right\|
    =
    0.
\]
We may therefore choose \(k_0=k_0(s,t)\) sufficiently large that
\[
    \left\|
        \Pi_{[k_0+1,3k_0]}E_{k_0}
    \right\|
    <
    \frac12.
\]
Theorem~\ref{thm:finite_size_criterion} then gives a spectral gap for
\(H_{n,\mathrm{open}}\) that is uniform in \(n\).  Applying
Lemma~\ref{lem:colored_boundary_reduction} yields the stated lower bound for
the full colored Hamiltonian.
\end{proof}

We now prove the proper-sector estimate in
Theorem~\ref{thm:colored_key_asymptotic}. We follow the geometry of the
spin-one proof. All bounds are uniform in the ordered color words, and we
track the normalization factors explicitly.

\paragraph{Proof strategy for
Theorem~\ref{thm:colored_key_asymptotic}.}
Since \(E_k\) is the orthogonal projection onto
\[
    \range \Pi_{[1,2k]}
    \cap
    \left(\range \Pi_{[1,3k]}\right)^\perp,
\]
every proper-sector vector occurring in the key asymptotic satisfies
\[
    \Pi_{[1,2k]}
    \phi_{\alpha,\beta}
    =
    \phi_{\alpha,\beta},
    \qquad
    \Pi_{[1,3k]}
    \phi_{\alpha,\beta}
    =
    0.
\]
Thus the quantity to be bounded is the weight of
\(\phi_{\alpha,\beta}\) in the ground space on \([k+1,3k]\). This vector is
a ground state on \([1,2k]\) but is orthogonal to the ground space on
\([1,3k]\). The goal is to show that this weight vanishes uniformly over the
global color sector.

The colored model creates two new issues.  First, the open-chain ground space
has dimension
\[
    \dim\ker H_{n,\mathrm{open}}
    =
    \sum_{\substack{p,q\ge 0\\p+q\le n}}s^{p+q}
    =
    \sum_{m=0}^n (m+1)s^m,
\]
which is exponential in \(n\) when \(s>1\).  All estimates must therefore be
uniform in \((\alpha,\beta)\).  Second, each cut carries an ordered interface
color word. We use the orthogonality of the local sectors labeled by these words
to avoid summing their error bounds.

The proof follows the same high- and low-imbalance decomposition as in the
spin-one case. In both regimes, we replace the ground states and their
ground-space projectors by simpler approximations whose errors vanish
uniformly as \(k\to\infty\).

Fix a constant \(c>0\), to be chosen sufficiently small when the
approximations are applied. The high-imbalance analysis treats the regimes
\[
    |\alpha|>(1+c/2)k
    \qquad\text{or}\qquad
    |\beta|>(1+c/2)k.
\]
There the area weight concentrates the excess unbalanced steps near the
corresponding boundary. The ground states in each fixed sector can then be
approximated by product states. These also give approximations to the
ground-space projectors.

The low-imbalance analysis treats the overlapping regime
\[
    |\alpha|,|\beta|<(1+c)k.
\]
There we split \([1,3k]\) into two equal outer blocks and a shorter middle
block, and decompose at both cuts into orthogonal color sectors.
We replace each ground state and projector by a simpler approximation.
Global orthogonality bounds the contribution from the approximants, and
uniform approximation estimates control the errors. The high- and
low-imbalance regimes overlap and therefore cover every sector.

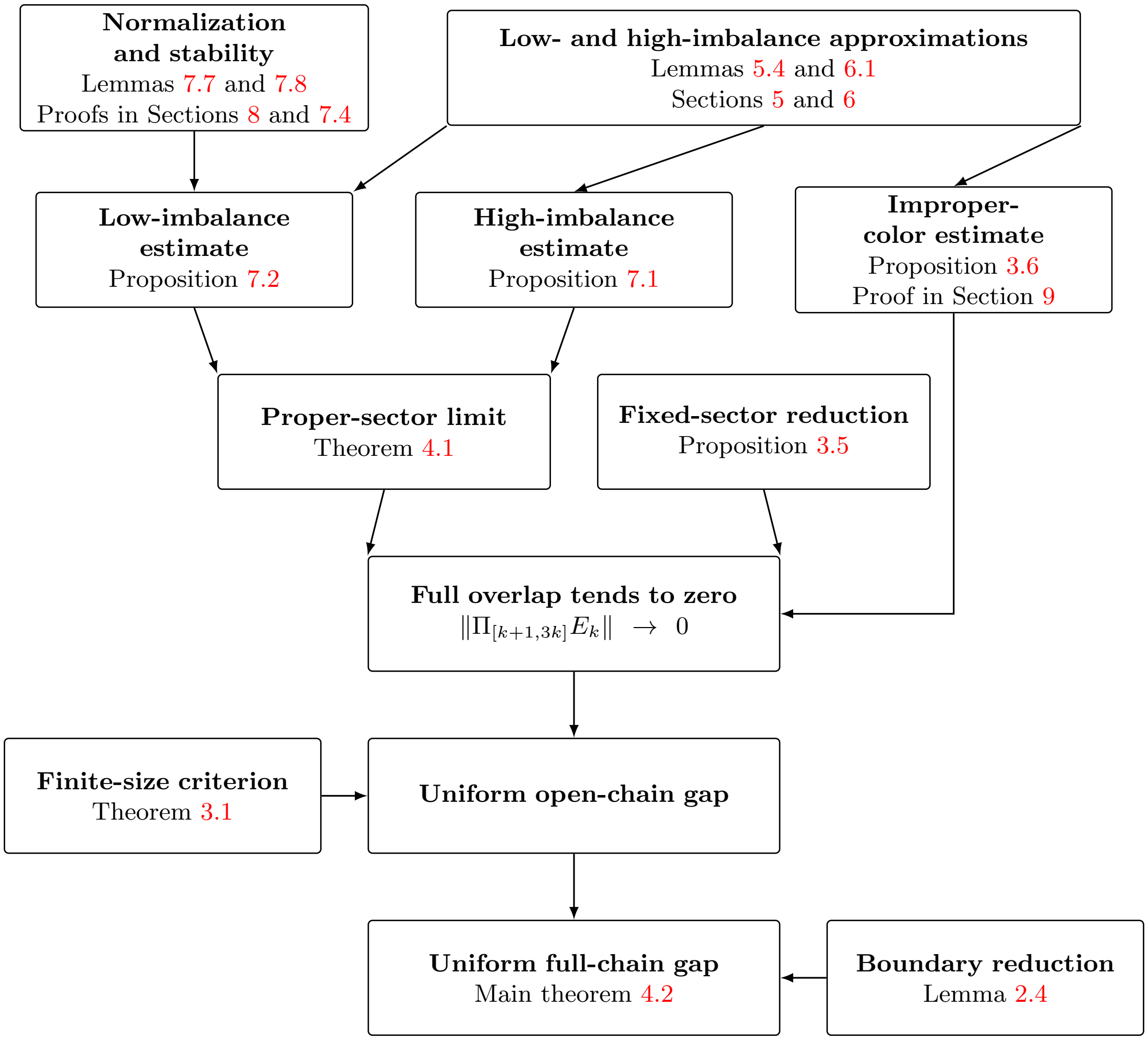
\begin{figure}[htbp]
\centering
\begin{tikzpicture}[x=1cm,y=1cm,
    every node/.style={draw,rounded corners=1.5pt,align=center,
        font=\fontsize{9}{11}\selectfont,inner sep=3pt,line width=0.5pt},
    dependency/.style={-latex,line width=0.6pt}]
    \node[fill=white,minimum width=4.4cm,minimum height=1.45cm,text width=4.12cm] (normalization) at (-4.8,0)
        {\textbf{Normalization and stability}\\Lemmas~\ref{lem:colored_middle_block_rank_one} and~\ref{lem:colored_approximate_factorization_stability}\\Proofs in Sections~\ref{app:colored_rank_one_normalization} and~\ref{subsec:colored_implemented_low_first_term}};
    \node[fill=white,minimum width=8.0cm,minimum height=1.45cm,text width=7.72cm] (approximations) at (2.4,0)
        {\textbf{Low- and high-imbalance approximations}\\Lemmas~\ref{lem:colored_low_imbalance_approximation} and~\ref{lem:colored_high_imbalance_approximation}\\Sections~\ref{sec:colored_low_imbalance} and~\ref{sec:colored_high_imbalance}};
    \node[fill=white,minimum width=4.0cm,minimum height=1.45cm,text width=3.72cm] (low) at (-4.8,-2.3)
        {\textbf{Low-imbalance estimate}\\Proposition~\ref{prop:colored_implemented_low_imbalance}};
    \node[fill=white,minimum width=4.0cm,minimum height=1.45cm,text width=3.72cm] (high) at (0,-2.3)
        {\textbf{High-imbalance estimate}\\Proposition~\ref{prop:colored_implemented_high_imbalance}};
    \node[fill=white,minimum width=4.0cm,minimum height=1.45cm,text width=3.72cm] (improper) at (4.8,-2.3)
        {\textbf{Improper-color estimate}\\Proposition~\ref{prop:colored_improper_sector_estimate}\\Proof in Section~\ref{app:colored_improper_sector}};
    \node[fill=white,minimum width=4.2cm,minimum height=1.45cm,text width=3.92cm] (proper) at (-2.4,-4.6)
        {\textbf{Proper-sector limit}\\Theorem~\ref{thm:colored_key_asymptotic}};
    \node[fill=white,minimum width=4.2cm,minimum height=1.45cm,text width=3.92cm] (reduction) at (2.4,-4.6)
        {\textbf{Fixed-sector reduction}\\Proposition~\ref{prop:colored_fixed_sector_reduction}};
    \node[fill=white,minimum width=5.2cm,minimum height=1.45cm,text width=4.92cm] (overlap) at (0,-6.9)
        {\textbf{Full overlap tends to zero}\\\(\|\Pi_{[k+1,3k]}E_k\|\to0\)};
    \node[fill=white,minimum width=4.0cm,minimum height=1.45cm,text width=3.72cm] (criterion) at (-5.2,-9.2)
        {\textbf{Finite-size criterion}\\Theorem~\ref{thm:finite_size_criterion}};
    \node[fill=white,minimum width=5.2cm,minimum height=1.45cm,text width=4.92cm] (open) at (0,-9.2)
        {\textbf{Uniform open-chain gap}};
    \node[fill=white,minimum width=4.0cm,minimum height=1.45cm,text width=3.72cm] (boundary) at (5.2,-11.5)
        {\textbf{Boundary reduction}\\Lemma~\ref{lem:colored_boundary_reduction}};
    \node[fill=white,minimum width=5.2cm,minimum height=1.45cm,text width=4.92cm] (full) at (0,-11.5)
        {\textbf{Uniform full-chain gap}\\Main theorem~\ref{thm:colored_uniform_gap}};
    \draw[dependency] (normalization.south) -- (low.north);
    \draw[dependency] (approximations.south west) -- (low.north east);
    \draw[dependency] (approximations.south) -- (high.north);
    \draw[dependency] (approximations.south east) -- (improper.north);
    \draw[dependency] (low.south) -- (proper.north west);
    \draw[dependency] (high.south) -- (proper.north east);
    \draw[dependency] (proper.south) -- (overlap.north west);
    \draw[dependency] (reduction.south) -- (overlap.north east);
    \draw[dependency] (improper.south) -- (4.8,-6.9) -- (overlap.east);
    \draw[dependency] (overlap.south) -- (open.north);
    \draw[dependency] (criterion.east) -- (open.west);
    \draw[dependency] (open.south) -- (full.north);
    \draw[dependency] (boundary.west) -- (full.east);
\end{tikzpicture}
\caption{Main dependencies in the proof of the uniform spectral gap.
Arrows point from inputs to the results that use them. Intermediate lemmas
and the common approximation tools from
Appendix~\ref{app:colored_approximation_calculus} are omitted.
The two boxes without result numbers are intermediate conclusions in the
proof of Theorem~\ref{thm:colored_uniform_gap}.}
\label{fig:colored_proof_dependencies}
\end{figure}

\paragraph{Main proof dependencies.}
Figure~\ref{fig:colored_proof_dependencies} shows how the main results
combine to prove Theorem~\ref{thm:colored_uniform_gap}. The high- and
low-imbalance estimates are combined by
Proposition~\ref{prop:colored_implemented_all_sectors}.
Section~\ref{app:colored_rank_one_normalization} proves the normalization
estimate used in Subsection~\ref{subsec:colored_implemented_low_first_term},
where we also state and prove the stability lemma.
Section~\ref{app:colored_improper_sector} proves the improper-color bound.
The approximation tools are collected in
Appendix~\ref{app:colored_approximation_calculus};
Appendices~\ref{app:colored_high_alpha_IIb} and~\ref{app:colored_low_reduction}
give the supporting reductions for the high- and low-imbalance arguments.

\clearpage

\section{Low-imbalance approximations}
\label{sec:colored_low_imbalance}

Throughout this and the following sections, we replace the colored ground
states by simpler approximations.  We follow the organization of
\cite[Section~6]{andrei2022spin}, with the scalar interface imbalance refined
by an ordered interface color word.

\begin{definition}[Uniform superpolynomial approximation]
\label{def:colored_superpolynomial_approximation}
Let
\[
    \bigl\{\ket{a_x^{(k)}}:x\in X_k\bigr\},
    \qquad
    \bigl\{\ket{b_x^{(k)}}:x\in X_k\bigr\}
\]
be two families of normalized states.  We say that the second family
\emph{uniformly superpolynomially approximates} the first if, for every
\(m\in\mathbb N\),
\[
    \lim_{k\to\infty}
    k^m
    \sup_{x\in X_k}
    \left(
        1-
        \left|
            \inner{a_x^{(k)}}{b_x^{(k)}}
        \right|^2
    \right)
    =
    0.
\]
\end{definition}

The low- and high-imbalance regimes are defined by splitting a chain
segment into two blocks whose lengths grow in proportion to the chain length.
We first prove the low-imbalance approximation for this split. We later
apply this estimate to the two-block splits used in
Section~\ref{sec:colored_implementing_approximations}.

\begin{assumption}[Low-imbalance parameters]
\label{ass:colored_low_imbalance_parameters}
Fix constants \(f_L,f_R>0\) and choose
\[
    0<b<\min\{f_L,f_R\},
    \qquad
    0<a_L<f_L-b,
    \qquad
    0<a_R<f_R-b.
\]
\end{assumption}

\begin{notation}[Two-block split]
\label{not:colored_two_block_split}
For every \(k\), let \(S=S_k\) be a chain segment decomposed into consecutive
subsegments
\[
    S=LR,
    \qquad
    |L|=f_Lk,
    \qquad
    |R|=f_Rk.
\]
Here and below, cut positions are rounded to integer sites so that consecutive
blocks still cover the original interval without gaps or overlaps. Blocks
prescribed to have equal lengths remain equal. Prescribed lengths such as
\(f_Lk\) are understood up to uniformly bounded rounding errors, independent
of \(k\) and the color-sector labels; exact identities use actual block lengths.
In applications of the approximation lemmas, \(k\) is sufficiently large,
depending only on the fixed parameters, so these errors are absorbed by
fixed positive margins. All limits in \(k\) are along the full sequence of
integers. Thresholds such as \(r<bk\) apply directly to integer indices and
are not rounded.
For a color word \(\eta=(c_1,\ldots,c_r)\), write
\[
    \overleftarrow{\eta}
    :=
    (c_r,\ldots,c_1),
\]
with \(\overleftarrow{\varnothing}=\varnothing\).  If \(X\) and \(Y\) are
sets of words on \(L\) and \(R\), respectively, then
\[
    X\times Y
    :=
    \{xy:x\in X,\ y\in Y\}
\]
denotes their set of concatenations on \(S\).
\end{notation}

For color words in the low-imbalance range
\[
    |\alpha|<a_Lk,
    \qquad
    |\beta|<a_Rk,
\]
the parameter margins imply, for all sufficiently large \(k\), that
\[
    |\alpha|+r\le |L|,
    \qquad
    |\beta|+r\le |R|
    \qquad\text{whenever }0\le r<bk.
\]
Thus all sectors in the following union are admissible, and we define the
truncated-interface set
\begin{equation}
\label{eq:colored_low_interface_set}
    G^{S,<bk}_{\alpha,\beta}
    :=
    \bigsqcup_{\substack{0\le r<bk\\ \eta\in[s]^r}}
    \left(
        G^{L}_{\alpha,\eta}
        \times
        G^{R}_{\overleftarrow{\eta},\beta}
    \right).
\end{equation}
The reversal of \(\eta\) is necessary because the unbalanced up-steps of the
left subwalk pair with the unbalanced down-steps of the right subwalk in
last-in, first-out order.  Thus every concatenation in
\eqref{eq:colored_low_interface_set} is properly colored and belongs to
\(G^{S}_{\alpha,\beta}\).

The main result is the following low-imbalance approximation. We prove it
in the next three subsections.

\begin{lemma}[Low-imbalance approximation]
\label{lem:colored_low_imbalance_approximation}
Under Assumption~\ref{ass:colored_low_imbalance_parameters}, the normalized
states
\[
    \ket{\widehat{G}^{S,<bk}_{\alpha,\beta}}
\]
uniformly superpolynomially approximate
\[
    \ket{\widehat{G}^{S}_{\alpha,\beta}}
\]
over all color words satisfying
\[
    |\alpha|<a_Lk,
    \qquad
    |\beta|<a_Rk.
\]
Equivalently, for every \(m\in\mathbb N\),
\[
    \lim_{k\to\infty}
    k^m
    \sup_{\substack{\alpha,\beta\\
                     |\alpha|<a_Lk\\
                     |\beta|<a_Rk}}
    \left(
        1-
        \left|
            \inner{
                \widehat{G}^{S}_{\alpha,\beta}
            }{
                \widehat{G}^{S,<bk}_{\alpha,\beta}
            }
        \right|^2
    \right)
    =
    0.
\]
\end{lemma}

Every walk in \eqref{eq:colored_low_interface_set} reaches height zero in
both subsegments, so its area is the sum of the areas of its two restrictions.
Consequently, the corresponding unnormalized state is
\begin{equation}
\label{eq:colored_truncated_schmidt_unnormalized}
    \ket{G^{S,<bk}_{\alpha,\beta}}
    =
    \sum_{\substack{0\le r<bk\\ \eta\in[s]^r}}
    \ket{G^{L}_{\alpha,\eta}}
    \otimes
    \ket{G^{R}_{\overleftarrow{\eta},\beta}}.
\end{equation}
After normalizing each factor, this becomes
\begin{equation}
\label{eq:colored_truncated_schmidt_normalized}
\begin{aligned}
    \ket{\widehat{G}^{S,<bk}_{\alpha,\beta}}
    ={}&
    \sum_{\substack{0\le r<bk\\ \eta\in[s]^r}}
    \left(
        \frac{
            N\!\left(G^{L}_{\alpha,\eta}\right)
            N\!\left(G^{R}_{\overleftarrow{\eta},\beta}\right)
        }{
            N\!\left(G^{S,<bk}_{\alpha,\beta}\right)
        }
    \right)^{1/2}     \ket{\widehat{G}^{L}_{\alpha,\eta}}
    \otimes
    \ket{\widehat{G}^{R}_{\overleftarrow{\eta},\beta}}.
\end{aligned}
\end{equation}
Thus the approximation keeps every interface color word of length \(r<bk\).

\subsection{Splitting the ground states}
\label{subsec:colored_low_imbalance_splitting}

The proof has two steps. First, we show that walks reaching zero in only
one block have negligible total weight compared with walks reaching zero in
both blocks. We then restrict the interface color word to length \(r<bk\).

Fix color words \(\alpha,\beta\) in the low-imbalance range above.  Every walk in
\(G^{S}_{\alpha,\beta}\) is written in the minimal-height convention and
therefore reaches height zero somewhere in \(S\).  It starts at height
\(|\alpha|\) and ends at height \(|\beta|\).

Relative to the decomposition \(S=LR\), define
\begin{itemize}
    \item \(G^{S;LR}_{\alpha,\beta}\) to be the walks that reach height
    zero in both \(L\) and \(R\);

    \item \(G^{S;L}_{\alpha,\beta}\) to be the walks that reach height
    zero in \(L\), but not in \(R\);

    \item \(G^{S;R}_{\alpha,\beta}\) to be the walks that reach height
    zero in \(R\), but not in \(L\).
\end{itemize}
The shared cut vertex is included in both subsegments when deciding whether a
restriction reaches height zero. These three cases depend only on the
height profile, not on the color labels.
We have the disjoint union
\begin{equation}
\label{eq:colored_ground_state_partition}
    G^{S}_{\alpha,\beta}
    =
    G^{S;LR}_{\alpha,\beta}
    \sqcup
    G^{S;L}_{\alpha,\beta}
    \sqcup
    G^{S;R}_{\alpha,\beta}.
\end{equation}
Consequently,
\begin{equation}
\label{eq:colored_ground_state_split}
    \ket{G^{S}_{\alpha,\beta}}
    =
    \ket{G^{S;LR}_{\alpha,\beta}}
    +
    \ket{G^{S;L}_{\alpha,\beta}}
    +
    \ket{G^{S;R}_{\alpha,\beta}},
\end{equation}
where the three terms are mutually orthogonal.  Their squared norms therefore
satisfy
\begin{equation}
\label{eq:colored_ground_state_norm_split}
    N\!\left(G^{S}_{\alpha,\beta}\right)
    =
    N\!\left(G^{S;LR}_{\alpha,\beta}\right)
    +N\!\left(G^{S;L}_{\alpha,\beta}\right)
    +N\!\left(G^{S;R}_{\alpha,\beta}\right).
\end{equation}

The set \(G^{S;LR}_{\alpha,\beta}\) has a finer decomposition indexed by
the ordered color word crossing the cut. Set
\[
    p:=|\alpha|,\qquad q:=|\beta|.
\]
For the rest of this section, \(r\) denotes the interface
height, equivalently the length of the crossing color word, and runs over the
admissible integers
\[
    0\le r\le \min\{|L|-p,\,|R|-q\}.
\]
Any additional condition on \(r\) is imposed within this range. By the
preceding margin estimate, the range contains every \(r<bk\). We have
\begin{equation}
\label{eq:colored_interface_word_partition}
    G^{S;LR}_{\alpha,\beta}
    =
    \bigsqcup_r
    \bigsqcup_{\eta\in[s]^r}
    \left(
        G^{L}_{\alpha,\eta}
        \times
        G^{R}_{\overleftarrow{\eta},\beta}
    \right).
\end{equation}
Because both restrictions reach the global minimum, zero, their areas add
under concatenation. Hence
\begin{equation}
\label{eq:colored_interface_state_split}
    \ket{G^{S;LR}_{\alpha,\beta}}
    =
    \sum_r
    \sum_{\eta\in[s]^r}
    \ket{G^{L}_{\alpha,\eta}}
    \otimes
    \ket{G^{R}_{\overleftarrow{\eta},\beta}}.
\end{equation}
The summands are mutually orthogonal. Since the normalization factor of a
sector depends only on the lengths of its two unbalanced color words,
\begin{equation}
\label{eq:colored_interface_norm_split}
    N\!\left(G^{S;LR}_{\alpha,\beta}\right)
    =\sum_r\sum_{\eta\in[s]^r}M^L_{p,r}M^R_{r,q}
    =\sum_r s^rM^L_{p,r}M^R_{r,q}.
\end{equation}
Similarly,
\begin{equation}
\label{eq:colored_truncated_interface_norm}
    N\!\left(G^{S,<bk}_{\alpha,\beta}\right)
    =
    \sum_{0\le r<bk}
    s^r M^L_{p,r}M^R_{r,q}.
\end{equation}
The factor \(s^r\) counts every interface color word, and the estimates
below include this factor.

\subsection{The first approximation}
\label{subsec:colored_first_approximation}

We first show that, in the low-imbalance regime, walks reaching zero in
only one block have negligible total weight compared with walks reaching
zero in both blocks. Thus the first approximation retains only
\(G^{S;LR}_{\alpha,\beta}\) from \eqref{eq:colored_ground_state_split}.

\begin{lemma}[First low-imbalance approximation]
\label{lem:colored_first_low_imbalance_approximation}
Under Assumption~\ref{ass:colored_low_imbalance_parameters}, the normalized
states
\[
    \ket{\widehat{G}^{S;LR}_{\alpha,\beta}}
\]
uniformly superpolynomially approximate
\[
    \ket{\widehat{G}^{S}_{\alpha,\beta}}
\]
over all color words satisfying
\[
    |\alpha|<a_Lk,
    \qquad
    |\beta|<a_Rk.
\]
Equivalently, for every \(m\in\mathbb N\),
\[
    \lim_{k\to\infty}
    k^m
    \sup_{\substack{\alpha,\beta\\
                     |\alpha|<a_Lk\\
                     |\beta|<a_Rk}}
    \left(
        1-
        \left|
            \inner{
                \widehat{G}^{S}_{\alpha,\beta}
            }{
                \widehat{G}^{S;LR}_{\alpha,\beta}
            }
        \right|^2
    \right)
    =
    0.
\]
\end{lemma}

By the orthogonal decomposition
\eqref{eq:colored_ground_state_split},
\begin{equation}
\label{eq:colored_first_approximation_overlap}
\begin{aligned}
    1-
    \left|
        \inner{
            \widehat{G}^{S}_{\alpha,\beta}
        }{
            \widehat{G}^{S;LR}_{\alpha,\beta}
        }
    \right|^2
    =
    \frac{
        N\!\left(G^{S;L}_{\alpha,\beta}\right)
        +
        N\!\left(G^{S;R}_{\alpha,\beta}\right)
    }{
        N\!\left(G^{S}_{\alpha,\beta}\right)
    }.
\end{aligned}
\end{equation}
It therefore suffices to bound the \(L\)-only and \(R\)-only terms
separately.  We treat the \(L\)-only term in detail; the other follows from
the reflected construction.

Put
\[
    p:=|\alpha|,
    \qquad
    q:=|\beta|.
\]
For \(1\le h\le q\), let
\[
    G^{S;L,h}_{\alpha,\beta}
    \subseteq
    G^{S;L}_{\alpha,\beta}
\]
be the set of walks whose minimum height in \(R\) is \(h\).  Since every such
walk ends at height \(q\),
\begin{equation}
\label{eq:colored_L_height_partition}
    G^{S;L}_{\alpha,\beta}
    =
    \bigsqcup_{h=1}^{q}
    G^{S;L,h}_{\alpha,\beta},
\end{equation}
and consequently
\begin{equation}
\label{eq:colored_L_height_norm_partition}
    N\!\left(G^{S;L}_{\alpha,\beta}\right)
    =
    \sum_{h=1}^{q}
    N\!\left(G^{S;L,h}_{\alpha,\beta}\right).
\end{equation}
When \(q=0\), the set \(G^{S;L}_{\alpha,\beta}\) is empty.  For notational
convenience, we also set
\[
    G^{S;L,0}_{\alpha,\beta}
    :=
    G^{S;LR}_{\alpha,\beta}.
\]

We compare consecutive terms in
\eqref{eq:colored_L_height_norm_partition} using the following weighted
counting lemma.

\begin{lemma}[Weighted image bound]
\label{lem:colored_weighted_image_bound}
Let \(Z\) and \(Z'\) be finite collections of properly colored walks, and let
\[
    \Phi:Z\longrightarrow Z'
\]
be a map.  Suppose that there are constants \(\Delta>0\) and \(M>0\) such
that
\[
    A\!\left(\Phi(w)\right)
    \le
    A(w)-\Delta
    \qquad
    \text{for every }w\in Z,
\]
and every \(w'\in Z'\) has at most \(M\) preimages under \(\Phi\).  Then
\[
    N(Z)
    \le
    Mt^{2\Delta}N(Z').
\]
\end{lemma}

\begin{proof}
Since \(t<1\),
\[
    t^{2A(w)}
    \le
    t^{2\Delta}t^{2A(\Phi(w))}
\]
for every \(w\in Z\).  Therefore
\[
\begin{aligned}
    N(Z)
    &=
    \sum_{w\in Z}t^{2A(w)}                                      \\
    &\le
    t^{2\Delta}
    \sum_{w'\in\Phi(Z)}
    \left|\Phi^{-1}(w')\right|t^{2A(w')}                         \\
    &\le
    Mt^{2\Delta}N(Z').
\end{aligned}
\]
\end{proof}

The following proposition gives the height of each unbalanced up-step.
Write
\[
    \beta=(\beta_1,\ldots,\beta_q),
\]
and let \(s_i\) denote the \(i\)-th unbalanced up-step of a walk, counted
from left to right.

\begin{proposition}[Unbalanced up-steps]
\label{prop:colored_unbalanced_up_steps}
For every \(w\in G^{S}_{\alpha,\beta}\) and every \(1\le i\le q\), the step
\(s_i\) is \(u^{\beta_i}\) and goes from height \(i-1\) to height \(i\).
Moreover, the portion of the walk to the right of \(s_i\) stays at height at
least \(i\).
\end{proposition}

\begin{proof}
If an up-step from height \(z\) to height \(z+1\) is unbalanced, then no
later down-step returns the walk from height \(z+1\) to height \(z\).
Consequently, the entire portion to its right stays at height at least
\(z+1\).

For each \(1\le i\le q\), consider the last up-step crossing from height
\(i-1\) to height \(i\). It exists because the walk reaches height zero
and ends at height \(q\). A later down-step from \(i\) to \(i-1\) would
require another up-step to reach \(q\), contradicting the choice of the
last crossing. Thus this step is unbalanced. Conversely, an
unbalanced up-step from height \(z\) to height \(z+1\) forces the final
height to be at least \(z+1\), and there cannot be two unbalanced up-steps
at the same level because the walk never returns to height \(z\) after the
first. Thus there is exactly one
unbalanced up-step crossing each of the levels
\[
    0\longrightarrow1,\quad
    1\longrightarrow2,\quad
    \ldots,\quad
    q-1\longrightarrow q.
\]
Their colors, read from left to right, are the entries of \(\beta\).
\end{proof}

\begin{proposition}[Location of the unbalanced up-steps]
\label{prop:colored_unbalanced_up_locations}
For every \(1\le h\le q\), if
\[
    w\in G^{S;L,h}_{\alpha,\beta},
\]
then \(s_1,\ldots,s_h\) lie in \(L\).  If \(h<q\), then
\(s_{h+1},\ldots,s_q\) lie in \(R\).
\end{proposition}

\begin{proof}
The minimum height in \(R\) is \(h\), while \(s_h\) starts at height
\(h-1\).  Thus \(s_h\), and hence all the preceding unbalanced up-steps,
must lie in \(L\).

When \(h<q\), if \(s_{h+1}\) also lay in \(L\), then
Proposition~\ref{prop:colored_unbalanced_up_steps} would force the entire
walk on \(R\) to remain at height at least \(h+1\), contradicting the
definition of \(G^{S;L,h}_{\alpha,\beta}\).  Hence \(s_{h+1}\), and
therefore all later unbalanced up-steps, lie in \(R\).
\end{proof}

The next lemma compares consecutive minimum-height classes by a colored
lowering map. It moves the distinguished unbalanced up-step \(s_{h+1}\) to the
rightmost balanced position, first flattening the balanced pair if needed.
For the colored model, we also restore the prescribed unbalanced
color word \(\beta\); this does not change the height profile or its area.

\begin{lemma}[Colored lowering map]
\label{lem:colored_low_imbalance_lowering_map}
Under Assumption~\ref{ass:colored_low_imbalance_parameters}, let
\(\alpha,\beta\) satisfy
\[
    |\alpha|<a_Lk,
    \qquad
    |\beta|<a_Rk,
\]
and set \(q:=|\beta|\). For all sufficiently large \(k\) and every
\(0\le h<q\), there is a map
\[
    \Phi_h:
    G^{S;L,h+1}_{\alpha,\beta}
    \longrightarrow
    G^{S;L,h}_{\alpha,\beta}
\]
satisfying
\begin{equation}
\label{eq:colored_lowering_area_drop}
    A\!\left(\Phi_h(w)\right)
    \le
    A(w)-bk
\end{equation}
for every \(w\in G^{S;L,h+1}_{\alpha,\beta}\), and
\begin{equation}
\label{eq:colored_lowering_preimage}
    \left|\Phi_h^{-1}(w')\right|
    \le\binom{|S|}{2}+s\binom{|S|}{3}
    \le(s+1)|S|^3
\end{equation}
for every \(w'\in G^{S;L,h}_{\alpha,\beta}\).
Here \(G^{S;L,0}_{\alpha,\beta}=G^{S;LR}_{\alpha,\beta}\).
\end{lemma}

\begin{figure}[t]
    \centering
    \includegraphics[width=0.92\textwidth]
        {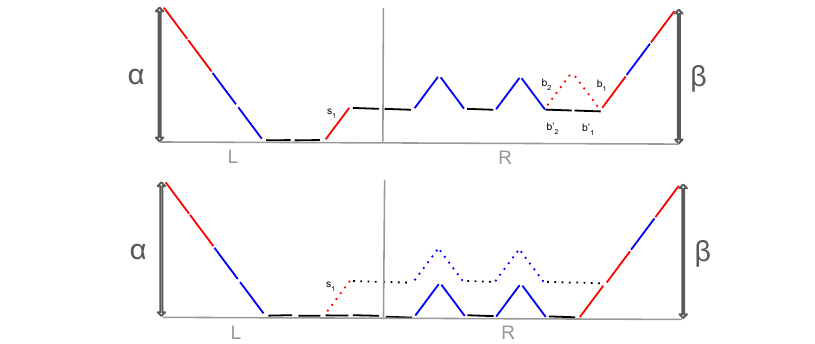}
    \caption{
    An example of the colored lowering map
    \(\Phi_0:G^{S;L,1}_{\alpha,\beta}\to
    G^{S;LR}_{\alpha,\beta}\).
    In the upper panel, the rightmost balanced down-step \(b_1\) and its
    matched up-step \(b_2\) are replaced by the uncolored flat steps
    \(b_1'\) and \(b_2'\).  In the lower panel, the first unbalanced
    up-step \(s_1\) is exchanged with \(b_1'\), lowering the intervening
    portion of the height profile by one unit.  The dotted profiles show
    the walk before each operation, while the solid profiles show the
    result afterward. No recoloring is needed in this example:
    \(s_1\) passes no other unbalanced up-step, so the ordered color word
    \(\beta\) is unchanged.
    }
    \label{fig:colored_lowering_map}
\end{figure}

\begin{proof}
We first construct the lowering map by modifying the height profile and
restoring the prescribed colors. We then verify that its image belongs to
the required minimum-height class and establish the area and preimage
bounds.

To construct the map, fix
\[
    w\in G^{S;L,h+1}_{\alpha,\beta}.
\]
By Proposition~\ref{prop:colored_unbalanced_up_locations}, the step
\(s_{h+1}\) lies in \(L\), while all later unbalanced up-steps lie in
\(R\).

Let \(b_1\) be the rightmost balanced step of \(w\).  Because \(w\) reaches
height zero in \(L\), all of its unbalanced down-steps occur in \(L\).
Thus \(R\) contains at most \(q\) unbalanced steps. Since
\(q<a_Rk<|R|\) for all sufficiently large \(k\), \(R\) contains a balanced
step, so \(b_1\in R\).
Moreover, all steps to the right of \(b_1\) are unbalanced up-steps.
The step \(b_1\) cannot be an up-step, since every balanced up-step has a
balanced down-step to its right.  Hence \(b_1\) is either flat or a
down-step.

If \(b_1\) is a down-step \(d^c\), let \(b_2=u^c\) be its matched partner.
The step \(b_2\) lies after \(s_{h+1}\), since a matched pair cannot enclose
an unbalanced up-step. Replace \(b_1\) and \(b_2\) by the uncolored flat
steps \(b_1'\) and \(b_2'\), respectively. If \(b_1\) is already flat, we simply write
\(b_1'=b_1\). Exchange \(s_{h+1}\) with \(b_1'\), as illustrated for
\(h=0\) in Figure~\ref{fig:colored_lowering_map}.

Retain the colors of the surviving balanced pairs and the unbalanced
down-steps. Moving \(s_{h+1}\) to the position of \(b_1'\) may move it past
other unbalanced up-steps. We therefore assign the colors of the
unbalanced up-steps of the image, from left to right, according to
\(\beta\). This reassignment does not change the height profile or its area.
Denote the resulting walk by \(\Phi_h(w)\).

We now verify the target-class condition. If a balanced pair was flattened,
the interior of its excursion was lowered by one unit. Its lower endpoint
has height at least \(h+1\), so this preliminary operation does not lower
the minimum height in \(R\) below \(h+1\).
The exchange then lowers the uncolored height profile between the two
distinguished steps by one unit and leaves the rest of the profile
unchanged.

The portion of \(L\) to the left of \(s_{h+1}\) is unchanged and still
reaches height zero. Before the exchange, the minimum height in \(R\) was
\(h+1\). Since all steps to the right of \(b_1\) are unbalanced up-steps,
a point attaining this minimum occurs no later than \(b_1\) and is therefore
contained in the interval that is lowered. The minimum height in \(R\)
after the exchange is consequently \(h\). The lowered interval originally
stayed at height at least \(h+1\), so the new profile never becomes negative.
Thus the resulting height profile has the defining height properties of
\(G^{S;L,h}_{\alpha,\beta}\); when \(h=0\), it reaches zero in both
subsegments.

The flattening and swapping operations do not change the positions, order,
or colors of any unbalanced down-step. Their ordered color word therefore
remains \(\alpha\). Moreover, apart from the optionally flattened pair
\((b_2,b_1)\), the operation preserves the endpoints and matching of every
balanced pair. Together with the prescribed reassignment of the unbalanced
up-step colors, this shows that the resulting properly colored walk belongs
to \(G^{S;L,h}_{\alpha,\beta}\), with
\(G^{S;L,0}_{\alpha,\beta}=G^{S;LR}_{\alpha,\beta}\).

To prove the area bound, let \(\ell(w)\) be the difference between the site
indices of \(s_{h+1}\) and \(b_1\). Since \(s_{h+1}\) lies in \(L\) and at
most \(q\) steps lie to the right of \(b_1\),
\begin{equation}
\label{eq:colored_distinguished_step_distance}
    \ell(w)
    \ge
    |R|-q
    >
    bk.
\end{equation}
The last inequality follows from \(f_R-a_R>b\) for all sufficiently
large \(k\). By \eqref{eq:colored_distinguished_step_distance}, the exchange
decreases the area by at least \(bk\). The optional flattening decreases
it further, so \eqref{eq:colored_lowering_area_drop} follows.

Finally, consider a fixed image \(w'\).  If \(b_1\) was already flat, the
height-profile operation changes only the positions of \(s_{h+1}\) and
\(b_1\).  These two positions determine the height profile of the preimage,
giving at most
\[
    \binom{|S|}{2}
\]
possibilities.

If \(b_1\) was a down-step, the operation changes the three positions of
\(s_{h+1}\), \(b_2\), and \(b_1\).  In addition, flattening the matched pair
\[
    (b_2,b_1)=(u^c,d^c)
\]
erases its color \(c\).  Thus, for each choice of the three modified
positions, there are at most \(s\) possible colors for the deleted pair.
This gives at most
\[
    s\binom{|S|}{3}
\]
preimages in the flattening case.

Although the final reassignment may change the colors at several positions,
it does not increase the number of possible preimages. Indeed, once
the height profile of a preimage is fixed, the color of its \(j\)-th
unbalanced up-step must be \(\beta_j\).  Thus the colors of all unbalanced
up-steps in the preimage are uniquely determined by their prescribed color
word \(\beta\).  The unbalanced down-steps are unchanged by the map, while the
image records the colors of all surviving balanced pairs.  The only color
not recoverable from the image is therefore the color of the optionally
flattened pair.

Consequently,
\[
    \left|\Phi_h^{-1}(w')\right|
    \le
    \binom{|S|}{2}
    +
    s\binom{|S|}{3}
    \le
    (s+1)|S|^3.
\]
In particular, the color contribution is only the fixed factor \(s\) from
the erased balanced pair, rather than an exponential factor such as \(s^q\).
\end{proof}

Applying Lemma~\ref{lem:colored_weighted_image_bound} to
Lemma~\ref{lem:colored_low_imbalance_lowering_map} gives
\begin{equation}
\label{eq:colored_L_height_ratio}
    N\!\left(G^{S;L,h+1}_{\alpha,\beta}\right)
    \le
    \rho(k)
    N\!\left(G^{S;L,h}_{\alpha,\beta}\right),
\end{equation}
where
\[
    \rho(k):=C_0k^3t^{2bk}.
\]
Here \(C_0\) depends only on \(s,f_L,f_R\); it may be chosen so that
\((s+1)|S|^3\le C_0k^3\) for all sufficiently large \(k\).  Since
\(b>0\) and \(t<1\), \(\rho(k)\) decays exponentially up to a polynomial
prefactor and is less than one for all sufficiently large \(k\).

For \(q\ge1\),
\eqref{eq:colored_L_height_norm_partition} and
\eqref{eq:colored_L_height_ratio} give
\begin{equation}
\label{eq:colored_L_only_bound}
    N\!\left(G^{S;L}_{\alpha,\beta}\right)
    \le q\,N\!\left(G^{S;L,1}_{\alpha,\beta}\right)
    \le f_Rk\,\rho(k)N\!\left(G^{S;LR}_{\alpha,\beta}\right).
\end{equation}
The resulting upper bound by
\(f_Rk\,\rho(k)N(G^{S;LR}_{\alpha,\beta})\) also holds when \(q=0\),
since \(G^{S;L}_{\alpha,\beta}\) is empty.

The reflected construction interchanges \(L\) and \(R\), as well as up- and
down-steps.  Restoring the ordered colors of the unbalanced down-steps
according to \(\alpha\) gives
\begin{equation}
\label{eq:colored_R_only_bound}
    N\!\left(G^{S;R}_{\alpha,\beta}\right)
    \le
    f_Lk\,\rho(k)
    N\!\left(G^{S;LR}_{\alpha,\beta}\right).
\end{equation}

\begin{proof}[Proof of
Lemma~\ref{lem:colored_first_low_imbalance_approximation}]
Since
\[
    N\!\left(G^{S}_{\alpha,\beta}\right)
    \ge
    N\!\left(G^{S;LR}_{\alpha,\beta}\right),
\]
the overlap identity
\eqref{eq:colored_first_approximation_overlap}, together with
\eqref{eq:colored_L_only_bound} and
\eqref{eq:colored_R_only_bound}, gives
\[
    1-
    \left|
        \inner{
            \widehat{G}^{S}_{\alpha,\beta}
        }{
            \widehat{G}^{S;LR}_{\alpha,\beta}
        }
    \right|^2
    \le
    f_Rk\,\rho(k)
    +
    f_Lk\,\rho(k)
    =(f_L+f_R)k\rho(k).
\]
The right-hand side decays exponentially in \(k\), up to a fixed polynomial
prefactor, uniformly over all admissible ordered color words
\(\alpha,\beta\).  Multiplying it by any power of \(k\) still gives a
quantity converging to zero.  This proves the claimed uniform
superpolynomial approximation.
\end{proof}

\subsection{Suppressing long interface words}
\label{subsec:colored_low_imbalance_main_result}

By the first approximation, walks whose minimum lies in only one subsegment
have negligible weight. It remains to show that, within
\(G^{S;LR}_{\alpha,\beta}\), interface words of length at least \(bk\) also carry
negligible total weight. We group all color words of a fixed length into one
layer and compare successive layers by a lowering map.

\begin{proof}[Proof of
Lemma~\ref{lem:colored_low_imbalance_approximation}]
For each admissible \(r\), denote the complete layer with interface length
\(r\) in \eqref{eq:colored_interface_word_partition} by
\[
    G^{S;LR,r}_{\alpha,\beta}
    :=
    \bigsqcup_{\eta\in[s]^r}
    \left(
        G^{L}_{\alpha,\eta}
        \times
        G^{R}_{\overleftarrow{\eta},\beta}
    \right),
\]
and set
\[
    W_r:=N\!\left(G^{S;LR,r}_{\alpha,\beta}\right).
\]
Writing \(p=|\alpha|\) and \(q=|\beta|\),
\eqref{eq:colored_interface_norm_split} gives
\begin{equation}
\label{eq:colored_complete_interface_layer_norm}
    W_r=s^rM^L_{p,r}M^R_{r,q}.
\end{equation}
Thus \(W_r\) already contains the complete sum over all \(s^r\) interface
color words of length \(r\).

Let \(r_0:=\lceil bk\rceil\).  Since
\[
    G^{S,<bk}_{\alpha,\beta}
    \subseteq
    G^{S;LR}_{\alpha,\beta},
\]
we have the exact overlap identity
\begin{equation}
\label{eq:colored_interface_tail_identity}
    1-
    \left|
        \inner{
            \widehat{G}^{S;LR}_{\alpha,\beta}
        }{
            \widehat{G}^{S,<bk}_{\alpha,\beta}
        }
    \right|^2
    =
    \frac{\displaystyle\sum_{r\ge r_0}W_r}
         {\displaystyle\sum_r W_r}.
\end{equation}

We estimate the tail by a direct lowering map
\[
    \Psi_r:
    G^{S;LR,r}_{\alpha,\beta}
    \longrightarrow
    G^{S;LR,r-1}_{\alpha,\beta},
    \qquad r\ge1.
\]
Take
\[
    w=w_Lw_R
    \in
    G^{L}_{\alpha,\eta}
    \times
    G^{R}_{\overleftarrow{\eta},\beta},
    \qquad
    \eta=(c_1,\ldots,c_r).
\]
The leftmost unbalanced up-step of \(w_L\) has color \(c_1\), while the
rightmost unbalanced down-step of \(w_R\) also has color \(c_1\), because
the unbalanced down-word of \(w_R\) is
\[
    \overleftarrow{\eta}=(c_r,\ldots,c_1).
\]
These two steps form the outermost matched pair crossing the interface.
Define \(\Psi_r(w)\) by replacing both of them by uncolored flat steps.

The image has interface word
\[
    \eta^-:=(c_2,\ldots,c_r)
\]
and therefore belongs to
\[
    G^{L}_{\alpha,\eta^-}
    \times
    G^{R}_{\overleftarrow{\eta^-},\beta}
    \subseteq
    G^{S;LR,r-1}_{\alpha,\beta}.
\]
All other colors are unchanged, so no recoloring is needed.

At least \(r-1\) crossing up-steps and \(r-1\) crossing down-steps lie
between the distinguished steps. Flattening them lowers the area by one
unit for each intervening step and by one unit in total for the two
distinguished steps, so
\[
    A\!\left(\Psi_r(w)\right)\le A(w)-(2r-1).
\]
For a fixed target walk, a preimage is determined by the two modified
positions and the erased color \(c_1\in[s]\).  Consequently,
\[
    \left|\Psi_r^{-1}(w')\right|
    \le
    s\binom{|S|}{2}.
\]
The single factor \(s\) records the deleted color \(c_1\).  Once \(c_1\)
and the target word \(\eta^-\) are known, the original interface word is
uniquely \(\eta=(c_1,\eta^-)\); thus no factor \(s^r\) appears.

Lemma~\ref{lem:colored_weighted_image_bound} now gives
\begin{equation}
\label{eq:colored_consecutive_interface_ratio}
    W_r
    \le
    s\binom{|S|}{2}t^{4r-2}W_{r-1}
    \le
    s(f_L+f_R+1)^2k^2t^{4r-2}W_{r-1}.
\end{equation}
For every admissible \(r\ge r_0\), the coefficient on the right is at most
\[
    \rho_k
    :=
    s(f_L+f_R+1)^2k^2t^{4r_0-2}
    \le
    s(f_L+f_R+1)^2k^2t^{4bk-2}.
\]
Therefore,
\[
    \sum_{r\ge r_0}W_r
    \le
    \rho_k\sum_{r\ge r_0}W_{r-1}
    \le
    \rho_k\sum_r W_r.
\]
Together with \eqref{eq:colored_interface_tail_identity}, this yields
\begin{equation}
\label{eq:colored_interface_tail_bound}
    1-
    \left|
        \inner{
            \widehat{G}^{S;LR}_{\alpha,\beta}
        }{
            \widehat{G}^{S,<bk}_{\alpha,\beta}
        }
    \right|^2
    \le
    s(f_L+f_R+1)^2k^2t^{4bk-2}.
\end{equation}
Since \(s,f_L,f_R,b\) are fixed and \(t<1\), this bound is
superpolynomially small in \(k\), uniformly over \(\alpha\) and \(\beta\).

The estimate \eqref{eq:colored_interface_tail_bound} shows that
\(\ket{\widehat{G}^{S,<bk}_{\alpha,\beta}}\) uniformly
superpolynomially approximates
\(\ket{\widehat{G}^{S;LR}_{\alpha,\beta}}\).
On the other hand,
Lemma~\ref{lem:colored_first_low_imbalance_approximation} shows that
\(\ket{\widehat{G}^{S;LR}_{\alpha,\beta}}\) uniformly
superpolynomially approximates
\(\ket{\widehat{G}^{S}_{\alpha,\beta}}\).
Applying the transitive approximation lemma
\cite[Lemma~B.2]{andrei2022spin} to these three families completes the
proof.
\end{proof}

\section{High-imbalance approximations}
\label{sec:colored_high_imbalance}

We prove the colored versions of the high-imbalance approximations from
\cite[Section~7]{andrei2022spin}. The proof follows the same height-profile
argument, keeping track of the prescribed color words throughout.

We retain Notation~\ref{not:colored_two_block_split} and fix
\(0<c<\min\{f_L,f_R\}\).  We will impose further restrictions on \(c\) when
combining the high- and low-imbalance regimes.

For a color word
\[
    \gamma=(c_1,\ldots,c_\ell),
\]
write
\[
    \ket{u^\gamma}
    :=
    \ket{u^{c_1}}\otimes\cdots\otimes\ket{u^{c_\ell}},
    \qquad
    \ket{d^\gamma}
    :=
    \ket{d^{c_1}}\otimes\cdots\otimes\ket{d^{c_\ell}}.
\]
The notation \(\mathrm{PGS}\) below stands for ``product ground state.''

Suppose first that
\[
    |\beta|\ge |R|.
\]
There is then a unique decomposition
\[
    \beta=\beta^-\beta^R,
    \qquad
    |\beta^R|=|R|.
\]
We define the right product approximation by
\begin{equation}
\label{eq:colored_high_imbalance_right_product}
    \ket{\mathrm{PGS}^{S;(R)}_{\alpha,\beta}}
    :=
    \ket{\widehat{G}^{L}_{\alpha,\beta^-}}
    \otimes
    \ket{u^{\beta^R}}.
\end{equation}
Thus the colors in the forced up-step tail are the prescribed final
\(|R|\) colors of the unbalanced up-step color word \(\beta\).

Similarly, when
\[
    |\alpha|\ge |L|,
\]
write
\[
    \alpha=\alpha^L\alpha^+,
    \qquad
    |\alpha^L|=|L|,
\]
and define
\begin{equation}
\label{eq:colored_high_imbalance_left_product}
    \ket{\mathrm{PGS}^{S;(L)}_{\alpha,\beta}}
    :=
    \ket{d^{\alpha^L}}
    \otimes
    \ket{\widehat{G}^{R}_{\alpha^+,\beta}}.
\end{equation}

The main result is the following high-imbalance approximation.

\begin{lemma}[High-imbalance approximation]
\label{lem:colored_high_imbalance_approximation}
For every \(m\in\mathbb N\),
\begin{equation}
\label{eq:colored_high_beta_approximation}
    \lim_{k\to\infty}
    k^m
    \sup_{\substack{\alpha,\beta\\
                     |\alpha|+|\beta|\le |S|\\
                     |\beta|>|R|+ck}}
    \left(
        1-
        \left|
            \inner{
                \widehat{G}^{S}_{\alpha,\beta}
            }{
                \mathrm{PGS}^{S;(R)}_{\alpha,\beta}
            }
        \right|^2
    \right)
    =
    0.
\end{equation}
Likewise,
\begin{equation}
\label{eq:colored_high_alpha_approximation}
    \lim_{k\to\infty}
    k^m
    \sup_{\substack{\alpha,\beta\\
                     |\alpha|+|\beta|\le |S|\\
                     |\alpha|>|L|+ck}}
    \left(
        1-
        \left|
            \inner{
                \widehat{G}^{S}_{\alpha,\beta}
            }{
                \mathrm{PGS}^{S;(L)}_{\alpha,\beta}
            }
        \right|^2
    \right)
    =
    0.
\end{equation}
\end{lemma}

\subsection{Splitting the ground states}
\label{subsec:colored_high_imbalance_splitting}

We prove the high-\(\lvert\beta\rvert\) statement; the
high-\(\lvert\alpha\rvert\) case follows by reflection.  To isolate the
product-state contribution, we partition the walks according to the number of
balanced steps in \(R\).  The zero layer is the desired product state, and the
comparison of successive layers below shows that all remaining layers have
negligible total weight.

Fix color words \(\alpha,\beta\) satisfying
\[
    |\beta|>|R|+ck.
\]
For \(0\le z\le |R|\), let
\[
    G^{S;z}_{\alpha,\beta}
\]
be the set of walks in \(G^{S}_{\alpha,\beta}\) containing exactly \(z\)
balanced steps in \(R\).

These sets form the disjoint partition
\begin{equation}
\label{eq:colored_high_imbalance_partition}
    G^{S}_{\alpha,\beta}
    =
    \bigsqcup_{z=0}^{|R|}
    G^{S;z}_{\alpha,\beta}.
\end{equation}
Consequently,
\begin{equation}
\label{eq:colored_high_imbalance_state_split}
    \ket{G^{S}_{\alpha,\beta}}
    =
    \sum_{z=0}^{|R|}
    \ket{G^{S;z}_{\alpha,\beta}},
    \qquad
    N\!\left(G^{S}_{\alpha,\beta}\right)
    =
    \sum_{z=0}^{|R|}
    N\!\left(G^{S;z}_{\alpha,\beta}\right).
\end{equation}

The zero layer is precisely the product state introduced above.

\begin{proposition}[Identification of the zero layer]
\label{prop:colored_high_imbalance_zero_layer}
Let \(\alpha,\beta\) satisfy
\[
    |\alpha|+|\beta|\le |S|,
    \qquad
    |\beta|>|R|+ck,
\]
and write
\[
    \beta=\beta^-\beta^R,
    \qquad
    |\beta^R|=|R|.
\]
Then
\[
    G^{S;0}_{\alpha,\beta}
    =
    G^{L}_{\alpha,\beta^-}
    \times
    \{u^{\beta^R}\},
\]
and hence
\begin{equation}
\label{eq:colored_high_imbalance_zero_product}
    \ket{\widehat{G}^{S;0}_{\alpha,\beta}}
    =
    \ket{\mathrm{PGS}^{S;(R)}_{\alpha,\beta}}.
\end{equation}
\end{proposition}

\begin{proof}
Since \(|\beta|>|R|\),
the first unbalanced up-step lies in \(L\).  Every unbalanced down-step occurs
before the first unbalanced up-step, so all unbalanced down-steps also lie in
\(L\).  Thus every step in \(R\) is either balanced or an unbalanced up-step.

If a walk belongs to \(G^{S;0}_{\alpha,\beta}\), it has no balanced step in
\(R\), and therefore every step in \(R\) is an unbalanced up-step.  Their
ordered color word must be the suffix \(\beta^R\).  Removing this forced tail
leaves a walk in \(G^{L}_{\alpha,\beta^-}\).  The converse follows by
concatenation.

Since \(u^{\beta^R}\) is fixed and every
\(w_L\in G^L_{\alpha,\beta^-}\) has the same final height, the area weights
factor by a common scalar, so normalization gives
\eqref{eq:colored_high_imbalance_zero_product}.
\end{proof}

\subsection{Suppressing the nonzero balanced-step layers}
\label{subsec:colored_high_imbalance_main_result}

The zero layer has already been identified with the desired product state.
It therefore remains to bound the relative weight of the layers with
\(z\ge1\).  The lowering map below gives a geometric comparison between
successive layers.

\begin{proof}[Proof of
Lemma~\ref{lem:colored_high_imbalance_approximation}]
We again prove the high-\(\lvert\beta\rvert\) statement.  Set
\[
    W_z
    :=
    N\!\left(G^{S;z}_{\alpha,\beta}\right).
\]
By \eqref{eq:colored_high_imbalance_state_split} and
Proposition~\ref{prop:colored_high_imbalance_zero_layer},
\begin{equation}
\label{eq:colored_high_imbalance_overlap_tail}
    1-
    \left|
        \inner{
            \widehat{G}^{S}_{\alpha,\beta}
        }{
            \mathrm{PGS}^{S;(R)}_{\alpha,\beta}
        }
    \right|^2
    =
    \frac{\displaystyle\sum_{z=1}^{|R|}W_z}
         {\displaystyle\sum_{z=0}^{|R|}W_z}.
\end{equation}

For \(0\le z<|R|\), define
\[
    \Theta_z:
    G^{S;z+1}_{\alpha,\beta}
    \longrightarrow
    G^{S;z}_{\alpha,\beta}
\]
using the lowering operation from the proof of
Lemma~\ref{lem:colored_low_imbalance_lowering_map}.  Fix
\(w\in G^{S;z+1}_{\alpha,\beta}\), let \(b_1\) be its rightmost balanced
step, and let \(s_1\) be its first unbalanced up-step. Since a balanced
up-step has a matching down-step to its right, \(b_1\) is either flat or a
balanced down-step. Apply the earlier construction with \(s_1\) as the
distinguished unbalanced up-step: if
\(b_1\) is a balanced down-step, first replace it and its balancing partner
by flat steps, and then exchange \(s_1\) with the resulting flat step at the
position of \(b_1\). We use the same rule for reassigning the colors
of the unbalanced up-steps.

Since \(w\) has \(z+1\) balanced steps in \(R\), the step \(b_1\) lies in
\(R\).  If \(n=|S|\), then
\[
    \operatorname{pos}(s_1)\le n-|\beta|+1,
    \qquad
    \operatorname{pos}(b_1)\ge n-|R|+1.
\]
Thus \(s_1\in L\) and
\begin{equation}
\label{eq:colored_high_imbalance_distance}
    \operatorname{pos}(b_1)-\operatorname{pos}(s_1)
    \ge
    |\beta|-|R|
    >
    ck.
\end{equation}
Because \(s_1\) is the first unbalanced up-step, lowering the profile between
\(s_1\) and \(b_1\) preserves nonnegativity.  The preliminary flattening, when
needed, can only decrease the area further.  Hence
\begin{equation}
\label{eq:colored_high_imbalance_area_drop}
    A\!\left(\Theta_z(w)\right)
    \le
    A(w)-ck.
\end{equation}
After the exchange, the former position of \(s_1\) is a flat step in \(L\),
while the former position of \(b_1\) is an unbalanced up-step in \(R\).
All other balanced steps in \(R\) remain balanced. If a pair was
flattened and its up-step lies in \(R\), that step remains balanced as a
flat step.
Thus the number of balanced steps in \(R\) decreases by exactly one.
Reassigning the unbalanced up-step colors from left to right
according to \(\beta\), as in
Lemma~\ref{lem:colored_low_imbalance_lowering_map}, leaves the two prescribed
unbalanced-step color words equal to \((\alpha,\beta)\).  Therefore
\[
    \Theta_z(w)\in G^{S;z}_{\alpha,\beta}.
\]

The two- or three-position reconstruction from the proof of
Lemma~\ref{lem:colored_low_imbalance_lowering_map} applies here as well. In
the optional flattening case, the only additional choice is the color of the
flattened balanced pair. Hence, for every
\(w'\in G^{S;z}_{\alpha,\beta}\),
\begin{equation}
\label{eq:colored_high_imbalance_preimage_bound}
    \left|\Theta_z^{-1}(w')\right|
    \le
    \binom{|S|}{2}
    +
    s\binom{|S|}{3}
    \le
    (s+1)|S|^3.
\end{equation}

Applying Lemma~\ref{lem:colored_weighted_image_bound} to
\eqref{eq:colored_high_imbalance_area_drop} and
\eqref{eq:colored_high_imbalance_preimage_bound} gives
\begin{equation}
\label{eq:colored_high_imbalance_consecutive_layers}
    W_{z+1}
    \le
    \rho_k W_z,
    \qquad
    \rho_k
    :=
    (s+1)(f_L+f_R+1)^3k^3t^{2ck}.
\end{equation}
Because \(s,f_L,f_R,c\) are fixed and \(t<1\), we have
\(\rho_k\to0\) exponentially fast.  For all sufficiently large \(k\),
\(\rho_k<1\), and iteration of
\eqref{eq:colored_high_imbalance_consecutive_layers} gives, for
\(0\le z\le |R|\),
\[
    W_z\le \rho_k^zW_0.
\]
Therefore
\[
    \sum_{z=1}^{|R|}W_z
    \le
    \frac{\rho_k}{1-\rho_k}W_0.
\]
Together with \eqref{eq:colored_high_imbalance_overlap_tail}, this yields
\begin{equation}
\label{eq:colored_high_imbalance_error_bound}
    1-
    \left|
        \inner{
            \widehat{G}^{S}_{\alpha,\beta}
        }{
            \mathrm{PGS}^{S;(R)}_{\alpha,\beta}
        }
    \right|^2
    \le
    \frac{\rho_k}{1-\rho_k}.
\end{equation}
The right-hand side is independent of the particular color words
\(\alpha,\beta\) and is superpolynomially small in \(k\).  This proves
\eqref{eq:colored_high_beta_approximation}.

The high-\(\lvert\alpha\rvert\) case follows from the left-right reflected
construction.  One uses the leftmost balanced step in \(L\), exchanges it
with the last unbalanced down-step, and reassigns the colors of the
unbalanced down-steps from left to right according to \(\alpha\).  The same
area and preimage bounds apply, proving
\eqref{eq:colored_high_alpha_approximation}.
\end{proof}

\section{Applying the approximations}
\label{sec:colored_implementing_approximations}

\subsection{Imbalance regimes}
\label{subsec:colored_imbalance_regimes}

We apply the low- and high-imbalance approximations to the proper-sector
quantity in Proposition~\ref{prop:colored_fixed_sector_reduction}. The
thresholds overlap, so either estimate applies near the transition, and
together the regimes cover every admissible pair. Write
\[
    p:=|\alpha|,\qquad q:=|\beta|.
\]
In addition to the restrictions imposed in
Section~\ref{sec:colored_low_imbalance}, choose \(b\) and \(c\) so that
\[
    0<b<\frac{c}{2},
    \qquad
    0<c<\frac1{64}.
\]
In particular,
\[
    c<\frac14-2b.
\]

We use the following three regimes, which may overlap:
\begin{itemize}
    \item \(p>(1+c/2)k\), with \(q\ge0\) and \(p+q\le3k\);
    \item \(q>(1+c/2)k\), with \(p\ge0\) and \(p+q\le3k\);
    \item \(p,q<(1+c)k\).
\end{itemize}
Together they cover every pair \(p,q\ge0\) satisfying \(p+q\le3k\).

We treat the two high-imbalance regimes in the next subsection and the
low-imbalance regime in the remainder of the section.

\begin{proposition}[High-imbalance sectors]
\label{prop:colored_implemented_high_imbalance}
One has
\begin{equation}
\label{eq:colored_implemented_high_alpha}
\begin{aligned}
    \lim_{k\to\infty}
    \sup_{\substack{\alpha,\beta\\
                     |\alpha|>(1+c/2)k\\
                     |\alpha|+|\beta|\le3k}}
    \;
    \sup_{\substack{
        \phi_{\alpha,\beta}\in
        \mathcal H^{[1,3k]}_{\alpha,\beta}\cap\range E_k\\
        \|\phi_{\alpha,\beta}\|=1
    }}
    \bra{\phi_{\alpha,\beta}}
        \Pi_{[k+1,3k]}
    \ket{\phi_{\alpha,\beta}}
    =
    0.
\end{aligned}
\end{equation}
Likewise,
\begin{equation}
\label{eq:colored_implemented_high_beta}
\begin{aligned}
    \lim_{k\to\infty}
    \sup_{\substack{\alpha,\beta\\
                     |\beta|>(1+c/2)k\\
                     |\alpha|+|\beta|\le3k}}
    \;
    \sup_{\substack{
        \phi_{\alpha,\beta}\in
        \mathcal H^{[1,3k]}_{\alpha,\beta}\cap\range E_k\\
        \|\phi_{\alpha,\beta}\|=1
    }}
    \bra{\phi_{\alpha,\beta}}
        \Pi_{[k+1,3k]}
    \ket{\phi_{\alpha,\beta}}
    =
    0.
\end{aligned}
\end{equation}
\end{proposition}

\begin{proposition}[Low-imbalance sectors]
\label{prop:colored_implemented_low_imbalance}
One has
\begin{equation}
\label{eq:colored_implemented_low_imbalance}
\begin{aligned}
    \lim_{k\to\infty}
    \sup_{\substack{\alpha,\beta\\
                     |\alpha|,|\beta|<(1+c)k\\
                     |\alpha|+|\beta|\le3k}}
    \;
    \sup_{\substack{
        \phi_{\alpha,\beta}\in
        \mathcal H^{[1,3k]}_{\alpha,\beta}\cap\range E_k\\
        \|\phi_{\alpha,\beta}\|=1
    }}
    \bra{\phi_{\alpha,\beta}}
        \Pi_{[k+1,3k]}
    \ket{\phi_{\alpha,\beta}}
    =
    0.
\end{aligned}
\end{equation}
\end{proposition}

\begin{proposition}
\label{prop:colored_implemented_all_sectors}
Propositions~\ref{prop:colored_implemented_high_imbalance} and
\ref{prop:colored_implemented_low_imbalance} imply
Theorem~\ref{thm:colored_key_asymptotic}.
\end{proposition}

\begin{proof}
If either \(|\alpha|\) or \(|\beta|\) exceeds \((1+c/2)k\), the sector is
covered by Proposition~\ref{prop:colored_implemented_high_imbalance}.
Otherwise,
\[
    |\alpha|,|\beta|
    \le
    (1+c/2)k
    <
    (1+c)k,
\]
and the sector is covered by
Proposition~\ref{prop:colored_implemented_low_imbalance}.
\end{proof}

The proofs of the high- and low-imbalance propositions use the following
decomposition across an intermediate cut.

\begin{lemma}[Three-part decomposition across a cut]
\label{lem:colored_three_part_cut_decomposition}
Let \(S=XY\), and let \(\ket{\phi_{\alpha,\beta}}\) have computational-basis
support in \(G^S_{\alpha,\beta}\) and satisfy
\(\Pi_X\ket{\phi_{\alpha,\beta}}=\ket{\phi_{\alpha,\beta}}\). Then
\(\ket{\phi_{\alpha,\beta}}=\ket I+\ket{II}+\ket{III}\), where
\begin{equation}
\label{eq:colored_general_three_part_decomposition}
\begin{aligned}
\ket I={}&
    \sum_{\eta}
        \ket{\widehat G^X_{\alpha,\eta}}
        \otimes\ket{\psi^1_{\overleftarrow\eta,\beta}},
                                                        \\
\ket{II}={}&
    \sum_{\substack{\alpha',\,\rho\\
                     \alpha=\alpha'\rho\\
                     \rho\ne\varnothing}}
    \sum_{\eta}
        \ket{\widehat G^X_{\alpha',\eta}}
        \otimes\ket{\psi^2_{\overleftarrow\eta\rho,\beta}},
                                                        \\
\ket{III}={}&
    \sum_{\substack{\sigma,\,\beta'\\
                     \beta=\sigma\beta'\\
                     \sigma\ne\varnothing}}
    \sum_{\eta}
        \ket{\widehat G^X_{\alpha,\sigma\eta}}
        \otimes\ket{\psi^3_{\overleftarrow\eta,\beta'}}.
\end{aligned}
\end{equation}
Every sum over \(\eta\) is restricted to color words for which the displayed
local sectors are nonempty. The coefficient vectors live on \(Y\) and need
not be normalized. The three lines have mutually disjoint
computational-basis supports and are supported, respectively, on walks that
attain height zero in both \(X\) and \(Y\), only in \(Y\), and only in \(X\).
Each coefficient vector is supported in the local sector indicated by its
subscript and in the corresponding minimum-location class.
\end{lemma}

\begin{proof}
The condition \(\Pi_X\phi_{\alpha,\beta}=\phi_{\alpha,\beta}\) gives an
orthogonal expansion
\[
    \phi_{\alpha,\beta}
    =
    \sum_{\gamma,\delta}
        \ket{\widehat G^X_{\gamma,\delta}}\otimes
        \ket{\xi^Y_{\gamma,\delta}}
\]
over the one-dimensional ground-state subspaces on \(X\). Group the
computational-basis support of each coefficient vector according to where
height zero is attained.

If height zero is attained in both pieces, the steps paired across the cut have
an ordered color word \(\eta\).  Last-in, first-out matching gives the local
sectors
\[
    (\alpha,\eta)\quad\hbox{on \(X\)},\qquad
    (\overleftarrow\eta,\beta)\quad\hbox{on \(Y\)}.
\]
If height zero is attained only in \(Y\), a nonempty suffix \(\rho\) of the global
unbalanced down-word lies on \(Y\).  Writing
\(\alpha=\alpha'\rho\) gives the second line of
\eqref{eq:colored_general_three_part_decomposition}.  If height zero is
attained only in \(X\), a nonempty prefix \(\sigma\) of the global unbalanced up-word
lies on \(X\); writing \(\beta=\sigma\beta'\) gives the third line.  The
factorizations and the crossing word are fixed by the pairing rule, so
the grouping is unique. The three cases for where the minimum is reached are
mutually exclusive, proving the support and orthogonality statements.
\end{proof}

\subsection{High imbalance}
\label{subsec:colored_implemented_high_imbalance}

In a high-imbalance sector, the approximation from
Section~\ref{sec:colored_high_imbalance} forces a fixed string of unbalanced
steps on one outer block.  This converts global orthogonality into the required
bound for the opposite ground-space projector.  We prove the
large-\(\lvert\alpha\rvert\) case directly and obtain the
large-\(\lvert\beta\rvert\) case by reflection.

For the large-\(|\alpha|\) case, fix color words
\(\alpha,\beta\) satisfying
\[
    |\alpha|>(1+c/2)k,
    \qquad
    |\alpha|+|\beta|\le3k,
\]
and a normalized vector
\[
    \phi_{\alpha,\beta}\in\range E_k.
\]
Since
\[
    \Pi_{[1,3k]}\phi_{\alpha,\beta}=0
\]
and \(\phi_{\alpha,\beta}\) belongs to the fixed global sector
\((\alpha,\beta)\), we have
\begin{equation}
\label{eq:colored_high_alpha_global_orthogonality}
    \inner{
        \widehat{G}^{[1,3k]}_{\alpha,\beta}
    }{
        \phi_{\alpha,\beta}
    }
    =
    0.
\end{equation}

Write
\[
    \alpha=\alpha^{\mathrm L}\alpha^+,
    \qquad
    |\alpha^{\mathrm L}|=k,
\]
and define
\begin{equation}
\label{eq:colored_forced_left_projection}
    Q_{\alpha^{\mathrm L}}
    :=
    \left(
        \ket{d^{\alpha^{\mathrm L}}}
        \bra{d^{\alpha^{\mathrm L}}}
    \right)_{[1,k]}.
\end{equation}

Apply Lemma~\ref{lem:colored_high_imbalance_approximation}, with \(c/2\) as
its fixed excess parameter, to the split
\[
    [1,3k]=[1,k]\cup[k+1,3k].
\]
The state
\begin{equation}
\label{eq:colored_global_high_alpha_product}
    \ket{\chi_{\alpha,\beta}}
    :=
    \ket{d^{\alpha^{\mathrm L}}}_{[1,k]}
    \otimes
    \ket{\widehat{G}^{[k+1,3k]}_{\alpha^+,\beta}}
\end{equation}
uniformly superpolynomially approximates
\(\ket{\widehat{G}^{[1,3k]}_{\alpha,\beta}}\).
The normalized walk states have nonnegative amplitudes in the computational
basis and hence nonnegative overlap. For normalized states \(u,v\) with
\(\inner{u}{v}\ge0\),
\[
    \|u-v\|^2\le2\bigl(1-|\inner{u}{v}|^2\bigr).
\]
Thus this approximation, and the high-imbalance approximations used below,
also hold uniformly in norm.

On the fixed global sector \((\alpha,\beta)\), projecting \([1,k]\) onto
\(d^{\alpha^{\mathrm L}}\) leaves only the local sector
\((\alpha^+,\beta)\) on \([k+1,3k]\).  Consequently,
\begin{equation}
\label{eq:colored_forced_left_rank_one_identity}
    \bra{\phi_{\alpha,\beta}}
        Q_{\alpha^{\mathrm L}}\Pi_{[k+1,3k]}
    \ket{\phi_{\alpha,\beta}}
    =
    \left|
        \inner{
            \chi_{\alpha,\beta}
        }{
            \phi_{\alpha,\beta}
        }
    \right|^2.
\end{equation}
Combining the approximation with
\eqref{eq:colored_high_alpha_global_orthogonality} gives
\begin{equation}
\label{eq:colored_forced_left_expectation_vanishes}
\begin{aligned}
    \lim_{k\to\infty}
    \sup_{\substack{\alpha,\beta\\
                     |\alpha|>(1+c/2)k\\
                     |\alpha|+|\beta|\le3k}}
    \;
    \sup_{\substack{
        \phi_{\alpha,\beta}\in
        \mathcal H^{[1,3k]}_{\alpha,\beta}\cap\range E_k\\
        \|\phi_{\alpha,\beta}\|=1
    }}
    \bra{\phi_{\alpha,\beta}}
        Q_{\alpha^{\mathrm L}}\Pi_{[k+1,3k]}
    \ket{\phi_{\alpha,\beta}}
    =
    0.
\end{aligned}
\end{equation}
This argument takes place inside a fixed global sector, where the relevant
ground-state projector is rank one.  Thus no sum over the exponentially many
global color sectors occurs.

The remaining estimates use
\[
    \Pi_{[1,2k]}\phi_{\alpha,\beta}
    =
    \phi_{\alpha,\beta}.
\]
Apply Lemma~\ref{lem:colored_three_part_cut_decomposition} with
\(X=[1,2k]\) and \(Y=[2k+1,3k]\).  All sums over \(\nu\) below run over
the color words for which the indicated sectors are nonempty:
\begin{equation}
\label{eq:colored_high_alpha_three_part_decomposition}
\begin{aligned}
    \ket{\phi_{\alpha,\beta}}
    ={}&
    \sum_{\nu}
        \ket{\widehat{G}^{[1,2k]}_{\alpha,\nu}}
        \otimes
        \ket{\psi^1_{\overleftarrow{\nu},\beta}}
                                                        \\
    &+
    \sum_{\substack{\alpha',\,\rho\\
                     \alpha=\alpha'\rho\\
                     \rho\ne\varnothing}}
    \sum_{\nu}
        \ket{\widehat{G}^{[1,2k]}_{\alpha',\nu}}
        \otimes
        \ket{\psi^2_{\overleftarrow{\nu}\rho,\beta}}
                                                        \\
    &+
    \sum_{\substack{\sigma,\,\beta'\\
                     \beta=\sigma\beta'\\
                     \sigma\ne\varnothing}}
    \sum_{\nu}
        \ket{\widehat{G}^{[1,2k]}_{\alpha,\sigma\nu}}
        \otimes
        \ket{\psi^3_{\overleftarrow{\nu},\beta'}}.
\end{aligned}
\end{equation}
The coefficient vectors live on \([2k+1,3k]\), need not be normalized, and
retain the three minimum-location restrictions stated in
Lemma~\ref{lem:colored_three_part_cut_decomposition}.  In particular, the
three lines have disjoint computational-basis supports.

Denote the three lines of
\eqref{eq:colored_high_alpha_three_part_decomposition} by
\(\ket{I}\), \(\ket{II}\), and \(\ket{III}\), respectively.  Every
\([1,2k]\)-ground state occurring in \(I\) or \(III\) has left imbalance
word \(\alpha\). By
Lemma~\ref{lem:colored_high_imbalance_approximation}, again with excess
parameter \(c/2\), each such state is approximated by a state whose first
\(k\) sites are \(d^{\alpha^{\mathrm L}}\). The approximating state
therefore belongs to \(\range Q_{\alpha^{\mathrm L}}\).

Let \(\varepsilon_k=o(1)\) be a uniform bound for these norm errors; it may be
chosen superpolynomially small. The same orthogonality argument used to prove
the first bound in Lemma~\ref{lem:colored_low_interface_approximations}
(see also \cite[Lemma~B.6]{andrei2022spin}) shows that the replacements
change \(\ket I\) by at most \(\varepsilon_k\|I\|\).
The same argument applies to \(III\) after grouping terms with the same
\([1,2k]\)-sector label.  Their coefficient vectors lie in orthogonal
sectors on \([2k+1,3k]\).  Every product approximant belongs to
\(\range Q_{\alpha^{\mathrm L}}\), so
\begin{equation}
\label{eq:colored_high_alpha_outer_Q_error}
    \left\|\left(\mathbf 1-Q_{\alpha^{\mathrm L}}\right)\ket I\right\|
    \le\varepsilon_k\|I\|,
    \qquad
    \left\|\left(\mathbf 1-Q_{\alpha^{\mathrm L}}\right)\ket{III}\right\|
    \le\varepsilon_k\|III\|.
\end{equation}
The orthogonality of \(I,II,III\) and
\(\|\phi_{\alpha,\beta}\|=1\) imply \(\|I\|,\|III\|\le1\).  Thus no factor
counting interface color words appears.

For the remaining term, set
\begin{equation}
\label{eq:colored_high_alpha_IIb_definition}
    \ket{II_b}
    :=
    \left(\mathbf 1-Q_{\alpha^{\mathrm L}}\right)\ket{II}.
\end{equation}

We isolate the estimate for the part orthogonal to the fixed left block.

\begin{lemma}[Suppression of the \(II_b\) term]
\label{lem:colored_high_alpha_IIb}
Let \(\ket{II_b}\) be the vector defined in
\eqref{eq:colored_high_alpha_IIb_definition} from the decomposition
\eqref{eq:colored_high_alpha_three_part_decomposition}. Then
\begin{equation}
\label{eq:colored_high_alpha_IIb_estimate}
\begin{aligned}
    \lim_{k\to\infty}
    \sup_{\substack{\alpha,\beta\\
                     |\alpha|>(1+c/2)k\\
                     |\alpha|+|\beta|\le3k}}
    \;
    \sup_{\substack{
        \phi_{\alpha,\beta}\in
        \mathcal H^{[1,3k]}_{\alpha,\beta}\cap\range E_k\\
        \|\phi_{\alpha,\beta}\|=1
    }}
    \left\|
        \Pi_{[k+1,3k]}\ket{II_b}
    \right\|
    =
    0.
\end{aligned}
\end{equation}
\end{lemma}

The proof of Lemma~\ref{lem:colored_high_alpha_IIb} is given in
Appendix~\ref{app:colored_high_alpha_IIb}.

\begin{proof}[Proof of
Proposition~\ref{prop:colored_implemented_high_imbalance}]
The projections \(Q_{\alpha^{\mathrm L}}\) and
\(\Pi_{[k+1,3k]}\) commute.  Hence
\[
    \left\|
        \Pi_{[k+1,3k]}Q_{\alpha^{\mathrm L}}
        \phi_{\alpha,\beta}
    \right\|^2
    =
    \bra{\phi_{\alpha,\beta}}
        Q_{\alpha^{\mathrm L}}\Pi_{[k+1,3k]}
    \ket{\phi_{\alpha,\beta}}
    =o(1)
\]
uniformly in the large-\(|\alpha|\) regime, by
\eqref{eq:colored_forced_left_expectation_vanishes}.

The exact decomposition of \(\ket{\phi_{\alpha,\beta}}\) can be written as
\[
    \ket{\phi_{\alpha,\beta}}
    =Q_{\alpha^{\mathrm L}}\ket{\phi_{\alpha,\beta}}
     +\left(\mathbf 1-Q_{\alpha^{\mathrm L}}\right)\ket I
     +\ket{II_b}
     +\left(\mathbf 1-Q_{\alpha^{\mathrm L}}\right)\ket{III}.
\]
The triangle inequality, \(\|\Pi_{[k+1,3k]}\|=1\),
\eqref{eq:colored_high_alpha_outer_Q_error}, and
Lemma~\ref{lem:colored_high_alpha_IIb} now give
\[
\begin{aligned}
    \|\Pi_{[k+1,3k]}\phi_{\alpha,\beta}\|
    \le{}&
    \|\Pi_{[k+1,3k]}Q_{\alpha^{\mathrm L}}
        \phi_{\alpha,\beta}\|
    +\varepsilon_k\|I\|                                    \\
    &+\|\Pi_{[k+1,3k]}II_b\|
    +\varepsilon_k\|III\|
    \longrightarrow0
\end{aligned}
\]
uniformly in the same regime.  This proves
\eqref{eq:colored_implemented_high_alpha}.

Both \(E_k\) and
\(T_k:=\Pi_{[k+1,3k]}E_k\) preserve
\(\mathcal H^{[1,3k]}_{\alpha,\beta}\).  The preceding
large-\(|\alpha|\) estimate is therefore equivalent to
\[
    \left\|
        T_k\big|_{\mathcal H^{[1,3k]}_{\alpha,\beta}}
    \right\|
    \longrightarrow 0.
\]

We obtain the large-\(|\beta|\) estimate by reflection.  Let
\(\mathcal R\) reverse the order of the chain and interchange
\(u^a\leftrightarrow d^a\) for every color \(a\).  Then
\[
    \mathcal R\mathcal H^{[1,3k]}_{\alpha,\beta}
    =
    \mathcal H^{[1,3k]}_{\overleftarrow{\beta},\overleftarrow{\alpha}}.
\]
Reflection interchanges the two length-\(2k\) interval projectors and fixes the
full-chain projector.  Since the full-chain ground space is contained in both
interval ground spaces,
\[
    \mathcal R T_k\mathcal R^\dagger
    =\Pi_{[1,2k]}\left(\Pi_{[k+1,3k]}-\Pi_{[1,3k]}\right)
    =\left[\Pi_{[k+1,3k]}
        \left(\Pi_{[1,2k]}-\Pi_{[1,3k]}\right)\right]^\dagger
    =T_k^\dagger.
\]
Both \(T_k\) and \(T_k^\dagger\) preserve every global color sector.
Therefore, unitary invariance of the operator norm and
\(\|A^\dagger\|=\|A\|\) give
\[
\begin{aligned}
    \|T_k|_{\mathcal H^{[1,3k]}_{\alpha,\beta}}\|
    &=
    \|T_k^\dagger|_{
        \mathcal H^{[1,3k]}_{\overleftarrow\beta,\overleftarrow\alpha}}\|\\
    &=
    \|T_k|_{
        \mathcal H^{[1,3k]}_{\overleftarrow\beta,\overleftarrow\alpha}}\|.
\end{aligned}
\]
If \(|\beta|>(1+c/2)k\), then
\(|\overleftarrow{\beta}|>(1+c/2)k\).  Hence the right-hand side converges
uniformly to zero by the large-\(|\alpha|\) estimate already proved.  This
proves \eqref{eq:colored_implemented_high_beta}.
\end{proof}

\subsection{Low imbalance: reduction to the first term}
\label{subsec:colored_implemented_low_reduction}

The low-imbalance proof first decomposes
\(\phi_{\alpha,\beta}\) according to where height zero is attained
relative to the cut \(AB|C\), and then truncates the first component to
interface words of length less than \(bk\). The approximation lemmas show
that the resulting tail and the other two components have negligible
\(BC\)-ground-space projection. This
reduces the proof to the truncated first term treated in the next subsection.

We retain the parameter choice
\begin{equation}
\label{eq:colored_low_parameter_choice}
    0<c<\frac1{64},
    \qquad
    0<b<\frac c2.
\end{equation}
These constants are fixed before taking \(k\to\infty\).

Fix color words \(\alpha,\beta\) and a normalized vector
\(\phi_{\alpha,\beta}\in\range E_k\) in the regime
\[
    p:=|\alpha|<(1+c)k,
    \qquad
    q:=|\beta|<(1+c)k.
\]
Introduce the consecutive intervals
\[
    A=[1,(1+2c)k],
    \qquad
    B=[(1+2c)k+1,(2-2c)k],
    \qquad
    C=[(2-2c)k+1,3k].
\]
Thus
\[
    |A|=|C|=(1+2c)k,
    \qquad
    |B|=(1-4c)k.
\]
The restrictions on \(b,c\) imply
\[
    1+c<1+2c-b,
    \qquad
    2b<1-4c,
    \qquad
    1+c<2-2c-b.
\]
The first inequality controls the prescribed imbalance on the outer blocks
\(A\) and \(C\), the second makes every interface length below \(bk\)
admissible on \(B\), and the third controls the left imbalance on \(AB\).
Hence Lemma~\ref{lem:colored_low_imbalance_approximation} applies, with the
same cutoff \(bk\), to all the \(AB|C\), \(A|B\), and \(B|C\) splittings
used below.

Since \(AB\subseteq[1,2k]\) and
\(\Pi_{[1,2k]}\phi_{\alpha,\beta}=\phi_{\alpha,\beta}\), we have
\[
    \Pi_{AB}\phi_{\alpha,\beta}=\phi_{\alpha,\beta}.
\]
Also, since \([k+1,3k]\supseteq BC\), frustration freeness gives
\[
    \range\Pi_{[k+1,3k]}
    \subseteq
    \range\Pi_{BC},
\]
and hence
\begin{equation}
\label{eq:colored_low_target_reduction}
    \bra{\phi_{\alpha,\beta}}
        \Pi_{[k+1,3k]}
    \ket{\phi_{\alpha,\beta}}
    \le
    \bra{\phi_{\alpha,\beta}}
        \Pi_{BC}
    \ket{\phi_{\alpha,\beta}}.
\end{equation}
Finally,
\begin{equation}
\label{eq:colored_low_global_orthogonality}
    \inner{
        \widehat G^{[1,3k]}_{\alpha,\beta}
    }{
        \phi_{\alpha,\beta}
    }
    =0,
\end{equation}
because \(\Pi_{[1,3k]}\phi_{\alpha,\beta}=0\).

Apply Lemma~\ref{lem:colored_three_part_cut_decomposition} across \(AB|C\).
Writing the interface word as \(\eta\in[s]^v\) gives
\begin{equation}
\label{eq:colored_low_three_part_decomposition}
\begin{aligned}
    \ket{\phi_{\alpha,\beta}}
    ={}&
    \sum_{v\ge0}\sum_{\eta\in[s]^v}
        \ket{\widehat G^{AB}_{\alpha,\eta}}
        \otimes
        \ket{\psi^1_{\overleftarrow\eta,\beta}}
                                                        \\
    &+
    \sum_{\substack{\alpha',\,\rho\\
                     \alpha=\alpha'\rho\\
                     \rho\ne\varnothing}}
    \sum_{v\ge0}\sum_{\eta\in[s]^v}
        \ket{\widehat G^{AB}_{\alpha',\eta}}
        \otimes
        \ket{\psi^2_{\overleftarrow\eta\rho,\beta}}
                                                        \\
    &+
    \sum_{\substack{\sigma,\,\beta'\\
                     \beta=\sigma\beta'\\
                     \sigma\ne\varnothing}}
    \sum_{v\ge0}\sum_{\eta\in[s]^v}
        \ket{\widehat G^{AB}_{\alpha,\sigma\eta}}
        \otimes
        \ket{\psi^3_{\overleftarrow\eta,\beta'}}.
\end{aligned}
\end{equation}
All sums run only over nonempty sectors. The three lines
have disjoint computational-basis supports and correspond, respectively, to
walks attaining height zero in both \(AB\) and \(C\), only in \(C\), and
only in \(AB\). Their coefficient vectors on \(C\) need not be normalized
and retain these minimum-location restrictions, which are used in
Appendix~\ref{app:colored_low_reduction}.

Denote the three lines of
\eqref{eq:colored_low_three_part_decomposition} by \(I,II,III\).  Split
\begin{equation}
\label{eq:colored_low_I_split}
    \ket I
    =
    \ket{I_{\mathrm{low}}}
    +
    \ket{I_{\mathrm{tail}}},
\end{equation}
where
\begin{equation}
\label{eq:colored_low_I_low}
    \ket{I_{\mathrm{low}}}
    :=
    \sum_{0\le v<bk}\sum_{\eta\in[s]^v}
        \ket{\widehat G^{AB}_{\alpha,\eta}}
        \otimes
        \ket{\psi^1_{\overleftarrow\eta,\beta}},
\end{equation}
and \(I_{\mathrm{tail}}\) contains the terms with \(v\ge bk\).

The following sectorwise reduction uses only the low- and high-imbalance
approximation lemmas and support orthogonality. The normalization argument
begins in the next subsection.

\begin{lemma}[Reduction to the low-interface first term]
\label{lem:colored_low_reduction}
Under \eqref{eq:colored_low_parameter_choice}, uniformly over all color words
satisfying
\[
    |\alpha|,|\beta|<(1+c)k
\]
and all normalized \(\phi_{\alpha,\beta}\in\range E_k\),
\[
    \|\Pi_{BC}I_{\mathrm{tail}}\|
    +
    \|\Pi_{BC}II\|
    +
    \|\Pi_{BC}III\|
    =o(1).
\]
Consequently,
\begin{equation}
\label{eq:colored_low_reduction}
    \bra{\phi_{\alpha,\beta}}\Pi_{BC}\ket{\phi_{\alpha,\beta}}
    =
    \bra{I_{\mathrm{low}}}\Pi_{BC}\ket{I_{\mathrm{low}}}
    +o(1)
\end{equation}
uniformly.
\end{lemma}

The proof of Lemma~\ref{lem:colored_low_reduction} is given in
Appendix~\ref{app:colored_low_reduction}.  Orthogonality of the four pieces
in \eqref{eq:colored_low_I_split} and
\eqref{eq:colored_low_three_part_decomposition} implies, in particular,
\begin{equation}
\label{eq:colored_low_piece_norms}
    \|I_{\mathrm{low}}\|,
    \|I_{\mathrm{tail}}\|,
    \|II\|,
    \|III\|
    \le1.
\end{equation}

\subsection{Low imbalance: estimate of the first term}
\label{subsec:colored_implemented_low_first_term}

We now bound the remaining low-interface term. A rank-one approximation
for the middle-block normalization shows that a small global overlap gives
a small \(BC\)-ground-space weight.

We first state this normalization estimate.  Its proof is independent of the
finite-size reduction and is given in
Section~\ref{app:colored_rank_one_normalization}. For all sufficiently
large \(k\) and any \(\gamma\in[s]^r\), \(\eta\in[s]^v\) with
\(0\le r,v<bk\), equation~\eqref{eq:colored_interval_normalization} gives
\[
    M^B_{r,v}
    =
    N\!\left(G^B_{\gamma,\eta}\right)
    =
    \bigl\|\ket{G^B_{\gamma,\eta}}\bigr\|^2.
\]
Thus \(M^B_{r,v}\) is the squared norm of the unnormalized open-chain
ground state on \(B\) with \(r\) unbalanced down-steps on the left and
\(v\) unbalanced up-steps on the right.  It depends only on \(r,v\), not
on the particular color words \(\gamma,\eta\).

\begin{lemma}[Relative rank-one normalization estimate]
\label{lem:colored_middle_block_rank_one}
With \(B\) and \(b,c\) as in
Subsection~\ref{subsec:colored_implemented_low_reduction}, the middle-block
normalization can be approximated by a product, with one factor depending
on the number of unbalanced down-steps and the other on the number of
unbalanced up-steps. More precisely, there is a nonnegative
sequence \(\delta_k=o(1)\), depending only on the fixed parameters \(s,t,b,c\), such
that for every sufficiently large \(k\) there exist positive families
\[
    \{a^B_{k,r}\}_{0\le r<bk},
    \qquad
    \{b^B_{k,v}\}_{0\le v<bk},
\]
and real numbers
\[
    \{\Delta_{r,v}\}_{0\le r,v<bk}
\]
for which
\begin{equation}
\label{eq:colored_middle_block_rank_one}
    M^B_{r,v}
    =
    a^B_{k,r}b^B_{k,v}(1+\Delta_{r,v}),
    \qquad
    \sup_{0\le r,v<bk}|\Delta_{r,v}|
    \le\delta_k.
\end{equation}
Thus, viewed as a matrix indexed by \(r,v<bk\), \(M^B_{r,v}\) is uniformly
approximated in relative error by a rank-one matrix. The estimate is uniform
under the rounding convention above. Moreover,
\eqref{eq:colored_low_parameter_choice} gives \(1-4c-2b>0\), and
\[
    |B|-r-v
    \ge
    \frac{1-4c-2b}{2}\,k.
\]
Thus the unused length in \(B\) grows linearly with \(k\), and the proof in
fact gives an exponentially decaying choice of \(\delta_k\).
\end{lemma}

\begin{proof}[Proof of
Proposition~\ref{prop:colored_implemented_low_imbalance}, first part]
Fix arbitrary \(\alpha,\beta\) and
\(\phi_{\alpha,\beta}\) as in the preceding subsection, and retain all of
its notation.  It remains to estimate the first term in
\eqref{eq:colored_low_reduction}.

We first approximate the retained vector and the global and \(BC\)-ground
states. We then compute the resulting overlap and projected weight, compare
them using the rank-one estimate, and use global orthogonality to conclude.

If \(\|I_{\mathrm{low}}\|=0\), the desired estimate follows immediately from
Lemma~\ref{lem:colored_low_reduction}. Hence suppose
\(\|I_{\mathrm{low}}\|>0\), and define
\begin{equation}
\label{eq:colored_low_phi_prime}
    \ket{\phi'_{\alpha,\beta}}
    :=
    \frac{1}{\|I_{\mathrm{low}}\|}\ket{I_{\mathrm{low}}}
    =
    \sum_{0\le v<bk}\sum_{\eta\in[s]^v}
        \ket{\widehat G^{AB}_{\alpha,\eta}}
        \otimes
        \ket{\xi^C_{\overleftarrow\eta,\beta}},
\end{equation}
where
\[
    \ket{\xi^C_{\overleftarrow\eta,\beta}}
    :=
    \|I_{\mathrm{low}}\|^{-1}\ket{\psi^1_{\overleftarrow\eta,\beta}}.
\]
Distinct \(\eta\)'s label orthogonal \(AB\)-sectors, and therefore
\begin{equation}
\label{eq:colored_low_xi_normalization}
    \sum_{0\le v<bk}\sum_{\eta\in[s]^v}
        \|\xi^C_{\overleftarrow\eta,\beta}\|^2
    =1.
\end{equation}

Apply the low-imbalance approximation to each \(AB\)-ground state across
\(A|B\), and define the normalized vector
\begin{equation}
\label{eq:colored_low_Aphi}
    \ket{A\phi_{\alpha,\beta}}
    :=
    \sum_{0\le v<bk}\sum_{\eta\in[s]^v}
        \ket{\widehat G^{AB,<bk}_{\alpha,\eta}}
        \otimes
        \ket{\xi^C_{\overleftarrow\eta,\beta}}.
\end{equation}
Here \(A\) indicates the approximation across \(A|B\); it does not denote
an operator acting on \(\phi_{\alpha,\beta}\).
The set \(G^{AB,<bk}_{\alpha,\eta}\) is defined by
\eqref{eq:colored_low_interface_set} for the split \(AB=A\cup B\).  Its
normalization is
\begin{equation}
\label{eq:colored_low_AB_normalization}
    \mathcal N^{AB}_{p,v}
    :=N\!\left(G^{AB,<bk}_{\alpha,\eta}\right)
    =\sum_{0\le r<bk}s^rM^A_{p,r}M^B_{r,v},
    \qquad |\eta|=v.
\end{equation}
Thus
\begin{equation}
\label{eq:colored_low_Aphi_expansion}
\begin{aligned}
    \ket{A\phi_{\alpha,\beta}}
    ={}&
    \sum_{r,v<bk}
    \sum_{\rho\in[s]^r}
    \sum_{\eta\in[s]^v}
        \ket{G^A_{\alpha,\rho}}
        \otimes
        \ket{G^B_{\overleftarrow\rho,\eta}}
        \otimes
        \ket{\chi^C_{\overleftarrow\eta,\beta}},
\end{aligned}
\end{equation}
where
\begin{equation}
\label{eq:colored_low_chi_definition}
    \ket{\chi^C_{\overleftarrow\eta,\beta}}
    :=
    \frac{
        \ket{\xi^C_{\overleftarrow\eta,\beta}}
    }{
        \sqrt{\mathcal N^{AB}_{p,v}}
    },
    \qquad |\eta|=v.
\end{equation}
The vector \(A\phi_{\alpha,\beta}\) is normalized: this follows
directly from \eqref{eq:colored_low_Aphi},
\eqref{eq:colored_low_xi_normalization}, and orthogonality of distinct
\(AB\)-sectors.

For each \(\eta\in[s]^v\), decompose the last factor in
\eqref{eq:colored_low_Aphi_expansion} into its component along the
one-dimensional ground-state subspace of its \(C\)-sector and its orthogonal
residual. Since \(\ket{G^C_{\overleftarrow\eta,\beta}}\) is unnormalized and has squared norm
\(M^C_{v,q}\), the corresponding projection coefficient and residual are
\begin{equation}
\label{eq:colored_low_c_eta}
    c_\eta
    :=
    \frac{
        \inner{G^C_{\overleftarrow\eta,\beta}}
              {\chi^C_{\overleftarrow\eta,\beta}}
    }{M^C_{v,q}},
    \qquad
    \ket{\chi^{C,\perp}_{\overleftarrow\eta,\beta}}
    :=
    \ket{\chi^C_{\overleftarrow\eta,\beta}}
    -
    c_\eta\ket{G^C_{\overleftarrow\eta,\beta}}.
\end{equation}
Then
\[
    \inner{
        G^C_{\overleftarrow\eta,\beta}
    }{
        \chi^{C,\perp}_{\overleftarrow\eta,\beta}
    }
    =0.
\]
This definition remains valid when the orthogonal complement of the ground
state inside the sector is zero.  Define
\begin{equation}
\label{eq:colored_low_Cv_Dv}
    C_v:=\sum_{\eta\in[s]^v}c_\eta,
    \qquad
    D_v:=
    \sum_{\eta\in[s]^v}
    \left(
        |c_\eta|^2
        +
        \frac{\|\chi^{C,\perp}_{\overleftarrow\eta,\beta}\|^2}
             {M^C_{v,q}}
    \right).
\end{equation}
Cauchy--Schwarz gives
\begin{equation}
\label{eq:colored_low_Cv_bound}
    |C_v|^2
    \le
    s^v\sum_{\eta\in[s]^v}|c_\eta|^2
    \le
    s^vD_v.
\end{equation}
Taking the squared norm in
\eqref{eq:colored_low_Aphi_expansion} and using
\(\|A\phi_{\alpha,\beta}\|=1\) gives the exact identity
\begin{equation}
\label{eq:colored_low_Aphi_normalization}
    1
    =
    \sum_{r,v<bk}
        s^rM^A_{p,r}M^B_{r,v}M^C_{v,q}D_v.
\end{equation}

The truncated full-chain ground-state sum has squared norm
\begin{equation}
\label{eq:colored_low_FGS_normalization}
    AN_{p,q}
    :=
    \sum_{r,v<bk}
        s^{r+v}
        M^A_{p,r}M^B_{r,v}M^C_{v,q}.
\end{equation}
Define the corresponding normalized approximate full ground state by
\begin{equation}
\label{eq:colored_low_FGS}
\begin{aligned}
    \ket{FGS_{\alpha,\beta}}
    &:={}
    \frac{1}{\sqrt{AN_{p,q}}}
    \sum_{r,v<bk}
    \sum_{\rho\in[s]^r}
    \sum_{\eta\in[s]^v}
        \ket{G^A_{\alpha,\rho}}
        \otimes
        \ket{G^B_{\overleftarrow\rho,\eta}}
        \otimes
        \ket{G^C_{\overleftarrow\eta,\beta}}.
\end{aligned}
\end{equation}
Its overlap with \(A\phi_{\alpha,\beta}\) is
\begin{equation}
\label{eq:colored_low_overlap}
    \mathcal O_k
    :=\inner{FGS_{\alpha,\beta}}{A\phi_{\alpha,\beta}}
    =
    \frac{
        \displaystyle
        \sum_{r,v<bk}s^rM^A_{p,r}M^B_{r,v}M^C_{v,q}C_v
    }{\sqrt{AN_{p,q}}}.
\end{equation}

We next define the approximate \(BC\)-ground-space weight. For
\(\rho\in[s]^r\), the normalized low-interface approximation in the
\(BC\)-sector \((\overleftarrow\rho,\beta)\) is
\begin{equation}
\label{eq:colored_low_BC_truncated_state}
\begin{aligned}
    \ket{\widehat G^{BC,<bk}_{\overleftarrow\rho,\beta}}
    &:={}
    \frac{1}{\sqrt{AN^{BC}_{r,q}}}
    \sum_{0\le v<bk}\sum_{\eta\in[s]^v}
        \ket{G^B_{\overleftarrow\rho,\eta}}
        \otimes
        \ket{G^C_{\overleftarrow\eta,\beta}},             \\
    AN^{BC}_{r,q}
    &:={}
    \sum_{0\le v<bk}
        s^vM^B_{r,v}M^C_{v,q}.
\end{aligned}
\end{equation}
Define the following operator on \(\mathcal H_B\otimes\mathcal H_C\):
\begin{equation}
\label{eq:colored_low_BC_approximate_projector}
    \widetilde\Pi_{BC}
    :=
    \sum_{0\le r<bk}\sum_{\rho\in[s]^r}
        \ket{\widehat G^{BC,<bk}_{\overleftarrow\rho,\beta}}
        \bra{\widehat G^{BC,<bk}_{\overleftarrow\rho,\beta}}.
\end{equation}
Different \(\rho\)'s label orthogonal \(BC\)-sectors, so
\(\widetilde\Pi_{BC}\) is an orthogonal projector. It vanishes on the
orthogonal complement of the sectors appearing in the sum. For fixed
\(\rho\), orthogonality of the \(B|C\) sectors
indexed by \(\eta\) gives the inner overlap sum below.  Its squared modulus
is multiplied by
\(\|G^A_{\alpha,\rho}\|^2=M^A_{p,r}\), and summing over the \(s^r\)
choices of \(\rho\) gives the prefactor \(s^r\). Consequently, the approximate
\(BC\)-ground-space weight of \(A\phi_{\alpha,\beta}\) is
\begin{equation}
\label{eq:colored_low_projected_weight}
    \mathcal E_k
    :=\bra{A\phi_{\alpha,\beta}}\widetilde\Pi_{BC}
        \ket{A\phi_{\alpha,\beta}}
    =
    \sum_{0\le r<bk}
        s^r\frac{M^A_{p,r}}{AN^{BC}_{r,q}}
        \left|
            \sum_{0\le v<bk}M^B_{r,v}M^C_{v,q}C_v
        \right|^2.
\end{equation}

We now compare these two quantities. We prove
\[
    \mathcal E_k
    \le
    (1+o(1))|\mathcal O_k|^2+o(1).
\]
Global orthogonality will bound \(\|I_{\mathrm{low}}\|\,|\mathcal O_k|\).
Multiplying the displayed bound on \(\mathcal E_k\) by
\(\|I_{\mathrm{low}}\|^2\) will then give
\(\|I_{\mathrm{low}}\|^2\mathcal E_k=o(1)\). We suppress the remaining
parameters; all bounds below are uniform.

In \(\mathcal O_k\), the \(r\)-sector amplitudes are summed before taking the
squared modulus. In \(\mathcal E_k\), their squared moduli are summed.
Thus cancellation can make \(\mathcal O_k\) small without making
\(\mathcal E_k\) small.

The rank-one form of \(M^B_{r,v}\) rules out this cancellation problem. For this
calculation, abbreviate
\[
    a^B_r:=a^B_{k,r},\qquad b^B_v:=b^B_{k,v}.
\]
Under exact factorization,
\[
    M^B_{r,v}=a^B_rb^B_v,
\]
the remaining \(v\)-dependent parts of the sector normalization and overlap
become independent of \(r\) after the factor \(a^B_r\) is extracted.  Direct
substitution then gives
\[
    \mathcal E_k=|\mathcal O_k|^2.
\]
Lemma~\ref{lem:colored_middle_block_rank_one} controls the factorization error
uniformly by \(\delta_k=o(1)\).
The following lemma bounds the error in this identity.
\renewcommand{\qedsymbol}{}
\end{proof}

\begin{lemma}[Stability of the retained term]
\label{lem:colored_approximate_factorization_stability}
Assume \eqref{eq:colored_middle_block_rank_one},
\eqref{eq:colored_low_Cv_bound}, and
\eqref{eq:colored_low_Aphi_normalization}.  Then, for all sufficiently large
\(k\), the quantities \(\mathcal O_k\) and \(\mathcal E_k\) defined in
\eqref{eq:colored_low_overlap} and
\eqref{eq:colored_low_projected_weight} satisfy
\begin{equation}
\label{eq:colored_low_quantitative_separability}
    \mathcal E_k
    \le
    \frac{1+\delta_k}{1-\delta_k}|\mathcal O_k|^2
    +
    \frac{\delta_k^2}{(1-\delta_k)^2}.
\end{equation}
\end{lemma}

\begin{proof}
We first rewrite the overlap and projected weight using the approximate
factorization. We then control the normalization factors and apply a
weighted-variance estimate.

Since \(\delta_k=o(1)\), we have \(\delta_k<1\) for all sufficiently large
\(k\).  Abbreviate
\[
    a^B_r:=a^B_{k,r},
    \qquad
    b^B_v:=b^B_{k,v},
\]
and set
\[
    u_r:=s^rM^A_{p,r}a^B_r,
    \qquad
    w_v:=b^B_vM^C_{v,q},
\]
\[
    z_r:=\sum_{v<bk}w_v(1+\Delta_{r,v})C_v,
    \qquad
    z:=\sum_{v<bk}w_vC_v.
\]
The parameter bounds ensure that \(u_r\) and \(w_v\) are positive.
Substitution into \eqref{eq:colored_low_FGS_normalization},
\eqref{eq:colored_low_overlap}, and
\eqref{eq:colored_low_projected_weight} gives
\begin{equation}
\label{eq:colored_approximate_factorization_quantities}
\begin{aligned}
    AN_{p,q}
    &={}
    \sum_{r,v<bk}u_rs^vw_v(1+\Delta_{r,v}),\\
    \mathcal O_k
    &={}
    \frac{\displaystyle\sum_{r<bk}u_rz_r}{\sqrt{AN_{p,q}}},\\
    \mathcal E_k
    &={}
    \sum_{r<bk}
    \frac{u_r|z_r|^2}
         {\displaystyle\sum_{v<bk}s^vw_v(1+\Delta_{r,v})}.
\end{aligned}
\end{equation}
Here the last identity uses
\[
    AN^{BC}_{r,q}
    =
    a^B_r\sum_{v<bk}s^vw_v(1+\Delta_{r,v}),
\]
so one of the two factors \(a^B_r\) in the squared numerator cancels the
factor in \(AN^{BC}_{r,q}\).  Likewise,
\eqref{eq:colored_low_Aphi_normalization} becomes
\[
    1
    =
    \sum_{r,v<bk}u_rw_v(1+\Delta_{r,v})D_v.
\]
Consequently,
\begin{equation}
\label{eq:colored_approximate_factorization_basic_bounds}
\begin{aligned}
    \sum_{v<bk}s^vw_v(1+\Delta_{r,v})
    &\ge
    (1-\delta_k)\sum_{v<bk}s^vw_v,\\
    AN_{p,q}
    &\le
    (1+\delta_k)
    \left(\sum_{r<bk}u_r\right)
    \left(\sum_{v<bk}s^vw_v\right),\\
    \left(\sum_{r<bk}u_r\right)
    \left(\sum_{v<bk}w_vD_v\right)
    &\le
    \frac{1}{1-\delta_k}.
\end{aligned}
\end{equation}
Cauchy--Schwarz and \eqref{eq:colored_low_Cv_bound} give
\[
\begin{aligned}
    |z_r-z|^2
    &\le
    \delta_k^2
    \left(\sum_{v<bk}w_v|C_v|\right)^2\\
    &\le
    \delta_k^2
    \left(\sum_{v<bk}s^vw_v\right)
    \left(\sum_{v<bk}w_vD_v\right).
\end{aligned}
\]
The weighted variance identity and the minimizing property of the weighted
mean now imply
\[
\begin{aligned}
    \sum_{r<bk}u_r|z_r|^2
    &\le
    \frac{\left|\sum_{r<bk}u_rz_r\right|^2}
         {\sum_{r<bk}u_r}
    +
    \sum_{r<bk}u_r|z_r-z|^2\\
    &\le
    \frac{AN_{p,q}|\mathcal O_k|^2}{\sum_{r<bk}u_r}
    +
    \delta_k^2
    \left(\sum_{r<bk}u_r\right)
    \left(\sum_{v<bk}s^vw_v\right)
    \left(\sum_{v<bk}w_vD_v\right).
\end{aligned}
\]
Using \eqref{eq:colored_approximate_factorization_basic_bounds} in the
expression for \(\mathcal E_k\) in
\eqref{eq:colored_approximate_factorization_quantities}, we obtain
\[
\begin{aligned}
\mathcal E_k
&\le
\frac{1}{(1-\delta_k)\sum_{v<bk}s^vw_v}
\sum_{r<bk}u_r|z_r|^2\\
&\le
\frac{AN_{p,q}}
     {(1-\delta_k)(\sum_{r<bk}u_r)(\sum_{v<bk}s^vw_v)}
|\mathcal O_k|^2
+
\frac{\delta_k^2}{1-\delta_k}
\left(\sum_{r<bk}u_r\right)
\left(\sum_{v<bk}w_vD_v\right)\\
&\le
\frac{1+\delta_k}{1-\delta_k}|\mathcal O_k|^2
+
\frac{\delta_k^2}{(1-\delta_k)^2}.
\end{aligned}
\]
This is \eqref{eq:colored_low_quantitative_separability}.
\end{proof}

\begin{proof}[Completion of the proof of
Proposition~\ref{prop:colored_implemented_low_imbalance}]
We use the bound \eqref{eq:colored_low_quantitative_separability} from
Lemma~\ref{lem:colored_approximate_factorization_stability} to finish the
estimate of the retained term.
Lemma~\ref{lem:colored_low_interface_approximations} gives a uniformly
superpolynomially small sequence \(\zeta_k\) such that
\[
    \|\phi'_{\alpha,\beta}-A\phi_{\alpha,\beta}\|\le\zeta_k,
    \qquad
    \|\widehat G^{[1,3k]}_{\alpha,\beta}-FGS_{\alpha,\beta}\|\le\zeta_k,
\]
and it also bounds the change in the expectation:
\begin{equation}
\label{eq:colored_low_expectation_transfer_main}
    \left|
        \bra{\phi'_{\alpha,\beta}}\Pi_{BC}
        \ket{\phi'_{\alpha,\beta}}-\mathcal E_k
    \right|
    \le3\zeta_k.
\end{equation}
Because distinct color sectors are orthogonal, no factor counting local color
words enters these estimates.

The factorization calculation above uses the normalized approximation
\(A\phi_{\alpha,\beta}\). We now restore the norm
\(\|I_{\mathrm{low}}\|\) of the retained component.

Every walk in the support of \(FGS_{\alpha,\beta}\) has \(v<bk\) and
reaches height zero in both \(AB\) and \(C\). The support of
\(FGS_{\alpha,\beta}\) is therefore disjoint from those of
\(I_{\mathrm{tail}},II,III\). Global orthogonality and the second
approximation above therefore give
\[
\begin{aligned}
    \|I_{\mathrm{low}}\|\,
    \bigl|\inner{FGS_{\alpha,\beta}}{\phi'_{\alpha,\beta}}\bigr|
    &=\bigl|\inner{FGS_{\alpha,\beta}}{I_{\mathrm{low}}}\bigr| \\
    &=\bigl|\inner{FGS_{\alpha,\beta}}{\phi_{\alpha,\beta}}\bigr|
    \le\zeta_k.
\end{aligned}
\]
Using the first approximation and \(\|I_{\mathrm{low}}\|\le1\), we obtain
\begin{equation}
\label{eq:colored_low_homogeneous_overlap}
    \|I_{\mathrm{low}}\|\,|\mathcal O_k|\le2\zeta_k.
\end{equation}
The norm factor is essential here. If \(I_{\mathrm{low}}\) has very small
norm, global orthogonality need not imply \(\mathcal O_k=o(1)\).

Multiplying \eqref{eq:colored_low_quantitative_separability} by
\(\|I_{\mathrm{low}}\|^2\), using
\eqref{eq:colored_low_homogeneous_overlap} for the first term and
\(\|I_{\mathrm{low}}\|\le1\) for the second, gives
\begin{equation}
\label{eq:colored_low_homogeneous_projected_weight}
    \|I_{\mathrm{low}}\|^2\mathcal E_k
    \le
    \frac{4(1+\delta_k)}{1-\delta_k}\zeta_k^2
    +
    \frac{\delta_k^2}{(1-\delta_k)^2}
    =o(1).
\end{equation}

Finally, \eqref{eq:colored_low_expectation_transfer_main},
\eqref{eq:colored_low_homogeneous_projected_weight}, and
\(\|I_{\mathrm{low}}\|\le1\) imply
\begin{equation}
\label{eq:colored_low_I_low_estimate}
\begin{aligned}
    \bra{I_{\mathrm{low}}}\Pi_{BC}\ket{I_{\mathrm{low}}}
    &=\|I_{\mathrm{low}}\|^2\bra{\phi'_{\alpha,\beta}}\Pi_{BC}
        \ket{\phi'_{\alpha,\beta}} \\
    &\le \|I_{\mathrm{low}}\|^2\bigl(\mathcal E_k+3\zeta_k\bigr) \\
    &\le \|I_{\mathrm{low}}\|^2\mathcal E_k+3\zeta_k=o(1)
\end{aligned}
\end{equation}
uniformly in \(\alpha,\beta\) and in the normalized vector
\(\phi_{\alpha,\beta}\).

Combining \eqref{eq:colored_low_target_reduction},
Lemma~\ref{lem:colored_low_reduction}, and
\eqref{eq:colored_low_I_low_estimate} yields
\[
    \bra{\phi_{\alpha,\beta}}
        \Pi_{[k+1,3k]}
    \ket{\phi_{\alpha,\beta}}
    =o(1)
\]
uniformly throughout the low-imbalance regime.  Taking the two suprema proves
\eqref{eq:colored_implemented_low_imbalance}.
\end{proof}

\section{Relative rank-one normalization estimate}
\label{app:colored_rank_one_normalization}

This section proves the fixed-sector normalization estimate used in
Subsection~\ref{subsec:colored_implemented_low_first_term}.  The error decays
exponentially in the interval length minus the total number of unbalanced
steps.  This is stronger than the uniform \(o(1)\) estimate needed for the
finite-size argument.
For \(s=1\), a related relative factorization follows from
\cite[Theorem~A.3]{andrei2022spin}.  Here we derive the colored estimate
directly from the transfer recursion. After symmetrization, the transfer
matrix is a Jacobi operator. This lets us track how the bounds depend on the
number of colors \(s\).

Throughout this section, \(s\ge1\) and \(t\in(0,1)\) are fixed.  Recall that
if \(\alpha,\beta\) are the color words of \(p\) unbalanced down-steps and
\(q\) unbalanced up-steps, respectively, then
\[
    M^\ell_{p,q}
    =
    \bigl\|\ket{G^\ell_{\alpha,\beta}}\bigr\|^2
\]
is the squared norm of the unnormalized open-chain ground state in that fixed
sector.  It depends only on \(p,q\), not on the particular color words
\(\alpha,\beta\).

\subsection{Fixed-sector recursion and symmetrization}

We group walks in a fixed color sector by their last step to obtain a
recursion for the normalization. A rescaling makes its three-term part
symmetric. One additional term, present only at the boundary \(q=0\), must
be treated separately.

We use the conventions
\begin{equation}
\label{eq:rank_one_initial_convention}
    M^0_{0,0}=1,
    \qquad
    M^\ell_{p,q}=0
    \quad\text{if}\quad
    p<0,\ q<0,\ \text{or }p+q>\ell.
\end{equation}

\begin{lemma}[Fixed-sector normalization recursion]
\label{lem:colored_fixed_sector_recursion}
For every \(\ell\ge0\) and \(p\ge0\),
\begin{align}
    M^{\ell+1}_{p,0}
    &=
    stM^\ell_{p,1}
    +M^\ell_{p,0}
    +t^{2\ell+1}M^\ell_{p-1,0},
\label{eq:rank_one_M_boundary_recursion}\\
    M^{\ell+1}_{p,q}
    &=
    st^{2q+1}M^\ell_{p,q+1}
    +t^{2q}M^\ell_{p,q}
    +t^{2q-1}M^\ell_{p,q-1},
    \qquad q\ge1.
\label{eq:rank_one_M_interior_recursion}
\end{align}
Moreover, for all \(p,q\ge0\),
\begin{equation}
\label{eq:rank_one_reflection_symmetry}
    M^\ell_{p,q}=M^\ell_{q,p}.
\end{equation}
\end{lemma}

\begin{proof}
Fix the color words of the unbalanced down- and up-steps.  Classify a walk of
length \(\ell+1\) by its last step.  If \(q\ge1\), a final balanced
down-step has left endpoint at height \(q+1\) and right endpoint at height
\(q\).  Its matched pair may have any of the \(s\) colors, giving the first
term in \eqref{eq:rank_one_M_interior_recursion}.  A final flat step has both
endpoints at height \(q\), while a final unbalanced up-step runs from height
\(q-1\) to height \(q\); these give the second and third terms.  The
corresponding changes in twice the area are \(2q+1\), \(2q\), and
\(2q-1\), respectively.

When \(q=0\), the balanced-down and flat cases give the first two terms in
\eqref{eq:rank_one_M_boundary_recursion}.  In the remaining case, the final
step is one of the prescribed unbalanced down-steps.  Removing it and
returning the first \(\ell\) steps to the minimal-height convention lowers
their height by one.  Thus the change in twice the area is \(2\ell+1\), and
the remaining walk lies in the fixed sector \((p-1,0)\).  The color of the
removed unbalanced step is already specified by its color word, so this term
has no factor \(s\).

Finally, let \(\mathcal R\) reverse the order of the walk and interchange
\(u^a\leftrightarrow d^a\) for every color \(a\). With the reversal
notation introduced above, \(\mathcal R\) gives the area-preserving bijection
\[
    G^{[1,\ell]}_{\alpha,\beta}
    \longleftrightarrow
    G^{[1,\ell]}_{\overleftarrow\beta,
                       \overleftarrow\alpha}.
\]
Fixed-sector squared norms depend only on the lengths of the two color words
of the unbalanced steps. Hence the two sides have squared norms
\(M^\ell_{p,q}\) and \(M^\ell_{q,p}\), respectively, which proves
\eqref{eq:rank_one_reflection_symmetry}.
\end{proof}

Put
\begin{equation}
\label{eq:rank_one_symmetrization}
    \widetilde M^\ell_{p,q}
    :=
    s^{(p+q)/2}M^\ell_{p,q}.
\end{equation}
Then Lemma~\ref{lem:colored_fixed_sector_recursion} becomes
\begin{align}
    \widetilde M^{\ell+1}_{p,0}
    &=
    \sqrt{s}t\widetilde M^\ell_{p,1}
    +\widetilde M^\ell_{p,0}
    +\sqrt{s}t^{2\ell+1}\widetilde M^\ell_{p-1,0},
\label{eq:rank_one_Mtilde_boundary_recursion}\\
    \widetilde M^{\ell+1}_{p,q}
    &=
    \sqrt{s}t^{2q+1}\widetilde M^\ell_{p,q+1}
    +t^{2q}\widetilde M^\ell_{p,q}
    +\sqrt{s}t^{2q-1}\widetilde M^\ell_{p,q-1},
    \qquad q\ge1.
\label{eq:rank_one_Mtilde_interior_recursion}
\end{align}
The three-term part is now symmetric. The last term in
\eqref{eq:rank_one_Mtilde_boundary_recursion} is an additional contribution
at the boundary coordinate \(q=0\). We account for all such contributions by
iterating the recursion.

\subsection{Iteration of the recursion and the relative error}

We first iterate the recursion and express the relative factorization
error as a weighted average of errors in transfer-matrix entries.

Let \(T_s\) be the operator on \(\ell^2(\mathbb Z_{\ge0})\) with nonzero
matrix entries
\begin{equation}
\label{eq:rank_one_infinite_Jacobi}
\begin{aligned}
    (T_s)_{0,0}&=1,
    &
    (T_s)_{0,1}&=(T_s)_{1,0}=\sqrt{s}t,\\
    (T_s)_{q,q}&=t^{2q},
    &
    (T_s)_{q,q+1}&=(T_s)_{q+1,q}=\sqrt{s}t^{2q+1},
    \qquad q\ge1.
\end{aligned}
\end{equation}
For \(\ell\ge0\), let \(T_s^{(\ell)}\) be the principal
\((\ell+1)\)-dimensional truncation of \(T_s\), indexed by
\(0,\ldots,\ell\).

This matrix gives the three-term part of the normalization recursion.
For fixed \(0\le p\le\ell\), set \(T=T_s^{(\ell)}\) and write
\[
    x_p^{(j)}
    :=
    \bigl(
        \widetilde M^j_{p,0},
        \ldots,
        \widetilde M^j_{p,\ell}
    \bigr)^{\mathsf T},
    \qquad 0\le j\le\ell.
\]
The index \(q\) of this vector counts unbalanced up-steps. Since
\(\widetilde M^j_{p,q}=0\) for \(q>j\), truncating at \(q=\ell\) changes
none of the recursion steps with \(0\le j<\ell\). Equations
\eqref{eq:rank_one_Mtilde_boundary_recursion} and
\eqref{eq:rank_one_Mtilde_interior_recursion} therefore give
\begin{equation}
\label{eq:rank_one_inhomogeneous_update}
    x_p^{(j+1)}
    =
    Tx_p^{(j)}
    +\sqrt{s}t^{2j+1}\widetilde M^j_{p-1,0}e_0.
\end{equation}
Here \(e_0\) is the basis vector at index zero. Thus adding a site multiplies
the vector by \(T\) and adds the boundary term shown above.

When \(p=0\), the boundary term vanishes because
\(\widetilde M^j_{-1,0}=0\). Since \(x_0^{(0)}=e_0\), we obtain
\(x_0^{(j)}=T^je_0\), and hence
\begin{equation}
\label{eq:rank_one_transfer_normalization_identity}
    \widetilde M^j_{0,q}
    =(T^j)_{q,0}
    =(T^j)_{0,q},
    \qquad 0\le j\le\ell,\quad 0\le q\le\ell.
\end{equation}
The last equality uses the symmetry of \(T\).

For \(p\ge1\), the convention \eqref{eq:rank_one_initial_convention}
gives \(x_p^{(j)}=0\) for every \(0\le j<p\). At \(j=p\), only the
coordinate \(q=0\) can be nonzero. The boundary term at recursion step
\(j=p-1\) gives
\[
    \widetilde M^p_{p,0}
    =
    \sqrt{s}t^{2p-1}\widetilde M^{p-1}_{p-1,0}.
\]
The right-hand side is positive, so \(x_p^{(p)}\) is the first nonzero
vector.
Iterating \eqref{eq:rank_one_inhomogeneous_update} therefore gives the exact
expansion
\begin{equation}
\label{eq:rank_one_boundary_expansion}
    x_p^{(\ell)}
    =
    \sqrt{s}\sum_{j=p-1}^{\ell-1}
        t^{2j+1}\widetilde M^j_{p-1,0}
        T^{\ell-1-j}e_0,
    \qquad p\ge1.
\end{equation}

Taking the \(q\)-th coordinate in
\eqref{eq:rank_one_boundary_expansion}, the \(j\)-th summand contains the
transfer-matrix entry \((T^{\ell-1-j})_{q,0}\).  Its coefficient
\(\widetilde M^j_{p-1,0}\) is itself a matrix element of \(T^j\), as we now
verify.  Reflection symmetry from
Lemma~\ref{lem:colored_fixed_sector_recursion}, preserved by the
symmetrization \eqref{eq:rank_one_symmetrization}, gives
\begin{equation}
\label{eq:rank_one_reflection_source}
    \widetilde M^j_{p-1,0}
    =
    \widetilde M^j_{0,p-1}.
\end{equation}
For \(p-1\le j\le\ell-1\),
\eqref{eq:rank_one_transfer_normalization_identity} and
\eqref{eq:rank_one_reflection_source} give
\begin{equation}
\label{eq:rank_one_source_matrix_entry_identity}
    \widetilde M^j_{p-1,0}
    =
    \widetilde M^j_{0,p-1}
    =
    (T^j)_{p-1,0}
    =
    (T^j)_{0,p-1}.
\end{equation}

The finite matrix \(T_s^{(\ell)}\) is nonnegative and irreducible, so it
has a simple Perron eigenvalue \(\lambda_\ell>0\) and a strictly positive
unit eigenvector \(u_\ell\). For this calculation, abbreviate
\(\lambda=\lambda_\ell\) and \(u=u_\ell\).
For \(n\ge0\) and \(0\le q\le\ell\), define
\begin{equation}
\label{eq:rank_one_r_definition}
    r_n(q)
    :=
    \frac{(T^n)_{0,q}}{u(0)u(q)\lambda^n}-1.
\end{equation}
In \eqref{eq:rank_one_boundary_expansion}, replacing each matrix entry
\((T^{\ell-1-j})_{q,0}\) by its Perron contribution
\(\lambda^{\ell-1-j}u(q)u(0)\) gives the product
\[
    \widetilde a_{\ell,p}\widetilde b_{\ell,q},
    \qquad
    \widetilde b_{\ell,q}:=u(q),
\]
where, for \(p\ge1\),
\begin{equation}
\label{eq:rank_one_atilde_definition}
    \widetilde a_{\ell,p}
    :=
    \sqrt{s}u(0)
    \sum_{j=p-1}^{\ell-1}
        t^{2j+1}\widetilde M^j_{p-1,0}
        \lambda^{\ell-1-j}.
\end{equation}
For \(p=0\), keep \(\widetilde b_{\ell,q}=u(q)\) and define
\begin{equation}
\label{eq:rank_one_p_zero_factors}
    \widetilde a_{\ell,0}
    :=u(0)\lambda^\ell.
\end{equation}
All these factors are strictly positive.

For \(p=0\), \eqref{eq:rank_one_transfer_normalization_identity} and
\eqref{eq:rank_one_r_definition} show that the relative error is
\(r_\ell(q)\).
For \(p\ge1\), set
\begin{equation}
\label{eq:rank_one_boundary_weights}
    w_j
    :=
    \sqrt{s}t^{2j+1}\widetilde M^j_{p-1,0}
    \lambda^{\ell-1-j},
    \qquad
    J:=\ell-1-q.
\end{equation}
With these definitions, the relative error is the weighted average
\begin{equation}
\label{eq:rank_one_weighted_average}
    \frac{\widetilde M^\ell_{p,q}}
         {\widetilde a_{\ell,p}\widetilde b_{\ell,q}}
    -1
    =
    \frac{
        \displaystyle
        \sum_{j=p-1}^{\ell-1}
            w_jr_{\ell-1-j}(q)
    }{
        \displaystyle
        \sum_{j=p-1}^{\ell-1}w_j
    }.
\end{equation}

The weights are positive. The identity
\eqref{eq:rank_one_weighted_average} is exact and does not yet use an
estimate on \(r_n(q)\). If \(j>J\), then \(\ell-1-j<q\), and
tridiagonality gives \(r_{\ell-1-j}(q)=-1\). Thus we must control the
weights of these late terms as well as the errors in the remaining terms.

\subsection{Perron data for the colored Jacobi operator}

We first establish spectral estimates that are uniform in the truncation
size. They control \(r_n(0)\), which supplies the lower-boundary estimate
for the induction on \(r_n(q)\).

\begin{lemma}[Uniform Perron data]
\label{lem:colored_uniform_Perron_data}
There exist \(\ell_*\in\mathbb N\), \(\rho\in(0,1)\), and \(c_*>0\),
depending only on \(s,t\), such that the following holds for every
\(\ell\ge\ell_*\).  If \(\lambda_\ell\) is the largest eigenvalue of
\(T_s^{(\ell)}\), and \(u_\ell\) is its positive unit eigenvector, then
\begin{equation}
\label{eq:rank_one_uniform_Perron_data}
    u_\ell(0)\ge c_*,
    \qquad
    \max_{\mu\in\operatorname{Spec}(T_s^{(\ell)})
                   \setminus\{\lambda_\ell\}}
    \frac{|\mu|}{\lambda_\ell}
    \le\rho.
\end{equation}
Moreover, \(\lambda_\ell\) converges, and for each fixed \(j\ge0\),
\(u_\ell(j)\) converges as \(\ell\to\infty\).
\end{lemma}

\begin{proof}
The entries of \(T_s\) are square summable, so \(T_s\) is Hilbert--Schmidt
and therefore compact. Its matrix is symmetric, so it is self-adjoint.
Put \(\lambda:=\|T_s\|\). Since \((T_s)_{0,0}=1\), we have
\(\lambda\ge1\). Choose a real unit eigenvector \(v\) with eigenvalue of
absolute value \(\lambda\). Since the matrix entries are nonnegative,
\[
    \lambda
    =|\langle v,T_sv\rangle|
    \le \langle |v|,T_s|v|\rangle
    \le \lambda.
\]
Since \(|v|\) is a unit vector attaining the maximal Rayleigh quotient, the
spectral theorem gives \(T_s|v|=\lambda|v|\). This eigenvector is strictly
positive: because the entries immediately above and below the diagonal are
positive, a zero coordinate would force all coordinates to vanish. The boundary
equation and the three-term recurrence determine an eigenvector up to scale.
Hence \(\lambda\) is simple. Denote its strictly positive unit eigenvector by \(u\).

There is no eigenvalue \(-\lambda\). Suppose, to the contrary, that a
nonzero real vector \(v\) satisfies \(T_sv=-\lambda v\). Since the entries
of \(T_s\) are nonnegative, the triangle inequality applied to each row
gives \(|T_sv|\le T_s|v|\). The eigenvalue equation therefore gives
\[
    0\le T_s|v|-\lambda|v|.
\]
Self-adjointness and \(T_su=\lambda u\) give
\[
    \langle u,T_s|v|-\lambda|v|\rangle
    =\langle T_su-\lambda u,|v|\rangle=0.
\]
Every entry of \(u\) is strictly positive, so the nonnegative vector
\(T_s|v|-\lambda|v|\) must be zero. Thus equality holds in the triangle
inequality for each row. All nonzero summands in each row must
therefore have the same sign. Choose \(q\) with \(v(q)\ne0\). The diagonal
summand \(t^{2q}v(q)\) has the sign of \(v(q)\), so the row sum has that
sign as well. This contradicts \((T_sv)(q)=-\lambda v(q)\).
Since \(T_s\) is compact and self-adjoint, its nonzero spectral values are
isolated eigenvalues. Together with simplicity of \(\lambda\) and the
absence of \(-\lambda\), this shows that the absolute values of all other
spectral values are bounded strictly below \(\lambda\).

Let \(P_\ell^{\mathrm{cut}}\) be the orthogonal projection onto the first
\(\ell+1\) basis vectors, and regard the finite truncation as the operator
\[
    \widehat T_\ell
    :=
    P_\ell^{\mathrm{cut}}T_sP_\ell^{\mathrm{cut}}
\]
on \(\ell^2(\mathbb Z_{\ge0})\).  It equals \(T_s^{(\ell)}\) on
\(\range P_\ell^{\mathrm{cut}}\) and vanishes on the orthogonal complement.
The omitted entries form a tail of the square-summable matrix, so
\[
    \|\widehat T_\ell-T_s\|
    \le
    \|\widehat T_\ell-T_s\|_{\mathrm{HS}}
    \longrightarrow0.
\]

The finite matrix \(T_s^{(\ell)}\) is nonnegative and irreducible, so its
Perron eigenvalue is simple and its Perron vector is strictly positive.
Extend \(u_\ell\) by zero outside \(\range P_\ell^{\mathrm{cut}}\), keeping
the same notation.  Since \(\lambda_\ell\) and \(\lambda\) are the largest
eigenvalues of the self-adjoint operators \(\widehat T_\ell\) and \(T_s\),
the Rayleigh--Ritz variational principle gives
\begin{equation}
\label{eq:colored_Perron_eigenvalue_convergence}
    |\lambda_\ell-\lambda|
    \le
    \|\widehat T_\ell-T_s\|
    \longrightarrow0.
\end{equation}

Let
\[
    R:=\ket u\bra u,
    \qquad
    \gamma:=
    \operatorname{dist}\!\left(
        \lambda,\operatorname{Spec}(T_s)\setminus\{\lambda\}
    \right)>0.
\]
The distance \(\gamma\) is positive because \(\lambda>0\) is an isolated
eigenvalue of the compact operator \(T_s\). It depends only on the fixed
parameters \(s,t\), not on \(\ell\). Since \(\lambda\) is simple, the
restriction to \(u^\perp\) removes its entire eigenspace. Every spectral
value of \(T_s-\lambda\) on this subspace therefore has absolute value at
least \(\gamma\). Since \((T_s-\lambda)R=0\), the spectral theorem gives
\[
    \gamma\|(I-R)u_\ell\|
    \le \|(T_s-\lambda)u_\ell\|.
\]
The eigenvalue equation
\(\widehat T_\ell u_\ell=\lambda_\ell u_\ell\) then gives
\[
    \|(T_s-\lambda)u_\ell\|
    \le \|T_s-\widehat T_\ell\|+|\lambda_\ell-\lambda|
    \longrightarrow0.
\]
Dividing by the fixed positive constant \(\gamma\) gives
\(\|(I-R)u_\ell\|\to0\). Since \(u_\ell\) is normalized,
\[
    1
    =|\inner{u}{u_\ell}|^2+\|(I-R)u_\ell\|^2,
\]
so \(|\inner{u}{u_\ell}|\to1\).  Moreover,
\(\inner{u}{u_\ell}>0\) because \(u>0\) and \(u_\ell\ge0\).  Hence
\(u_\ell\to u\) in \(\ell^2\).  In particular,
\[
    u_\ell(0)\to u(0)>0,
    \qquad
    \sum_{q=0}^{m}|u_\ell(q)-u(q)|^2\to0
\]
for every fixed \(m\). Choose \(\ell_*\) sufficiently large that
\(u_\ell(0)\ge u(0)/2\) for every \(\ell\ge\ell_*\), and set
\(c_*:=u(0)/2\).

Set
\[
    R_\ell:=\ket{u_\ell}\bra{u_\ell},
    \qquad
    Q_\ell:=I-R_\ell,
    \qquad
    Q:=I-R.
\]
Then \(Q_\ell\to Q\) in operator norm, and
\[
    \|Q_\ell\widehat T_\ell Q_\ell-QT_sQ\|
    \le \|\widehat T_\ell-T_s\|
    +2\|T_s\|\,\|Q_\ell-Q\|\longrightarrow0.
\]
Put \(\nu:=\|QT_sQ\|\).  Since \(\lambda\) is the only spectral value of
modulus \(\lambda\), we have \(\nu<\lambda\).

The finite Perron eigenvalue is simple, and zero extension adds only a zero
block.  Therefore
\[
    r_\ell
    :=
    \max\!\left(
        \bigl\{|\mu|:
            \mu\in\operatorname{Spec}(T_s^{(\ell)}),
            \ \mu\ne\lambda_\ell\bigr\}
        \cup\{0\}
    \right)
    =
    \|Q_\ell\widehat T_\ell Q_\ell\|.
\]
Therefore
\[
    \frac{r_\ell}{\lambda_\ell}
    \longrightarrow
    \frac{\nu}{\lambda}
    <1.
\]
Choose \(\rho\in(\nu/\lambda,1)\).  After increasing \(\ell_*\), we have
\(r_\ell/\lambda_\ell\le\rho\) for every \(\ell\ge\ell_*\).
\end{proof}

\subsection{A uniform estimate for powers of the transfer matrix}

We now bound the errors \(r_n(q)\) in
\eqref{eq:rank_one_weighted_average}, uniformly in the truncation size and
the endpoint \(q\). Here \(q\) counts unbalanced up-steps, and \(n\) counts
applications of the recursion. The next lemma bounds the relative error
in terms of \(n-q\) and allows \(q\) to grow with \(n\).

\begin{lemma}[Uniform ratio estimate for transfer-matrix entries]
\label{lem:colored_uniform_matrix_entry_ratio}
There exist \(1\le K<\infty\) and \(\eta\in(0,1)\), depending only on \(s,t\),
such that, for every \(\ell\ge\ell_*\), every \(n\ge0\), and every
\(0\le q\le\ell\),
\begin{equation}
\label{eq:rank_one_matrix_entry_ratio}
    \left|
        \frac{
            ((T_s^{(\ell)})^n)_{0,q}
        }{
            u_\ell(0)u_\ell(q)\lambda_\ell^n
        }
        -1
    \right|
    \le
    K\eta^{n-q}.
\end{equation}
When \(n<q\), the left-hand ratio before subtracting one is zero, and the
right-hand side is understood literally; since \(\eta^{n-q}\ge1\), the
estimate remains valid.
\end{lemma}

\begin{proof}
We derive a recursion for the errors and construct a barrier for induction
on \(n\). The Perron estimate supplies the bound at \(q=0\).

Fix \(\ell\ge\ell_*\), and abbreviate
\[
    T:=T_s^{(\ell)},
    \qquad
    \lambda:=\lambda_\ell,
    \qquad
    u:=u_\ell.
\]
The Rayleigh quotient at \(e_0\) gives the lower bound, and the maximum row
sum gives the upper bound:
\[
    1=\langle e_0,Te_0\rangle
    \le\lambda=\lambda_\ell\le1+2\sqrt{s}.
\]
In fact, \(\lambda>1\) when \(\ell\ge1\). Set
\begin{equation}
\label{eq:rank_one_abc_coefficients}
\begin{aligned}
    a_q
    &:={}
    \frac{\sqrt{s}t^{2q-1}u(q-1)}{\lambda u(q)},\qquad
    b_q:={}
    \frac{t^{2q}}{\lambda},
    &&1\le q\le\ell,\\
    c_q
    &:={}
    \frac{\sqrt{s}t^{2q+1}u(q+1)}{\lambda u(q)},
    &&1\le q<\ell,\\
    c_\ell
    &:={}
    0.
\end{aligned}
\end{equation}
At the lower boundary define
\begin{equation}
\label{eq:rank_one_c_zero}
    c_0
    :=
    \frac{\sqrt{s}tu(1)}{\lambda u(0)}
    =
    \frac{\lambda-1}{\lambda}.
\end{equation}
The last identity is the eigenvalue equation at \(q=0\).  For
\(1\le q\le\ell\), the eigenvalue equation gives
\begin{equation}
\label{eq:rank_one_stochastic_coefficients}
    a_q+b_q+c_q=1.
\end{equation}

We first record a uniform tail bound on \(c_q\).  For
\(0\le q\le\ell-1\),
\begin{equation}
\label{eq:rank_one_ac_product}
    a_{q+1}c_q
    =
    \frac{s t^{4q+2}}{\lambda^2},
\end{equation}
and hence
\begin{equation}
\label{eq:rank_one_continued_fraction}
    c_q
    =
    f_q(c_{q+1}),
    \qquad
    f_q(x)
    :=
    \frac{s t^{4q+2}/\lambda^2}
         {1-t^{2q+2}/\lambda-x}.
\end{equation}
The denominator in \(f_q(c_{q+1})\) is \(a_{q+1}>0\).

We claim that
\begin{equation}
\label{eq:rank_one_c_monotone}
    c_{q+1}<c_q,
    \qquad 0\le q<\ell.
\end{equation}
The top-boundary case is \(c_\ell=0<c_{\ell-1}\).  For the descending
induction, suppose \(c_{q+2}<c_{q+1}\). The function \(f_q\) is increasing
on \([c_{q+2},c_{q+1}]\), since its denominator is positive throughout this
interval. In addition,
\begin{equation}
\label{eq:rank_one_f_comparison}
    f_q(c_{q+2})>f_{q+1}(c_{q+2}).
\end{equation}
After clearing the two positive denominators,
\eqref{eq:rank_one_f_comparison} is equivalent to
\[
    (1-t^2)
    \left(
        (1+t^2)(1-c_{q+2})-\frac{t^{2q+4}}{\lambda}
    \right)>0.
\]
But
\[
    1-c_{q+2}
    =a_{q+2}+b_{q+2}
    \ge b_{q+2}=\frac{t^{2q+4}}{\lambda},
\]
so the displayed quantity is strictly positive.  Therefore
\[
    c_q
    =f_q(c_{q+1})
    >f_q(c_{q+2})
    >f_{q+1}(c_{q+2})
    =c_{q+1},
\]
which proves \eqref{eq:rank_one_c_monotone}.

Equations~\eqref{eq:rank_one_c_zero} and
\eqref{eq:rank_one_c_monotone} now imply
\[
    a_{q+1}
    =
    1-\frac{t^{2q+2}}{\lambda}-c_{q+1}
    \ge
    1-\frac{t^{2q+2}}{\lambda}-c_0
    =
    \frac{1-t^{2q+2}}{\lambda}.
\]
Combining this with \eqref{eq:rank_one_ac_product} gives
\begin{equation}
\label{eq:rank_one_c_tail_bound}
    c_q
    \le
    \frac{s t^{4q+2}}
         {\lambda(1-t^{2q+2})},
    \qquad 0\le q\le\ell-1.
\end{equation}
The same bound is trivially valid at \(q=\ell\), where \(c_\ell=0\).

For \(q\ge1\), the definition \eqref{eq:rank_one_r_definition},
symmetry of \(T\), and \eqref{eq:rank_one_stochastic_coefficients} give
\begin{equation}
\label{eq:rank_one_r_recursion}
    r_n(q)
    =
    a_qr_{n-1}(q-1)
    +b_qr_{n-1}(q)
    +c_qr_{n-1}(q+1),
    \qquad n\ge1,
\end{equation}
with the final term absent at \(q=\ell\).

To prove a bound of the form \(\eta^{n-q}\) by induction, we use the decay
of the coefficient of the \(q+1\) term in the recurrence for \(r_n(q)\).
This coefficient is \(c_q\). We allow the bound to vary with \(q\) by a
bounded factor, which we call a barrier. Let
\(d_1,d_2,\ldots,d_\ell\) be
nonnegative numbers, to be chosen below, and set
\begin{equation}
\label{eq:rank_one_barrier_product}
    L_0^{\mathrm{bar}}:=1,
    \qquad
    L_q^{\mathrm{bar}}
    :=
    \prod_{j=1}^q(1+d_j).
\end{equation}
The induction
\[
    |r_n(q)|
    \le
    K\eta^{n-q}L_q^{\mathrm{bar}}
\]
closes at \(q\ge1\) provided
\begin{equation}
\label{eq:rank_one_barrier_condition}
    \frac{a_q}{1+d_q}
    +\frac{b_q}{\eta}
    +\frac{c_q(1+d_{q+1})}{\eta^2}
    \le1,
\end{equation}
where the last term is omitted when \(q=\ell\).  After multiplication by
\(1+d_q\), this is equivalent to
\begin{align}
    &b_q
    \left(
        \eta^{-1}-1+\frac{d_q}{\eta}
    \right)                                                \notag\\
    &\quad+
    c_q
    \left(
        \eta^{-2}-1
        +\frac{d_q+d_{q+1}+d_qd_{q+1}}{\eta^2}
    \right)
    \le d_q.
\label{eq:rank_one_barrier_clean}
\end{align}

We split the construction at a fixed cutoff. Continuity handles the
finitely many coordinates \(q<Q\), while the decay of \(b_q\) and \(c_q\)
gives the required barrier bound for \(q\ge Q\). To choose the barrier uniformly in
\(\ell\), fix an integer \(Q\ge2\) so large that
\begin{equation}
\label{eq:rank_one_Q_choice}
    (1+\sqrt2)t^{2Q}
    +
    \frac{7s t^{4Q+2}}{1-t^{2Q+2}}
    \le1.
\end{equation}
Increase \(\ell_*\), if necessary, so that \(\ell_*\ge Q\) and the
terminal coordinate \(d_Q\) is available.

We treat the finite prefix \(1\le q<Q\) first.
We claim that there are constants \(D_{\mathrm{term}}>0\) and
\(\eta_{\mathrm{pref}}<1\), independent of \(\ell\), with the following
property. For every \(\ell\ge\ell_*\), the backward recursion below
has positive denominators and uniformly bounded values whenever
\(0\le d_Q\le D_{\mathrm{term}}\) and \(\eta_{\mathrm{pref}}<\eta<1\).
Given a terminal value \(d_Q\ge0\), define successively, for
\(q=Q-1,\ldots,1\),
\begin{equation}
\label{eq:rank_one_prefix_recursion}
    d_q
    :=
    \frac{a_q}
    {1-b_q/\eta-c_q(1+d_{q+1})/\eta^2}
    -1,
\end{equation}
whenever the denominator is positive.  This makes
\eqref{eq:rank_one_barrier_condition} an equality.

Using \(\lambda\le1+2\sqrt{s}\), the estimate preceding
\eqref{eq:rank_one_c_tail_bound} gives
\[
    a_q
    \ge \frac{1-t^{2q}}{\lambda}
    \ge \frac{1-t^2}{1+2\sqrt{s}}
    >0,
    \qquad 1\le q\le\ell.
\]
This lower bound is independent of \(q\) and \(\ell\). Moreover,
\(0\le b_q,c_q\le1\) by \eqref{eq:rank_one_stochastic_coefficients}.
The denominator in \eqref{eq:rank_one_prefix_recursion} can be written as
\[
    a_q
    -b_q(\eta^{-1}-1)
    -c_q(\eta^{-2}-1)
    -\frac{c_qd_{q+1}}{\eta^2}.
\]
The last three terms tend to zero uniformly in \(\ell\) as
\(d_{q+1}\to0\) and \(\eta\to1\). Thus, for sufficiently small
\(d_{q+1}\ge0\) and \(0<\eta\le1\) sufficiently close to \(1\), the
denominator stays uniformly positive. Equation
\eqref{eq:rank_one_prefix_recursion} then shows that \(d_q\) tends to
zero uniformly in \(\ell\) as well.

For \(d_{q+1}\ge0\) and \(0<\eta\le1\), this value is also nonnegative:
subtracting the denominator in \eqref{eq:rank_one_prefix_recursion}
from \(a_q=1-b_q-c_q\) gives the numerator
\[
    b_q(\eta^{-1}-1)
    +c_q(\eta^{-2}-1)
    +c_qd_{q+1}/\eta^2
    \ge0.
\]

Start at \(q=Q-1\). Choose a small interval for \(d_Q\), starting at zero,
and an interval for \(\eta\), ending at one, so that the denominator is
uniformly positive and \(d_{Q-1}\) is uniformly small.
At each remaining step, shrink these same two intervals so that the
previously computed value is small enough for the next denominator to
stay positive. The uniform smallness just proved makes each restriction
independent of \(\ell\). There are only \(Q-1\) steps, so the final
intervals have positive widths and all values produced are uniformly
bounded. We have therefore obtained
\begin{equation}
\label{eq:rank_one_prefix_uniform_data}
    D_{\mathrm{term}}>0,
    \qquad
    \eta_{\mathrm{pref}}<1,
    \qquad
    D_{\mathrm{pref}}<\infty,
\end{equation}
independent of \(\ell\ge\ell_*\), such that every
\[
    0\le d_Q\le D_{\mathrm{term}},
    \qquad
    \eta_{\mathrm{pref}}<\eta<1,
\]
produces positive denominators and values
\(0\le d_q\le D_{\mathrm{pref}}\) for all \(1\le q<Q\).

We now construct the barrier for \(Q\le q\le\ell\). Set
\[
    D:=\min\{1,D_{\mathrm{term}}\}.
\]
Take \(\eta\in(0,1)\), independent of \(\ell\), satisfying
\begin{equation}
\label{eq:rank_one_eta_choice}
    \eta>
    \max\left\{
        \eta_{\mathrm{pref}},
        (1+D)^{-1/2}
    \right\}.
\end{equation}
Define
\begin{equation}
\label{eq:rank_one_tail_constants}
    \mathfrak b
    :=
    \eta^{-1}-1+\frac D\eta,
    \qquad
    \mathfrak c
    :=
    \eta^{-2}-1+\frac{2D+D^2}{\eta^2}.
\end{equation}
Since \(D\le1\) and \(\eta>(1+D)^{-1/2}\),
\begin{equation}
\label{eq:rank_one_tail_constant_bounds}
\begin{aligned}
    \mathfrak b
    &< (1+D)^{3/2}-1
    \le (2\sqrt2-1)D
    \le(1+\sqrt2)D,\\
    \mathfrak c
    &< (1+D)^3-1
    =3D+3D^2+D^3
    \le7D.
\end{aligned}
\end{equation}
For \(Q\le q\le\ell\), set
\begin{equation}
\label{eq:rank_one_tail_barrier}
    d_q:=\mathfrak b b_q+\mathfrak c c_q.
\end{equation}
Equations~\eqref{eq:rank_one_c_tail_bound} and
\eqref{eq:rank_one_Q_choice}, together with the bound \(\lambda\ge1\)
established at the start of the proof, imply
\begin{equation}
\label{eq:rank_one_tail_cap}
    0\le d_q\le D,\qquad Q\le q\le\ell.
\end{equation}
In particular, the value \(d_Q\) is admissible for the prefix construction.
If \(Q\le q<\ell\), then both \(d_q,d_{q+1}\le D\), and the left-hand side of
\eqref{eq:rank_one_barrier_clean} is at most
\[
    \mathfrak b b_q+\mathfrak c c_q=d_q.
\]
At the top boundary \(q=\ell\), one has \(c_\ell=0\); the absent third term
in \eqref{eq:rank_one_barrier_condition} is therefore handled by the same
inequality.  Thus the barrier condition holds for every \(1\le q\le\ell\).

The prefix has fixed length and is uniformly bounded by
\eqref{eq:rank_one_prefix_uniform_data}.  In the tail,
\begin{align*}
    \sum_{q=Q}^{\ell}d_q
    &\le
    \mathfrak b\sum_{q\ge Q}t^{2q}
    +
    \mathfrak c
    \sum_{q\ge Q}
        \frac{s t^{4q+2}}{1-t^{2q+2}}
    <\infty
\end{align*}
uniformly in \(\ell\).  Therefore
\begin{equation}
\label{eq:rank_one_barrier_uniform_bound}
    \sup_{\ell\ge\ell_*}\sup_{0\le q\le\ell}
    L_q^{\mathrm{bar}}
    <\infty.
\end{equation}

The construction above works for every \(\eta\) satisfying
\eqref{eq:rank_one_eta_choice}. To control the lower boundary, we now also
require \(\eta>\rho\), which is possible since \(\rho<1\).
We start the induction at the lower boundary and at \(n=0\). At the
lower boundary, the spectral decomposition of \(T\) and
Lemma~\ref{lem:colored_uniform_Perron_data} give, for every \(n\ge0\),
\begin{equation}
\label{eq:rank_one_q_zero_error}
    |r_n(0)|
    \le
    \frac{1-u(0)^2}{u(0)^2}\rho^n
    \le
    (c_*^{-2}-1)\eta^n.
\end{equation}
The initial values are
\[
    r_0(0)=u(0)^{-2}-1,
    \qquad
    r_0(q)=-1\quad(q\ge1).
\]
Choose \(K\ge1\) large enough that
\eqref{eq:rank_one_q_zero_error} and the initial bounds above hold. Induction
on \(n\), using \eqref{eq:rank_one_r_recursion} and
\eqref{eq:rank_one_barrier_condition}, gives
\[
    |r_n(q)|
    \le
    K\eta^{n-q}L_q^{\mathrm{bar}}
    \le
    K'\eta^{n-q}.
\]
By \eqref{eq:rank_one_barrier_uniform_bound}, \(K'\) can be chosen
independently of \(\ell,n,q\). Renaming \(K'\) as \(K\) proves
\eqref{eq:rank_one_matrix_entry_ratio}.
\end{proof}

\subsection{Completion of the rank-one estimate}

We apply the transfer-matrix estimate to the weighted-average identity
\eqref{eq:rank_one_weighted_average}. The same estimate controls the
boundary weights through \eqref{eq:rank_one_source_matrix_entry_identity}.

\begin{lemma}[Relative rank-one estimate]
\label{lem:colored_relative_rank_one_normalization}
There exist \(0<C<\infty\), \(\vartheta\in(0,1)\), and
\(L_0\in\mathbb N\), depending only on \(s,t\), such that, for every
\(\ell\ge L_0\), there are positive factors \(a_{\ell,p}\) and
\(b_{\ell,q}\), indexed by \(0\le p,q\le\ell\), satisfying
\begin{equation}
\label{eq:rank_one_general_conclusion}
    \left|
        \frac{M^\ell_{p,q}}
             {a_{\ell,p}b_{\ell,q}}
        -1
    \right|
    \le
    C\vartheta^{\ell-p-q}
\end{equation}
for all \(0\le p,q\le\ell\) such that \(p+q\le\ell-L_0\).
\end{lemma}

\begin{proof}
Fix \(\ell\ge\ell_*\), and write
\[
    T:=T_s^{(\ell)},
    \qquad
    \lambda:=\lambda_\ell,
    \qquad
    u:=u_\ell.
\]
Take \(K,\eta\) from Lemma~\ref{lem:colored_uniform_matrix_entry_ratio}.
For the geometric sum below, increase \(\eta\) within \((0,1)\), if
necessary, so that \(\eta>t^2\). The ratio estimate remains valid with
the same \(K\): for \(n\ge q\), its upper bound only increases,
while for \(n<q\), the error is \(1\le K\eta^{n-q}\).
Use the factors from \eqref{eq:rank_one_atilde_definition} and
\eqref{eq:rank_one_p_zero_factors}, with \(\widetilde b_{\ell,q}=u(q)\).
For \(p=0\), Lemma~\ref{lem:colored_uniform_matrix_entry_ratio} directly gives
\[
    \left|
        \frac{\widetilde M^\ell_{0,q}}
             {\widetilde a_{\ell,0}\widetilde b_{\ell,q}}
        -1
    \right|
    \le
    K\eta^{\ell-q}.
\]
For \(p\ge1\), use the weights \(w_j\) and the cutoff \(J\) from
\eqref{eq:rank_one_boundary_weights}.
Choose once and for all an integer \(L\ge1\) such that
\begin{equation}
\label{eq:rank_one_L_choice}
    K\eta^L\le\frac12,
\end{equation}
and put \(J_0:=p-1+L\).
By \eqref{eq:rank_one_source_matrix_entry_identity} and the definition
\eqref{eq:rank_one_r_definition},
\begin{equation}
\label{eq:rank_one_source_asymptotic}
    \widetilde M^j_{p-1,0}
    =
    u(0)u(p-1)\lambda^j
    \bigl(1+r_j(p-1)\bigr).
\end{equation}
This identity is exact.  Lemma~\ref{lem:colored_uniform_matrix_entry_ratio}
and \eqref{eq:rank_one_L_choice} give
\[
    |r_j(p-1)|
    \le K\eta^{j-(p-1)}
    \le K\eta^L
    \le\frac12,
    \qquad j\ge J_0.
\]
Consequently, with
\[
    W
    :=
    \sqrt{s}u(0)u(p-1)\lambda^{\ell-1},
\]
we have
\begin{equation}
\label{eq:rank_one_weight_comparison}
    \frac12Wt^{2j+1}
    \le
    w_j
    \le
    \frac32Wt^{2j+1},
    \qquad j\ge J_0.
\end{equation}

If \(\ell-p-q\ge L\), then \(J_0\le J\), and the denominator in
\eqref{eq:rank_one_weighted_average} satisfies
\begin{equation}
\label{eq:rank_one_denominator_lower_bound}
    \sum_{j=p-1}^{\ell-1}w_j
    \ge
    w_{J_0}
    \ge
    \frac12Wt^{2J_0+1}.
\end{equation}

In the following estimates, \(C\) denotes a positive constant depending only
on \(s,t\), whose value may increase from one occurrence to the next.  We
split the numerator into three ranges.  First, if \(j>J\), then
\(\ell-1-j<q\).  Tridiagonality gives
\((T^{\ell-1-j})_{0,q}=0\), so
\(r_{\ell-1-j}(q)=-1\).  Since \(j>J\ge J_0\),
\eqref{eq:rank_one_weight_comparison} and
\eqref{eq:rank_one_denominator_lower_bound} give
\begin{equation}
\label{eq:rank_one_late_boundary_terms}
    \frac{
        \sum_{j=J+1}^{\ell-1}w_j
    }{
        \sum_{j=p-1}^{\ell-1}w_j
    }
    \le
    C t^{2(J-J_0+1)}.
\end{equation}

Second, for \(J_0\le j\le J\),
Lemma~\ref{lem:colored_uniform_matrix_entry_ratio} gives
\(|r_{\ell-1-j}(q)|\le K\eta^{J-j}\).  Therefore
\begin{equation}
\label{eq:rank_one_middle_boundary_terms}
    \frac{
        \sum_{j=J_0}^{J}w_j|r_{\ell-1-j}(q)|
    }{
        \sum_{j=p-1}^{\ell-1}w_j
    }
    \le C\sum_{j=J_0}^{J}t^{2(j-J_0)}\eta^{J-j}
    \le\frac{C}{1-t^2/\eta}\eta^{J-J_0},
\end{equation}
where the last inequality uses \(t^2<\eta\), as arranged at the start
of this proof.

Finally, consider the at most \(L\) early indices
\(p-1\le j<J_0\).  Since the transfer-matrix entries are nonnegative,
\eqref{eq:rank_one_source_asymptotic} and
Lemma~\ref{lem:colored_uniform_matrix_entry_ratio} imply
\[
    0\le1+r_j(p-1)\le1+K,
    \qquad
    0\le w_j\le(1+K)Wt^{2j+1}.
\]
Combining this bound with
Lemma~\ref{lem:colored_uniform_matrix_entry_ratio} for
\(r_{\ell-1-j}(q)\) and
\eqref{eq:rank_one_denominator_lower_bound} gives
\begin{align}
    &\frac{
        \sum_{j=p-1}^{J_0-1}
            w_j|r_{\ell-1-j}(q)|
    }{
        \sum_{j=p-1}^{\ell-1}w_j
    }                                                       \notag\\
    &\quad\le
    C\sum_{j=p-1}^{J_0-1}
        t^{2(j-J_0)}\eta^{J-j}                             \notag\\
    &\quad=
    C\eta^{J-J_0}
    \sum_{j=p-1}^{J_0-1}
        \left(\frac{t^2}{\eta}\right)^{j-J_0}
    \le
    C\eta^{J-J_0}.
\label{eq:rank_one_early_boundary_terms}
\end{align}
Here the last sum contains only the fixed number \(L\) of terms, so it is
absorbed into \(C\); this step does not require \(t^2<\eta\).

Since
\[
    J-J_0=\ell-p-q-L,
    \qquad
    t^2<\eta,
\]
the late-term bound
\eqref{eq:rank_one_late_boundary_terms} is also at most
\(C\eta^{\ell-p-q-L}\).  Equations
\eqref{eq:rank_one_middle_boundary_terms} and
\eqref{eq:rank_one_early_boundary_terms} therefore show that
\[
    \left|
        \frac{\widetilde M^\ell_{p,q}}
             {\widetilde a_{\ell,p}\widetilde b_{\ell,q}}
        -1
    \right|
    \le
    C\eta^{\ell-p-q-L}
    =
    C\eta^{-L}\eta^{\ell-p-q}.
\]
Since \(L\) is fixed, the factor \(\eta^{-L}\) can be absorbed into \(C\).

Return to the fixed-sector normalization using
\eqref{eq:rank_one_symmetrization}.  Define
\begin{equation}
\label{eq:rank_one_unsymmetrized_factors}
    a_{\ell,p}
    :=s^{-p/2}\widetilde a_{\ell,p},
    \qquad
    b_{\ell,q}
    :=s^{-q/2}\widetilde b_{\ell,q}.
\end{equation}
Then the same relative error bound holds for \(M^\ell_{p,q}\).  Take
\[
    \vartheta:=\eta,
    \qquad
    L_0\ge\max\{\ell_*,L+1\}.
\]
For every \(\ell\ge L_0\) and \(p+q\le\ell-L_0\), we have
\(\ell\ge\ell_*\) and \(J_0\le J\), so all preceding estimates apply.  This
proves \eqref{eq:rank_one_general_conclusion}.
\end{proof}

\subsection{Application to the middle block}

To apply the general rank-one estimate to the middle block \(B\), note
that for \(r,v<bk\), the unused length \(|B|-r-v\) grows in proportion
to \(k\). The exponential relative error is therefore uniform and tends to
zero.

\begin{proof}[Proof of
Lemma~\ref{lem:colored_middle_block_rank_one}]
Put \(\ell:=|B|\), and take
\[
    a^B_{k,r}:=a_{\ell,r},
    \qquad
    b^B_{k,v}:=b_{\ell,v}
\]
from Lemma~\ref{lem:colored_relative_rank_one_normalization}.  Uniformly for
\(r,v<bk\),
\[
    \ell-r-v
    \ge
    \frac{1-4c-2b}{2}\,k.
\]
Since \(1-4c-2b>0\), this exceeds \(L_0\) for all
sufficiently large \(k\). Increasing \(C\) to absorb the bounded difference
between \(\ell\) and \((1-4c)k\), we obtain
\[
    \sup_{r,v<bk}
    \left|
        \frac{M^B_{r,v}}{a^B_{k,r}b^B_{k,v}}-1
    \right|
    \le
    C\vartheta^{(1-4c-2b)k}.
\]
Since \(\vartheta\in(0,1)\), this bound is exponentially small in \(k\) and
therefore has the form claimed in
Lemma~\ref{lem:colored_middle_block_rank_one}.
\end{proof}

\section{Improper-color contribution}
\label{app:colored_improper_sector}

This section proves
Proposition~\ref{prop:colored_improper_sector_estimate}. If a globally
improperly colored walk has properly colored restrictions to both overlapping
length-\(2k\) intervals, a mismatched pair must join their two nonoverlapping
outer parts. We choose low- and high-imbalance approximants on smaller
overlapping intervals so that no such walk has both local restrictions in
their supports. Uniform approximation bounds then control the contribution
of these walks in operator norm.

\begin{proof}[Proof of
Proposition~\ref{prop:colored_improper_sector_estimate}]
By Lemma~\ref{lem:colored_open_ground_space}, the range of
\(\Pi_{[1,3k]}\) lies in the globally properly colored subspace.
Hence \(\Pi_{[1,3k]}P_{\mathrm{imp}}=0\), and
\[
    E_kP_{\mathrm{imp}}
    =
    \Pi_{[1,2k]}P_{\mathrm{imp}}.
\]

Let \(\mathcal W_\times\) be the set of computational-basis walks containing
a balanced up-step/down-step pair \((u^a,d^b)\) whose up-step lies in
\([1,k]\), whose down-step lies in \([2k+1,3k]\), and whose colors satisfy
\(a\ne b\).  Define
\[
    P_\times
    :=
    \sum_{w\in\mathcal W_\times}\ket w\bra w.
\]
Every walk in \(\mathcal W_\times\) is globally improperly colored.  Hence
\[
    P_\times P_{\mathrm{imp}}
    =P_{\mathrm{imp}}P_\times
    =P_\times.
\]

Lemma~\ref{lem:colored_proper_improper_reduction} gives
\([\Pi_{[1,2k]},P_{\mathrm{imp}}]=0\).  Hence
\[
    \Pi_{[k+1,3k]}E_kP_{\mathrm{imp}}
    =
    \Pi_{[k+1,3k]}P_{\mathrm{imp}}\Pi_{[1,2k]}.
\]
Use the computational-basis resolution
\[
    P_{\mathrm{imp}}
    =
    \sum_{w\,\mathrm{globally\ improper}}
        \ket w\bra w.
\]
A computational-basis walk can contribute only if its restrictions to both
\([1,2k]\) and \([k+1,3k]\) are properly colored. Indeed, each local projector
annihilates a computational-basis walk whose corresponding restriction is
improperly colored. A mismatched balanced pair in such a walk cannot be contained in either
length-\(2k\) interval. Its up-step must lie in \([1,k]\) and its down-step
in \([2k+1,3k]\). Therefore the walk belongs to
\(\mathcal W_\times\), and
\begin{equation}
\label{eq:colored_improper_cross_reduction}
    \Pi_{[k+1,3k]}E_kP_{\mathrm{imp}}
    =
    \Pi_{[k+1,3k]}P_\times\Pi_{[1,2k]}.
\end{equation}

Choose fixed constants
\[
    0<c<\frac1{64},
    \qquad
    0<b<\frac c2,
\]
and decompose \([1,3k]=ABC\) into consecutive intervals with
\[
    |A|=|C|=(1+2c)k,
    \qquad
    |B|=(1-4c)k.
\]
Then
\[
    AB\subseteq[1,2k],
    \qquad
    BC\subseteq[k+1,3k].
\]
Frustration freeness gives
\[
    \Pi_{AB}\Pi_{[1,2k]}=\Pi_{[1,2k]},
    \qquad
    \Pi_{[k+1,3k]}\Pi_{BC}=\Pi_{[k+1,3k]}.
\]
It follows from \eqref{eq:colored_improper_cross_reduction} that
\begin{equation}
\label{eq:colored_improper_smaller_intervals}
    \|\Pi_{[k+1,3k]}E_kP_{\mathrm{imp}}\|
    \le
    \|\Pi_{BC}P_\times\Pi_{AB}\|.
\end{equation}

We now approximate \(\Pi_{AB}\) and \(\Pi_{BC}\) sector by sector, as in
Lemma~\ref{lem:colored_subchain_support_transfer}.  Call
\((\alpha,\eta)\) relevant to \(\mathcal W_\times\) on \(AB\) if
\(w_{AB}\in G^{AB}_{\alpha,\eta}\) for some
\(w\in\mathcal W_\times\), and put
\[
    p:=|\alpha|,
    \qquad
    v:=|\eta|.
\]
Thus \(p\) and \(v\) are the numbers of unbalanced down-steps and up-steps,
respectively, in the \(AB\)-restriction.  Similarly, call
\((\rho,\beta)\) relevant to \(\mathcal W_\times\) on \(BC\) if
\(w_{BC}\in G^{BC}_{\rho,\beta}\) for some
\(w\in\mathcal W_\times\), and put
\[
    r:=|\rho|,
    \qquad
    q:=|\beta|.
\]
Thus \(r\) and \(q\) count the unbalanced down-steps and up-steps,
respectively, in the \(BC\)-restriction.

Put
\[
    p_0:=\left(1+\frac c2\right)k,
    \qquad
    v_0:=\left(\frac12+\frac c2\right)k.
\]
The low-imbalance approximants below are defined in
\eqref{eq:colored_low_interface_set} and controlled by
Lemma~\ref{lem:colored_low_imbalance_approximation}.  The high-left and
high-right product approximants are defined in
\eqref{eq:colored_high_imbalance_left_product} and
\eqref{eq:colored_high_imbalance_right_product}, and controlled by
Lemma~\ref{lem:colored_high_imbalance_approximation}.

For each relevant \(AB\)-sector \((\alpha,\eta)\), choose its normalized
approximant as follows:
\begin{enumerate}
    \item If \(p>p_0\), use the high-left product approximation for the
    split
    \[
        AB=[1,k]\cup\bigl(AB\setminus[1,k]\bigr).
    \]
    It forces every site of \([1,k]\) to be a down-step.

    \item If \(p\le p_0\) and \(v\le v_0\), use the low-imbalance
    approximation across \(A|B\), with interface cutoff \(bk\).

    \item Otherwise, \(p\le p_0\) and \(v>v_0\).  Use the high-right
    product approximation obtained by splitting off the last
    \(\lfloor k/2\rfloor\) sites of \(B\). It forces every site of this
    block to be an up-step.
\end{enumerate}

For each relevant \(BC\)-sector \((\rho,\beta)\), use the reflected choices:
\begin{enumerate}
    \item If \(q>p_0\), use the high-right product approximation obtained
    by splitting off \([2k+1,3k]\).  It forces every site of this interval
    to be an up-step.

    \item If \(q\le p_0\) and \(r\le v_0\), use the low-imbalance
    approximation across \(B|C\), with interface cutoff \(bk\).

    \item Otherwise, \(q\le p_0\) and \(r>v_0\).  Use the high-left
    product approximation obtained by splitting off the first
    \(\lfloor k/2\rfloor\) sites of \(B\). It forces every site of this
    block to be a down-step.
\end{enumerate}

The low cases satisfy
\[
    p_0<|A|-bk=|C|-bk,
    \qquad
    v_0<|B|-bk
\]
for all sufficiently large \(k\). In every high case, the relevant
imbalance exceeds the length of the forced block by more than \(ck/3\).
Thus Lemma~\ref{lem:colored_high_imbalance_approximation} applies with
excess parameter \(c/3\).

Construct \(\widetilde\Pi_{AB}\) and \(\widetilde\Pi_{BC}\) from these
sectorwise choices as in
\eqref{eq:colored_relevant_sector_approximate_projector}.  We keep
\(P_\times\) intact; the cases only determine which approximant is used in
each relevant local sector.  Lemmas
\ref{lem:colored_low_imbalance_approximation} and
\ref{lem:colored_high_imbalance_approximation}, together with
\eqref{eq:colored_sectorwise_projector_norm}, give a uniformly
superpolynomially small sequence \(\varepsilon_k\) that bounds every relevant
rank-one projector error.

We next use the supports of these approximations to prove
\begin{equation}
\label{eq:colored_improper_exact_support_clash}
    \widetilde\Pi_{BC}P_\times\widetilde\Pi_{AB}=0.
\end{equation}
For the first \(AB\)-type, \([1,k]\) contains no up-step.  In the second
type, every supported walk has the form
\[
    w_Aw_B
    \in
    G^A_{\alpha,\omega}
    \times
    G^B_{\overleftarrow\omega,\eta}
\]
for some \(|\omega|<bk\).  Every up-step in \(A\) is therefore paired with
a down-step in \(AB\).  Since \([1,k]\subseteq A\), neither of the first two
\(AB\)-types is compatible with a balanced pair joining \([1,k]\) to
\([2k+1,3k]\).

By reflection, neither of the first two \(BC\)-types is compatible with such
a pair: the high-right approximant contains no down-step in \([2k+1,3k]\),
while in the low-imbalance approximant every down-step in \(C\) is paired
with an up-step in \(BC\).

The only remaining combination uses the high-right approximation on \(AB\)
and the high-left approximation on \(BC\).  These force, respectively, the
last and first \(\lfloor k/2\rfloor\) sites of \(B\) to consist of up-steps and
down-steps.  The two forced blocks overlap in
\[
    2\lfloor k/2\rfloor-|B|>0
\]
sites for all sufficiently large \(k\).  Their computational-basis supports
are therefore disjoint, proving
\eqref{eq:colored_improper_exact_support_clash}.

Lemma~\ref{lem:colored_subchain_support_transfer}(b) now gives
\[
    \|\Pi_{BC}P_\times\Pi_{AB}\|
    \le2\varepsilon_k.
\]
Together with \eqref{eq:colored_improper_smaller_intervals}, this proves the
claim.
\end{proof}

\appendix

\section{Approximation tools for orthogonal color sectors}
\label{app:colored_approximation_calculus}

We adapt the arguments of Lemmas~B.2, B.6, and B.9 of the spin-one proof
\cite{andrei2022spin} to sectors labeled by the color words of the unbalanced
steps. In the application of Lemma~B.6, orthogonality expresses the squared
norm error as a weighted average of the squared errors in individual sectors,
so no factor counting color words appears. Only the projector estimate
requires a new statement. Unlike Lemma~B.16, the bound below does not require
polynomially many sectors, because the norm of an orthogonal block-diagonal error is its
largest block norm.

\begin{lemma}[Sectorwise projector replacement]
\label{lem:colored_orthogonal_sector_calculus}
Let \(I\) be a finite index set, and let \(\{\mathcal H_i\}_{i\in I}\) be
mutually orthogonal subspaces of a Hilbert space \(\mathcal H\).
For normalized vectors \(u_i,v_i\in\mathcal H_i\), we have
\begin{equation}
\label{eq:colored_sectorwise_projector_norm}
    \left\|
        \sum_{i\in I}
        \left(\ket{u_i}\bra{u_i}-\ket{v_i}\bra{v_i}\right)
    \right\|
    =
    \sup_{i\in I}
    \sqrt{1-|\inner{u_i}{v_i}|^2}
    \le\sup_{i\in I}\|u_i-v_i\|.
\end{equation}
\end{lemma}

\begin{proof}
The operator is block diagonal with respect to the subspaces
\(\mathcal H_i\), so its norm is the supremum of the block norms. For
normalized \(u,v\),
\[
    \bigl\|\ket u\bra u-\ket v\bra v\bigr\|
    =\sqrt{1-|\inner{u}{v}|^2}
    \le\|u-v\|.
\]
\end{proof}

Extending these operators by the identity on the remaining sites leaves
their norms unchanged.

The following lemma applies these tools to the three approximations
used in the low-interface estimate.

\begin{lemma}[Approximations in the low-interface estimate]
\label{lem:colored_low_interface_approximations}
Under the parameter assumptions of
Subsection~\ref{subsec:colored_implemented_low_reduction}, there is a
nonnegative sequence \(\zeta_k\), independent of
\(\alpha,\beta,\phi_{\alpha,\beta}\), such that
\[
    \lim_{k\to\infty}k^m\zeta_k=0
    \qquad\text{for every }m\in\mathbb N,
\]
with the following property. Fix color words \(\alpha,\beta\) and a normalized
\(\phi_{\alpha,\beta}\in\range E_k\) as in that subsection, and write
\[
    p:=|\alpha|,
    \qquad
    q:=|\beta|.
\]
Thus \(p,q<(1+c)k\).
Use the notation of
\eqref{eq:colored_low_phi_prime},
\eqref{eq:colored_low_Aphi}, \eqref{eq:colored_low_FGS}, and
\eqref{eq:colored_low_BC_approximate_projector}.
If \(\|I_{\mathrm{low}}\|>0\), then
\begin{equation}
\label{eq:colored_low_approximation_chain_appendix}
\begin{aligned}
    \|\phi'_{\alpha,\beta}-A\phi_{\alpha,\beta}\|
    &\le\zeta_k,                                             \\
    \|\widehat G^{[1,3k]}_{\alpha,\beta}-FGS_{\alpha,\beta}\|
    &\le\zeta_k,                                             \\
    \sup_{\substack{0\le r<bk\\ \rho\in[s]^r}}
    \|\widehat G^{BC}_{\overleftarrow\rho,\beta}
        -\widehat G^{BC,<bk}_{\overleftarrow\rho,\beta}\|
    &\le\zeta_k.
\end{aligned}
\end{equation}
The bounds are uniform over all such color words and normalized vectors.
In addition,
\begin{equation}
\label{eq:colored_low_expectation_transfer_appendix}
    \left|
        \bra{\phi'_{\alpha,\beta}}\Pi_{BC}
        \ket{\phi'_{\alpha,\beta}}
        -\bra{A\phi_{\alpha,\beta}}\widetilde\Pi_{BC}
        \ket{A\phi_{\alpha,\beta}}
    \right|
    \le3\zeta_k.
\end{equation}
\end{lemma}

\begin{proof}
For normalized states \(x,y\) with nonnegative amplitudes in the computational
basis,
\[
    \|x-y\|^2
    =
    2(1-\inner{x}{y})
    \le
    2\bigl(1-|\inner{x}{y}|^2\bigr).
\]
We use this to convert the sectorwise infidelity estimates below into norm
estimates.

For the first bound, argue as in \cite[Lemma~B.6]{andrei2022spin}.
In the expansions \eqref{eq:colored_low_phi_prime} and
\eqref{eq:colored_low_Aphi}, distinct \(\eta\)'s label orthogonal
\(AB\)-sectors. Thus the squared norm error is a weighted average of the
squared termwise errors, with weights
\(\|\xi^C_{\overleftarrow\eta,\beta}\|^2\) summing to one by
\eqref{eq:colored_low_xi_normalization}.
Lemma~\ref{lem:colored_low_imbalance_approximation} and the initial norm
inequality therefore give
\(\|\phi'_{\alpha,\beta}-A\phi_{\alpha,\beta}\|\le\zeta_k\).

For the second bound, follow the two-stage argument of
\cite[Lemma~B.9]{andrei2022spin}. First truncate across \(AB|C\). Define
\[
    N^{\mathrm{out}}_{p,q}
    :=
    \sum_{0\le v<bk}s^vM^{AB}_{p,v}M^C_{v,q}
\]
and
\[
    \ket{F^{\mathrm{out}}_{\alpha,\beta}}
    :=
    \frac{1}{\sqrt{N^{\mathrm{out}}_{p,q}}}
    \sum_{0\le v<bk}\sum_{\eta\in[s]^v}
        \ket{G^{AB}_{\alpha,\eta}}
        \otimes
        \ket{G^C_{\overleftarrow\eta,\beta}}.
\]
Applied to the split \(ABC=(AB)C\),
Lemma~\ref{lem:colored_low_imbalance_approximation} shows that this state
approximates \(\widehat G^{[1,3k]}_{\alpha,\beta}\) with uniformly
superpolynomially small error.

The state \(FGS_{\alpha,\beta}\) also truncates the inner interface \(A|B\).
Indeed, \eqref{eq:colored_low_FGS} can be written as
\[
    \ket{FGS_{\alpha,\beta}}
    =
    \frac{1}{\sqrt{AN_{p,q}}}
    \sum_{0\le v<bk}\sum_{\eta\in[s]^v}
        \ket{G^{AB,<bk}_{\alpha,\eta}}
        \otimes
        \ket{G^C_{\overleftarrow\eta,\beta}}.
\]
Since
\(G^{AB,<bk}_{\alpha,\eta}\subseteq G^{AB}_{\alpha,\eta}\),
\eqref{eq:colored_low_AB_normalization} and the weighted-average calculation
of \cite[Lemma~B.6]{andrei2022spin} give
\[
    \left|
        \inner{F^{\mathrm{out}}_{\alpha,\beta}}
              {FGS_{\alpha,\beta}}
    \right|^2
    =
    \frac{AN_{p,q}}{N^{\mathrm{out}}_{p,q}}
    =
    \frac{
        \displaystyle
        \sum_{0\le v<bk}
            s^vM^{AB}_{p,v}M^C_{v,q}
            \frac{\mathcal N^{AB}_{p,v}}{M^{AB}_{p,v}}
    }{
        \displaystyle
        \sum_{0\le v<bk}s^vM^{AB}_{p,v}M^C_{v,q}
    }.
\]
Therefore,
\[
    1-
    \left|
        \inner{F^{\mathrm{out}}_{\alpha,\beta}}
              {FGS_{\alpha,\beta}}
    \right|^2
    \le
    \sup_{0\le v<bk}
    \left(
        1-\frac{\mathcal N^{AB}_{p,v}}{M^{AB}_{p,v}}
    \right).
\]
The right-hand side is uniformly superpolynomially small by
Lemma~\ref{lem:colored_low_imbalance_approximation}. The transitivity estimate
\cite[Lemma~B.2]{andrei2022spin} and the initial norm inequality give the
second bound in
\eqref{eq:colored_low_approximation_chain_appendix}.

For the third bound, apply the low-imbalance approximation to the split
\(BC=B\cup C\). Here \(r<bk\) and \(q<(1+c)k\), and the margins in
\eqref{eq:colored_low_parameter_choice} verify its hypotheses uniformly.
Enlarge \(\zeta_k\) once to cover all three bounds.

For the expectation bound, we compare the projectors only on the
\(BC\)-sectors that can occur in \(A\phi_{\alpha,\beta}\). Using the color-sector
notation from Subsection~\ref{subsec:colored_subchain_relations}, set
\[
    \mathcal K_\beta
    :=
    \mathcal H_A\otimes
    \left(
        \bigoplus_{\substack{0\le r<bk\\ \rho\in[s]^r}}
            \mathcal H^{BC}_{\overleftarrow\rho,\beta}
    \right)
    \subseteq\mathcal H_{[1,3k]}.
\]
By Lemma~\ref{lem:colored_three_part_cut_decomposition},
\(\chi^C_{\overleftarrow\eta,\beta}
\in\mathcal H^C_{\overleftarrow\eta,\beta}\), with the sector notation of
Subsection~\ref{subsec:colored_subchain_relations}. Thus the crossing colors
\(\eta\) pair inside \(BC\), and \eqref{eq:colored_low_Aphi_expansion} gives
\(A\phi_{\alpha,\beta}\in\mathcal K_\beta\).
The vectors \(\phi'_{\alpha,\beta}\) and \(A\phi_{\alpha,\beta}\) are
normalized by \eqref{eq:colored_low_phi_prime},
\eqref{eq:colored_low_Aphi}, and \eqref{eq:colored_low_xi_normalization}.
By \eqref{eq:colored_low_BC_approximate_projector},
\(\widetilde\Pi_{BC}\) vanishes on every \(BC\)-sector not appearing in its
defining sum. On each local sector in this sum, \(\Pi_{BC}\) and
\(\widetilde\Pi_{BC}\) are the rank-one projectors onto
\(\widehat G^{BC}_{\overleftarrow\rho,\beta}\) and
\(\widehat G^{BC,<bk}_{\overleftarrow\rho,\beta}\), respectively.
Lemma~\ref{lem:colored_orthogonal_sector_calculus} and the third
approximation bound, followed by extension by the identity on \(A\), give
\[
    \left\|
        \left.(\Pi_{BC}-\widetilde\Pi_{BC})\right|_{\mathcal K_\beta}
    \right\|
    \le\zeta_k.
\]
Add and subtract
\(\bra{A\phi_{\alpha,\beta}}\Pi_{BC}\ket{A\phi_{\alpha,\beta}}\).
Since \(\Pi_{BC}\) is contractive,
\[
\begin{aligned}
    &\left|
        \bra{\phi'_{\alpha,\beta}}\Pi_{BC}\ket{\phi'_{\alpha,\beta}}
        -
        \bra{A\phi_{\alpha,\beta}}\widetilde\Pi_{BC}
        \ket{A\phi_{\alpha,\beta}}
    \right|                                                     \\
    &\qquad\le
    2\|\phi'_{\alpha,\beta}-A\phi_{\alpha,\beta}\|
    +
    \left\|
        \left.(\Pi_{BC}-\widetilde\Pi_{BC})\right|_{\mathcal K_\beta}
    \right\|
    \le3\zeta_k.
\end{aligned}
\]
\end{proof}

In the remaining arguments, support conditions make products involving the
approximate subchain projectors zero. The following lemma then bounds the
same products with the exact projectors, without summing errors over color
sectors.

\begin{lemma}[Sectorwise support transfer for subchain projectors]
\label{lem:colored_subchain_support_transfer}
Let \(S\) be an interval, let \(\mathcal W\) be a set of
computational-basis walks on \(S\), and let
\[
    P:=\sum_{w\in\mathcal W}\ket w\bra w.
\]
Let \(I\subseteq S\) be a subinterval, with ground-space projector \(\Pi_I\).

Call \((\gamma,\delta)\) relevant to \(\mathcal W\) on \(I\) if
\(w_I\in G^I_{\gamma,\delta}\) for some \(w\in\mathcal W\).
For each relevant pair, choose a normalized state
\[
    \ket{\widetilde G^I_{\gamma,\delta}}
    \in\mathcal H^I_{\gamma,\delta}
\]
and suppose that
\begin{equation}
\label{eq:colored_relevant_sector_projector_error}
    \sup_{(\gamma,\delta)\,\mathrm{relevant}}
    \left\|
        \ket{\widehat G^I_{\gamma,\delta}}
        \bra{\widehat G^I_{\gamma,\delta}}
        -
        \ket{\widetilde G^I_{\gamma,\delta}}
        \bra{\widetilde G^I_{\gamma,\delta}}
    \right\|
    \le\varepsilon_I.
\end{equation}
Define the corresponding projector on \(\mathcal H_I\) by
\begin{equation}
\label{eq:colored_relevant_sector_approximate_projector}
    \widetilde\Pi_I
    :=
    \sum_{(\gamma,\delta)\,\mathrm{relevant}}
        \ket{\widetilde G^I_{\gamma,\delta}}
        \bra{\widetilde G^I_{\gamma,\delta}},
\end{equation}
which is an orthogonal projector and is zero on every other local sector.

\emph{(a) One-sided support transfer.}  If
\(P\widetilde\Pi_I=0\), then
\begin{equation}
\label{eq:colored_sectorwise_one_sided_projector_bound}
    \|P\Pi_I\|=\|\Pi_IP\|\le\varepsilon_I.
\end{equation}

\emph{(b) Two-sided support transfer.}
Let \(J\subseteq S\) be another subinterval.  Repeat
the preceding construction, including the definition of relevance and
equations~\eqref{eq:colored_relevant_sector_projector_error} and
\eqref{eq:colored_relevant_sector_approximate_projector}, with \(I\) replaced
by \(J\) and using the same set \(\mathcal W\).  Denote the resulting
projector and error bound by \(\widetilde\Pi_J\) and \(\varepsilon_J\).  If
\(\widetilde\Pi_JP\widetilde\Pi_I=0\), then
\begin{equation}
\label{eq:colored_sectorwise_two_sided_projector_bound}
    \|\Pi_JP\Pi_I\|\le\varepsilon_I+\varepsilon_J.
\end{equation}
\end{lemma}

\begin{proof}
On the orthogonal direct sum of the relevant local sectors, \(\Pi_I\) and
\(\widetilde\Pi_I\) have the rank-one blocks in
\eqref{eq:colored_relevant_sector_projector_error}.
Lemma~\ref{lem:colored_orthogonal_sector_calculus} bounds their difference
on this subspace by \(\varepsilon_I\). The same bound holds after extension
by the identity outside \(I\).

If \(w\in\mathcal W\) is locally properly colored on \(I\), then \(w_I\)
lies in one of these relevant sectors. If \(w_I\) is locally improperly
colored, both \(\Pi_I\) and \(\widetilde\Pi_I\) annihilate \(\ket w\). Hence
\[
    \|(\Pi_I-\widetilde\Pi_I)P\|
    \le\varepsilon_I.
\]
Taking adjoints gives the same bound for
\(P(\Pi_I-\widetilde\Pi_I)\).  If \(P\widetilde\Pi_I=0\), then
\[
    P\Pi_I=P(\Pi_I-\widetilde\Pi_I),
\]
which proves part~(a).  The same argument, with \(I\) replaced by \(J\),
gives
\[
    \|(\Pi_J-\widetilde\Pi_J)P\|
    \le\varepsilon_J.
\]
Since
\(\widetilde\Pi_JP\widetilde\Pi_I=0\),
\[
    \Pi_JP\Pi_I
    =
    (\Pi_J-\widetilde\Pi_J)P\Pi_I
    +\widetilde\Pi_JP(\Pi_I-\widetilde\Pi_I).
\]
The two terms have norms at most \(\varepsilon_J\) and
\(\varepsilon_I\), respectively.
\end{proof}

\section{Proof of the \texorpdfstring{\(II_b\)}{IIb} estimate}
\label{app:colored_high_alpha_IIb}

We follow the strategy of
\cite[Appendix~B.6]{andrei2022spin}. In the colored model, the estimates must
be uniform over the color words of the unbalanced steps. We divide the
computational-basis support of \(II_b\) into four classes. For each class, the
relevant local ground states have low- or high-imbalance approximants whose
supports are disjoint from the selected walks.
Lemma~\ref{lem:colored_subchain_support_transfer} then gives the required
operator-norm estimate without counting color sectors.

\begin{proof}[Proof of Lemma~\ref{lem:colored_high_alpha_IIb}]
Fix \(\alpha,\beta\) and the normalized vector
\(\phi_{\alpha,\beta}\) from the statement of the lemma, and set
\(p:=|\alpha|\).
Recall that a summand of \(II\) has the form
\[
    \ket{\widehat G^{[1,2k]}_{\alpha',\nu}}
    \otimes
    \ket{\psi^2_{\overleftarrow{\nu}\rho,\beta}},
    \qquad
    \alpha=\alpha'\rho,
    \quad
    \rho\ne\varnothing,
\]
where \(\overleftarrow\nu\) denotes the reversal of \(\nu\).

Here \(\alpha^{\mathrm L}\) is the length-\(k\) prefix of \(\alpha\), and
\(Q_{\alpha^{\mathrm L}}\) is the diagonal projection onto computational-basis
walks satisfying
\[
    [1,k]=d^{\alpha^{\mathrm L}},
\]
where \(d^\sigma\) is the colored down-string with color word \(\sigma\).
By definition,
\[
    \ket{II_b}
    =
    \left(\mathbf 1-Q_{\alpha^{\mathrm L}}\right)\ket{II}.
\]
Define the computational-basis support of \(\ket{II_b}\) by
\[
    W_b
    :=
    \left\{
        w:\inner{w}{II_b}\ne0
    \right\}.
\]
The projections \(P_1,\ldots,P_4\) below are the diagonal projections
onto four successively defined, mutually disjoint subsets of \(W_b\).
Since \(Q_{\alpha^{\mathrm L}}\) is diagonal and
\(\ket{II_b}=(\mathbf 1-Q_{\alpha^{\mathrm L}})\ket{II}\), every walk in
\(W_b\) is annihilated by \(Q_{\alpha^{\mathrm L}}\).  Consequently,
\[
    P_jQ_{\alpha^{\mathrm L}}
    =
    Q_{\alpha^{\mathrm L}}P_j
    =0,
    \qquad
    P_j\left(\mathbf 1-Q_{\alpha^{\mathrm L}}\right)
    =P_j,
    \qquad j=1,\ldots,4.
\]

For each \(w\in W_b\), its restriction to \([1,2k]\) determines a unique
sector \((\alpha',\nu)\) and hence a unique factorization
\(\alpha=\alpha'\rho\).  Write
\[
    z:=|\rho|,
    \qquad
    v:=|\nu|,
\]
suppressing their dependence on \(w\).  Thus \(z\) is the minimum height on
\([1,2k]\), while \(z+v\) is the height after site \(2k\). The corresponding
sector on the last \(k\) sites is nonempty only if
\(z+v+|\beta|\le k\), and hence \(|\beta|\le k\).
Let \(\gamma\) be the unbalanced down-word of the restriction of \(w\) to
\([k+1,3k]\), and set \(r:=|\gamma|\).  All quantities in the case split
are understood as functions of \(w\).
Equivalently, \(r\) is the height after site \(k\), measured above the
minimum attained on \([2k+1,3k]\).  By the definition of \(II\), every
walk in its support attains height zero on \([2k+1,3k]\), but
not on \([1,2k]\).
\begin{figure}[t]
\centering
\begin{tikzpicture}[x=0.42cm,y=0.42cm]

\colorlet{rhocol}{red!75!black}
\colorlet{zcol}{green!50!black}
\colorlet{vcol}{blue!70!black}

\def\xL{0}
\def\xAB{10}
\def\xForceEnd{16}
\def\xBC{20}
\def\xR{30}

\def\zbase{1.8}
\def\yP{7.7}
\def\yr{6.0}
\def\yForceEnd{1.8}
\def\yBC{4.7}
\def\yq{3.7}

\draw[gray] (\xL,0) -- (\xR,0);

\draw[dashed, gray] (\xL,0) -- (\xL,9);
\draw[dashed, gray] (\xAB,0) -- (\xAB,9);
\draw[dashed, gray] (\xBC,0) -- (\xBC,9);
\draw[dashed, gray] (\xR,0) -- (\xR,9);

\node[below] at (5,-1.1) {\([1,k]\)};
\node[below] at (15,-1.1) {\([k+1,2k]\)};
\node[below] at (25,-1.1) {\([2k+1,3k]\)};

\draw[very thick, line cap=round]
(\xL,\yP) --
(2.8,3.7) --
(5.0,5.4) --
(7.0,3.5) --
(\xAB,\yr) --
(\xForceEnd,\yForceEnd) --
(\xBC,\yBC) --
(24.0,0) --
(\xR,\yq);

\fill (\xL,\yP) circle (0.12);
\fill (\xAB,\yr) circle (0.12);
\fill (\xForceEnd,\yForceEnd) circle (0.12);
\fill (\xBC,\yBC) circle (0.12);
\fill (\xAB,0) circle (0.12);
\fill (\xBC,0) circle (0.12);
\fill (\xR,\yq) circle (0.12);

\draw[dotted, thick, zcol] (\xL,\zbase) -- (\xBC,\zbase);
\node[left, zcol] at (\xL-0.3,\zbase) {\(z\)};

\draw[<->, rhocol, thick] (\xAB,0) -- (\xAB,\yr);
\node[right, rhocol] at (\xAB+0.25,3.0) {\(r\)};

\draw[<->, vcol, thick] (\xBC,\zbase) -- (\xBC,\yBC);
\node[right, vcol] at (\xBC+0.25,3.4) {\(v\)};

\node[left] at (\xL-0.35,\yP+0.1) {\(|\alpha|\)};
\node[right] at (\xR+0.35,\yq) {\(|\beta|\)};

\end{tikzpicture}
\caption{Height parameters for \(w\in W_b\): \(r\) is the height after
site \(k\), \(z\) is the minimum on \([1,2k]\), and \(z+v\) is the height
after site \(2k\).}
\label{fig:colored_high_alpha_height_parameters}
\end{figure}
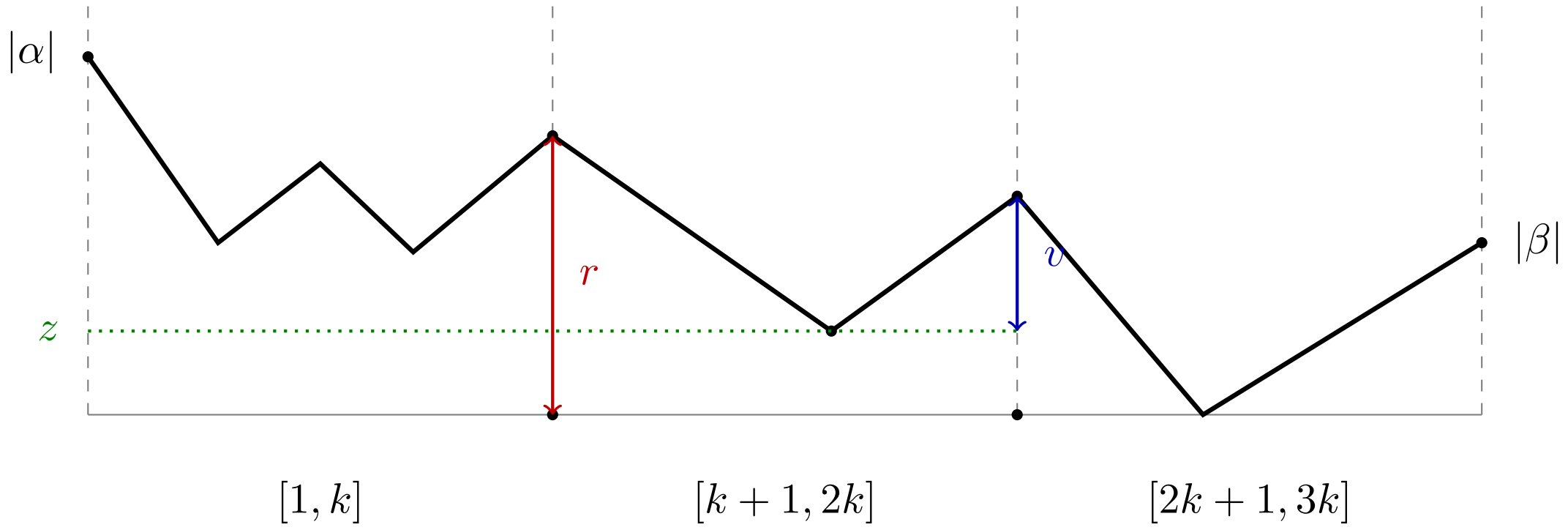

The uniform low- and high-imbalance approximation lemmas provide a sequence
\(\varepsilon_k\), superpolynomially small in \(k\), that bounds every
sectorwise projector error below. In each case, use the construction in
Lemma~\ref{lem:colored_subchain_support_transfer} on the indicated interval,
with the set of walks selected by \(P_j\). Form the approximate projector
from the normalized approximants given below, using only the local color
sectors relevant to this set. By part~(a) of the lemma, it suffices to
verify that \(P_j\) annihilates this approximate projector. The strict
inequalities in Cases~1 and~4 verify
Assumption~\ref{ass:colored_low_imbalance_parameters} with fixed linear gaps.

\smallskip
\noindent\emph{Case 1: \(r\le(1-c)k\).}

Let \(P_1\) select the walks in \(W_b\) satisfying this inequality.  Split
\([k+1,3k]\) after site \((2-c/2)k\); the two pieces have lengths
\((1-c/2)k\) and \((1+c/2)k\).  Since
\[
    r\le(1-c)k<(1-c/2-b)k,
    \qquad
    |\beta|\le k<(1+c/2-b)k,
\]
the low-imbalance approximation applies uniformly to
\(\ket{\widehat G^{[k+1,3k]}_{\gamma,\beta}}\).  Its approximant is
supported on walks attaining their minimum on both sides of the cut.  The
walks selected by \(P_1\) do not attain their minimum on the left side, so
their local support is disjoint from that of the approximant.  Hence
\(P_1\widetilde\Pi_{[k+1,3k]}^{(1)}=0\), and
Lemma~\ref{lem:colored_subchain_support_transfer}(a) gives
\[
    \left\|
        \Pi_{[k+1,3k]}P_1
    \right\|
    \le
    \varepsilon_k.
\]

For all remaining walks, \(r>(1-c)k\). Let \(\ell\) be the actual length
of the rounded block \([k+1,(2-2c)k]\), and let \(\gamma^0\) be the
length-\(\ell\) prefix of \(\gamma\).

\smallskip
\noindent\emph{Case 2: the forced block is absent.}

Let \(P_2\) select the remaining walks whose restriction to
\([k+1,k+\ell]\) is not \(d^{\gamma^0}\). For all sufficiently large \(k\),
\[
    r-\ell>\frac c2k.
\]
The high-imbalance approximation, with excess parameter \(c/2\), applied to
\(\ket{\widehat G^{[k+1,3k]}_{\gamma,\beta}}\), forces
\(d^{\gamma^0}\) on this interval.  Thus the selected local support is
disjoint from that of the approximant.  Therefore
\(P_2\widetilde\Pi_{[k+1,3k]}^{(2)}=0\), and
Lemma~\ref{lem:colored_subchain_support_transfer}(a) gives
\[
    \left\|
        \Pi_{[k+1,3k]}P_2
    \right\|
    \le
    \varepsilon_k.
\]

It remains to consider walks containing the forced block.  Comparing the
heights at its endpoint, after site \(k\), and after site \(2k\) gives
\[
    \max\{0,r-k\}
    \le z\le r-\ell,
    \qquad
    z+v
    \le r+k-2\ell.
\]

\smallskip
\noindent\emph{Case 3: \(p-r>\frac{5c}{2}k\).}

Let \(P_3\) select the remaining walks satisfying this inequality.  Since
\(z\le r-\ell\),
\[
    |\alpha'|
    =p-z
    =(p-r)+(r-z)
    >\frac{5c}{2}k+\ell.
\]
For all sufficiently large \(k\), this exceeds \((1+c/3)k\).
Since \(\alpha'\) is a prefix of \(\alpha\) and \(|\alpha'|>k\), the
high-imbalance approximation, with excess parameter \(c/3\), applied to
\(\ket{\widehat G^{[1,2k]}_{\alpha',\nu}}\) at the cut after site \(k\),
is supported on walks satisfying
\[
    [1,k]=d^{\alpha^{\mathrm L}}.
\]
The approximant lies in \(\range Q_{\alpha^{\mathrm L}}\), whereas
\(P_3Q_{\alpha^{\mathrm L}}=0\).  Thus the selected support is disjoint from
that of the approximant, so
\(P_3\widetilde\Pi_{[1,2k]}^{(3)}=0\).  Lemma~\ref{lem:colored_subchain_support_transfer}(a)
yields
\[
    \left\|
        P_3\Pi_{[1,2k]}
    \right\|
    \le
    \varepsilon_k.
\]

\smallskip
\noindent\emph{Case 4: \(p-r\le\frac{5c}{2}k\).}

Let \(P_4\) select all remaining walks.  The preceding bounds imply
\[
    p-z
    \le p-r+k
    \le\left(1+\frac{5c}{2}\right)k,
    \qquad
    v
    \le r+k-2\ell-\max\{0,r-k\}
    \le2(k-\ell).
\]
Split \([1,2k]\) after site \((1+3c)k\). Since \(b<c/2\) and
\(7c+b<1\), the preceding bounds give
\[
    p-z<(1+3c-b)k,
    \qquad
    v<(1-3c-b)k,
\]
with fixed positive margins. The low-imbalance approximation therefore
applies uniformly to
\(\ket{\widehat G^{[1,2k]}_{\alpha',\nu}}\).  Its approximant is
supported on walks whose height above the \([1,2k]\)-minimum at the cut is
less than \(bk\).

The cut lies inside the forced block because \(5c<1\). The distance from
the cut to the end of this block exceeds \(bk\), since \(1-5c>b\).
Every walk selected by \(P_4\) consists of down-steps between these two
positions, so its height at the cut exceeds the \([1,2k]\)-minimum by more
than \(bk\). Thus no restriction to \([1,2k]\) of a walk selected by \(P_4\)
occurs in the computational-basis support of the approximant. Hence
\(P_4\widetilde\Pi_{[1,2k]}^{(4)}=0\), and
Lemma~\ref{lem:colored_subchain_support_transfer}(a) gives
\[
    \left\|
        P_4\Pi_{[1,2k]}
    \right\|
    \le
    \varepsilon_k.
\]

By construction,
\[
    \ket{II_b}
    =
    \sum_{j=1}^4P_j\ket{II_b}.
\]
Although \(\ket{II_b}\) need not lie in
\(\range\Pi_{[1,2k]}\), for \(j=3,4\) we have
\[
    P_j\ket{II_b}
    =P_j\left(\mathbf 1-Q_{\alpha^{\mathrm L}}\right)\ket{II}
    =P_j\ket{II}
    =P_j\Pi_{[1,2k]}\ket{II}.
\]
Here the second equality uses
\(P_j(\mathbf 1-Q_{\alpha^{\mathrm L}})=P_j\), and the last uses
\(\Pi_{[1,2k]}\ket{II}=\ket{II}\).

Finally, \(\|II_b\|\le\|II\|\le1\). The first inequality follows because
\(\mathbf 1-Q_{\alpha^{\mathrm L}}\) is an orthogonal projection; the second
follows from the orthogonal decomposition
\(\ket{\phi_{\alpha,\beta}}=\ket I+\ket{II}+\ket{III}\). Using the four
estimates above and the contractivity of \(\Pi_{[k+1,3k]}\),
\[
\begin{aligned}
    \left\|
        \Pi_{[k+1,3k]}\ket{II_b}
    \right\|
    &\le
    \sum_{j=1}^2
    \left\|
        \Pi_{[k+1,3k]}P_j
    \right\|\|II_b\| \\
    &\quad+
    \sum_{j=3}^4
    \left\|
        P_j\Pi_{[1,2k]}
    \right\|\|II\| \\
    &\le
    2\varepsilon_k\|II_b\|
    +2\varepsilon_k\|II\|
    \le
    4\varepsilon_k
    \longrightarrow0.
\end{aligned}
\]
The convergence is uniform in \(\alpha,\beta\) and in the normalized vector
\(\phi_{\alpha,\beta}\), as required.
\end{proof}
\section{Reduction to the truncated low-imbalance term}
\label{app:colored_low_reduction}

This appendix proves the sectorwise reduction used in the low-imbalance
argument.  We first specialize
Lemma~\ref{lem:colored_subchain_support_transfer} and then treat
\(I_{\mathrm{tail}}\), \(II\), and \(III\) separately.  In each case, a
partition by interface imbalances lets us prove the estimate by comparing
the supports of the selected walks and the low- or high-imbalance
approximations. We use the decomposition
\[
    [1,3k]=ABC,
    \qquad
    |A|=|C|=(1+2c)k,
    \qquad
    |B|=(1-4c)k,
\]
with
\[
    0<c<\frac1{64},
    \qquad
    0<b<\frac c2.
\]
Fix the color words of the unbalanced down- and up-steps,
\[
    \alpha\in[s]^p,
    \qquad
    \beta\in[s]^q,
    \qquad
    p,q<(1+c)k,
\]
and a normalized vector
\[
    \phi_{\alpha,\beta}\in\range E_k.
\]
Since \(AB\subset[1,2k]\), one has
\[
    \Pi_{AB}\phi_{\alpha,\beta}=\phi_{\alpha,\beta}.
\]
Retain the three-line decomposition
\eqref{eq:colored_low_three_part_decomposition} across \(AB\,|\,C\).
The reversals in the \(C\)-side down-words are required by the last-in,
first-out matching rule.  Let \(I,II,III\) denote its three lines, and split
\[
    I=I_{\mathrm{low}}+I_{\mathrm{tail}}
\]
according to whether \(v<bk\) or \(v\ge bk\).

\begin{proof}[Proof of Lemma~\ref{lem:colored_low_reduction}]
We prove that there is a sequence \(\tau_k=o(1)\), independent of
\(\alpha,\beta\) and of the normalized vector
\(\phi_{\alpha,\beta}\in\range E_k\), such that
\begin{equation}
\label{eq:colored_low_appendix_bad_norms}
    \|\Pi_{BC}I_{\mathrm{tail}}\|
    +
    \|\Pi_{BC}II\|
    +
    \|\Pi_{BC}III\|
    \le\tau_k.
\end{equation}
Consequently,
\begin{equation}
\label{eq:colored_low_appendix_matrix_reduction}
    \bra{\phi_{\alpha,\beta}}\Pi_{BC}
    \ket{\phi_{\alpha,\beta}}
    =
    \bra{I_{\mathrm{low}}}\Pi_{BC}
    \ket{I_{\mathrm{low}}}
    +o(1)
\end{equation}
uniformly in the low-imbalance regime.
\subsection{Approximate-projector bounds}
\label{subsec:colored_low_reduction_projector_bounds}

We apply Lemma~\ref{lem:colored_subchain_support_transfer} in the following
uniform form. Each diagonal projection \(P\) below selects a collection of
computational-basis walks. For \(J=AB\) or \(BC\), construct
\(\widetilde\Pi_J\) using the specified normalized low- or high-imbalance
approximant in every local color sector relevant to those walks. The
approximation lemmas provide a single sequence \(\varepsilon_k\), uniform and
superpolynomially small, that bounds all resulting sector-projector errors.
Whenever the support descriptions give \(P\widetilde\Pi_J=0\), part~(a) of
the lemma yields
\begin{equation}
\label{eq:colored_low_appendix_one_sided_bound}
    \|P\Pi_J\|=\|\Pi_JP\|
    \le\varepsilon_k,
\end{equation}
whereas the identity
\(\widetilde\Pi_{BC}P\widetilde\Pi_{AB}=0\) and
part~(b) give
\begin{equation}
\label{eq:colored_low_appendix_two_sided_bound}
    \|\Pi_{BC}P\Pi_{AB}\|
    \le2\varepsilon_k.
\end{equation}
The approximate projectors are chosen separately in each case. We first
prove the displayed one- or two-sided identity using the supports and then
apply the corresponding estimate.

For clarity, we list the four kinds of approximants used below.
\begin{itemize}
    \item The low-imbalance approximant on \(AB=A\cup B\) is a sum of
    vectors
    \[
        \ket{G^A_{\gamma,\omega}}
        \otimes
        \ket{G^B_{\overleftarrow\omega,\delta}},
        \qquad
        |\omega|<bk.
    \]
    Every walk in its support reaches its \(AB\)-minimum in both \(A\)
    and \(B\), and its height at the \(A|B\) cut above that minimum is
    \(<bk\).

    \item The low-imbalance approximant on \(BC=B\cup C\) is a sum of
    vectors
    \[
        \ket{G^B_{\gamma,\omega}}
        \otimes
        \ket{G^C_{\overleftarrow\omega,\delta}},
        \qquad
        |\omega|<bk.
    \]
    Every walk in its support reaches its \(BC\)-minimum in both \(B\)
    and \(C\), and its height at the \(B|C\) cut above that minimum is
    \(<bk\).

    \item For the high right-imbalance approximation on \(AB\), split off
    the last \(\lfloor k/2\rfloor\) sites of \(B\). The approximant forces
    all these sites to be up-steps, with the colors prescribed by the
    corresponding suffix of the right unbalanced-up color word.

    \item For the high left-imbalance approximation on \(BC\), split off
    the first \(\lfloor k/2\rfloor\) sites of \(B\). The approximant forces
    all these sites to be down-steps, with the colors prescribed by the
    corresponding prefix of the left unbalanced-down color word.
\end{itemize}
The two forced regions overlap for all sufficiently large \(k\), since
\begin{equation}
\label{eq:colored_low_appendix_forced_overlap}
    2\lfloor k/2\rfloor-|B|>0.
\end{equation}

We choose two thresholds so that each case either lies in the low-imbalance
regime or has an imbalance exceeding the forced-block length
\(\lfloor k/2\rfloor\) by a linear margin. Set
\begin{equation}
\label{eq:colored_low_appendix_thresholds}
    R_0:=\frac23|B|,
    \qquad
    V_0:=\left(\frac12+c\right)k.
\end{equation}
The restrictions \(c<1/64\) and \(b<c/2\) imply, for all sufficiently
large \(k\),
\begin{equation}
\label{eq:colored_low_appendix_margins}
    bk<R_0<|B|-bk,
    \qquad
    V_0<R_0-bk,
    \qquad
    \frac k2<\min\{R_0,V_0\}.
\end{equation}
In addition,
\[
    p<(1+c)k<|A|-bk,
    \qquad
    q<(1+c)k<|C|-bk.
\]
These bounds verify the hypotheses of the low-imbalance approximation for
every boundary length occurring below: an \(AB\) right imbalance is bounded
by either \(V_0\) or \(R_0-bk\), and a \(BC\) left imbalance is bounded by
\(R_0\). The high-imbalance approximations split off the last
\(\lfloor k/2\rfloor\) sites of \(B\) from \(AB\), or the first
\(\lfloor k/2\rfloor\) sites from \(BC\). The final
inequality in \eqref{eq:colored_low_appendix_margins} provides a fixed linear
margin between the relevant imbalance and the length of the forced block,
since both \(R_0-k/2\) and \(V_0-k/2\) are bounded below by positive
multiples of \(k\) for all sufficiently large \(k\). In particular, all
these high-imbalance applications may use the fixed excess parameter
\(c/2\).

\subsection{The \texorpdfstring{\(I_{\mathrm{tail}}\)}{I-tail} term}
\label{subsec:colored_low_reduction_tail}

The first two cases below use the support of the low-imbalance
approximation on \(BC\) and \(AB\), respectively. The third uses the fact
that the high-imbalance approximations force opposite steps on overlapping
blocks.

Let \(P_{\mathrm{tail}}\) be the diagonal projection onto the
computational-basis walks in the first line of
\eqref{eq:colored_low_three_part_decomposition} for which
\[
    v:=|\eta|\ge bk.
\]
The height profile of each such walk attains zero in both \(AB\) and \(C\).
Consequently, the minimum height of its restriction to \(BC\) is zero.  Let
\(r\) be the length of the unbalanced down-word of the \(BC\)-restriction.
Equivalently, \(r\) is the height at the \(A|B\) cut.  Partition
\(P_{\mathrm{tail}}\) into the following three mutually
orthogonal diagonal projections:
\begin{align*}
    P_{\mathrm{tail},1}
    &: \quad r<R_0,                                           \\
    P_{\mathrm{tail},2}
    &: \quad r\ge R_0,\quad v<V_0,                            \\
    P_{\mathrm{tail},3}
    &: \quad r\ge R_0,\quad v\ge V_0.
\end{align*}

For \(P_{\mathrm{tail},1}\), the numbers of unbalanced down-steps and up-steps
on \(BC\) satisfy
\(r<R_0<|B|-bk\) and \(q<|C|-bk\), so the low-imbalance approximation
on \(BC\) applies. The approximant is supported on walks with \(B|C\)
interface length \(<bk\).
The selected walks have interface length \(v\ge bk\), so the two supports
are disjoint.  Thus
\(P_{\mathrm{tail},1}\widetilde\Pi_{BC}=0\), and
\eqref{eq:colored_low_appendix_one_sided_bound} gives
\begin{equation}
\label{eq:colored_low_appendix_tail_case1}
    \|\Pi_{BC}P_{\mathrm{tail},1}\|\le\varepsilon_k.
\end{equation}

For \(P_{\mathrm{tail},2}\), the numbers of unbalanced down-steps and up-steps
on \(AB\) satisfy
\(p<|A|-bk\) and \(v<V_0<|B|-bk\).  The low-imbalance approximant on
\(AB\) has \(A|B\) interface height \(<bk\).  Since these walks attain height
zero in both \(AB\) and \(C\), that interface height equals \(r\).  It cannot
satisfy \(r\ge R_0>bk\).  Hence
\(P_{\mathrm{tail},2}\widetilde\Pi_{AB}=0\), and
\eqref{eq:colored_low_appendix_one_sided_bound} gives
\begin{equation}
\label{eq:colored_low_appendix_tail_case2}
    \|P_{\mathrm{tail},2}\Pi_{AB}\|\le\varepsilon_k.
\end{equation}

For \(P_{\mathrm{tail},3}\), use the high right-imbalance approximant on
\(AB\) and the high left-imbalance approximant on \(BC\).  The first forces
the last \(\lfloor k/2\rfloor\) sites of \(B\) to be up-steps, while the
second forces the first \(\lfloor k/2\rfloor\) sites of \(B\) to be
down-steps. By
\eqref{eq:colored_low_appendix_forced_overlap}, no computational-basis walk
belongs to both supports.  Therefore
\(\widetilde\Pi_{BC}P_{\mathrm{tail},3}\widetilde\Pi_{AB}=0\), and
\eqref{eq:colored_low_appendix_two_sided_bound} gives
\begin{equation}
\label{eq:colored_low_appendix_tail_case3}
    \|\Pi_{BC}P_{\mathrm{tail},3}\Pi_{AB}\|
    \le2\varepsilon_k.
\end{equation}

Because \(I_{\mathrm{tail}}=P_{\mathrm{tail}}\phi_{\alpha,\beta}\) and
\(\Pi_{AB}\phi_{\alpha,\beta}=\phi_{\alpha,\beta}\), the three estimates
above and the triangle inequality give
\begin{equation}
\label{eq:colored_low_appendix_tail_conclusion}
    \|\Pi_{BC}I_{\mathrm{tail}}\|
    \le4\varepsilon_k=o(1).
\end{equation}
No estimate on \(\|I_{\mathrm{tail}}\|\) is needed.

\subsection{The \texorpdfstring{\(II\)}{II} term}
\label{subsec:colored_low_reduction_II}

Here the location of height zero rules out the low-imbalance supports.
When both relevant imbalances are large, the approximations used for
\(I_{\mathrm{tail}}\) again force opposite steps on overlapping blocks.

Let \(P_{II}\) be the diagonal projection onto the walks in the second line
of \eqref{eq:colored_low_three_part_decomposition}.  For such a walk,
write
\[
    \alpha=\alpha'\rho,
    \qquad
    z:=|\rho|\ge1,
    \qquad
    v:=|\eta|,
    \qquad
    m:=z+v.
\]
The walk attains height zero in \(C\), but not in \(AB\).  Its minimum height
on \(AB\) is therefore \(z\), while its height at the \(B|C\) cut is \(m\).
This agrees with the \(C\)-side down-word
\[
    \overleftarrow\eta\rho
\]
in \eqref{eq:colored_low_three_part_decomposition}.

As in the preceding subsection, let \(r\) be the length of the unbalanced
down-word of the \(BC\)-restriction.  Since the walk attains height zero in
\(C\), \(r\) is its height at the \(A|B\) cut.  Partition \(P_{II}\) into
\begin{align*}
    P_{II,1}
    &: \quad r<R_0,                                           \\
    P_{II,2}
    &: \quad r\ge R_0,\quad m<R_0-bk,                         \\
    P_{II,3}
    &: \quad r\ge R_0,\quad m\ge R_0-bk,\quad v\ge V_0,       \\
    P_{II,4}
    &: \quad r\ge R_0,\quad m\ge R_0-bk,\quad v<V_0.
\end{align*}
These cases are disjoint and cover all the selected walks.

For \(P_{II,1}\), the low-imbalance approximation on \(BC\) applies. Every
walk in the support of the approximant reaches its \(BC\)-minimum in both
\(B\) and \(C\). For a selected walk, the \(BC\)-minimum is zero, because
height zero is attained in \(C\). Thus a selected walk in the support of the
approximant would attain height zero in
\(B\), and hence in \(AB\), contrary to the defining
property of \(II\).  Therefore
\(P_{II,1}\widetilde\Pi_{BC}=0\), and
\eqref{eq:colored_low_appendix_one_sided_bound} gives
\begin{equation}
\label{eq:colored_low_appendix_II_case1}
    \|\Pi_{BC}P_{II,1}\|\le\varepsilon_k.
\end{equation}

For \(P_{II,2}\), one has
\[
    v\le m<R_0-bk<|B|-bk,
\]
so the low-imbalance approximation on \(AB\) applies. Suppose a selected walk
belongs to the support of this approximant, and let \(\ell<bk\) be its height
at \(A|B\) above the \(AB\)-minimum. Since the minimum height on \(AB\)
is \(z\), the full height at \(A|B\) is \(z+\ell\). Therefore
\[
    r=z+\ell<z+bk\le m+bk<R_0,
\]
which contradicts the condition \(r\ge R_0\).  Hence
\(P_{II,2}\widetilde\Pi_{AB}=0\), and
\eqref{eq:colored_low_appendix_one_sided_bound} gives
\begin{equation}
\label{eq:colored_low_appendix_II_case2}
    \|P_{II,2}\Pi_{AB}\|\le\varepsilon_k.
\end{equation}

For \(P_{II,3}\), the high right-imbalance approximant on \(AB\) forces the
last \(\lfloor k/2\rfloor\) sites of \(B\) to be up-steps, while the high
left-imbalance approximant on \(BC\) forces the first
\(\lfloor k/2\rfloor\) sites of \(B\) to be down-steps. No walk satisfies
both conditions, by
\eqref{eq:colored_low_appendix_forced_overlap}.  Hence
\(\widetilde\Pi_{BC}P_{II,3}\widetilde\Pi_{AB}=0\), and
\eqref{eq:colored_low_appendix_two_sided_bound} gives
\begin{equation}
\label{eq:colored_low_appendix_II_case3}
    \|\Pi_{BC}P_{II,3}\Pi_{AB}\|
    \le2\varepsilon_k.
\end{equation}

For \(P_{II,4}\), use the low-imbalance approximant on \(AB\) and the high
left-imbalance approximant on \(BC\).  Every \(B\)-factor in the former has
the form
\[
    \ket{G^B_{\overleftarrow\omega,\eta}},
    \qquad
    |\omega|<bk.
\]
No walk in its support can begin with the forced down-step prefix: its
length is \(\lfloor k/2\rfloor>bk\) for all sufficiently large \(k\), and
such a prefix would require the same number of unbalanced down-steps at
the left boundary of \(B\), whereas \(|\omega|<bk\). The high
\(BC\)-approximant forces precisely this prefix. Therefore
\(\widetilde\Pi_{BC}P_{II,4}\widetilde\Pi_{AB}=0\), and
\eqref{eq:colored_low_appendix_two_sided_bound} gives
\begin{equation}
\label{eq:colored_low_appendix_II_case4}
    \|\Pi_{BC}P_{II,4}\Pi_{AB}\|
    \le2\varepsilon_k.
\end{equation}

Since \(II=P_{II}\phi_{\alpha,\beta}\), summing the four bounds yields
\begin{equation}
\label{eq:colored_low_appendix_II_conclusion}
    \|\Pi_{BC}II\|
    \le6\varepsilon_k=o(1).
\end{equation}

\subsection{The \texorpdfstring{\(III\)}{III} term}
\label{subsec:colored_low_reduction_III}

We treat \(III\) directly because reflection alone does not preserve the
ordered pair of projectors in the desired estimate.
Let \(P_{III}\) be the diagonal projection onto the walks in the third line
of \eqref{eq:colored_low_three_part_decomposition}.  Write
\[
    \beta=\sigma\beta',
    \qquad
    v:=|\eta|.
\]
Such a walk attains height zero in \(AB\), but not in \(C\).  Its minimum
height on \(C\) is \(|\sigma|\), while its height at the \(B|C\) cut is
\(|\sigma|+v\). This agrees with the \(AB\)-side up-word
\(\sigma\eta\) and the \(C\)-side sector
\((\overleftarrow\eta,\beta')\) in
\eqref{eq:colored_low_three_part_decomposition}.

Let \(\mu\) be the minimum height attained by the restriction to \(BC\).  If
\(h_A\) denotes the height at the \(A|B\) cut, then the left boundary length
of the \(BC\)-sector is
\(r:=h_A-\mu\).  Its right boundary length is \(q-\mu\le q\), with the
corresponding residual suffix of the global color word of the unbalanced
up-steps.
Thus the low-imbalance approximation on \(BC\) applies whenever \(r<R_0\).

Partition \(P_{III}\) into the four mutually orthogonal projections
\begin{align*}
    P_{III,1}
    &: \quad |\sigma|+v<V_0,\quad r<R_0,                      \\
    P_{III,2}
    &: \quad |\sigma|+v<V_0,\quad r\ge R_0,                  \\
    P_{III,3}
    &: \quad |\sigma|+v\ge V_0,\quad r<R_0,                  \\
    P_{III,4}
    &: \quad |\sigma|+v\ge V_0,\quad r\ge R_0.
\end{align*}

For \(P_{III,1}\), use the low-imbalance approximants on both \(AB\) and
\(BC\).  A walk in the support of the \(AB\)-approximant attains height zero
in \(B\), because the \(AB\)-minimum is zero for a \(III\)-walk.
Hence its \(BC\)-minimum is also zero, so \(\mu=0\).  A walk in the support
of the \(BC\)-approximant reaches the \(BC\)-minimum in \(C\).  If it
belonged to the supports of both approximants, it would therefore attain
height zero in \(C\), contradicting the definition of \(III\). Therefore
\(\widetilde\Pi_{BC}P_{III,1}\widetilde\Pi_{AB}=0\), and
\eqref{eq:colored_low_appendix_two_sided_bound} gives
\begin{equation}
\label{eq:colored_low_appendix_III_case1}
    \|\Pi_{BC}P_{III,1}\Pi_{AB}\|
    \le2\varepsilon_k.
\end{equation}

For \(P_{III,2}\), the low-imbalance approximant on \(AB\) attains height
zero in \(B\) and has \(A|B\) interface height \(h_A<bk\).
It follows that \(\mu=0\) and
\[
    r=h_A<bk<R_0,
\]
contrary to the definition of \(P_{III,2}\).  Hence
\(P_{III,2}\widetilde\Pi_{AB}=0\), and
\eqref{eq:colored_low_appendix_one_sided_bound} gives
\begin{equation}
\label{eq:colored_low_appendix_III_case2}
    \|P_{III,2}\Pi_{AB}\|\le\varepsilon_k.
\end{equation}

For \(P_{III,3}\), use the high right-imbalance approximant on \(AB\) and
the low-imbalance approximant on \(BC\).  The former forces the last
\(\lfloor k/2\rfloor\) sites of \(B\) to be up-steps. The latter reaches the
\(BC\)-minimum in \(B\) and has height \(<bk\) above that minimum at the
\(B|C\) cut. These requirements are incompatible, since the forced up-step
suffix gives
\[
    h_{B|C}-\min_B h\ge\lfloor k/2\rfloor>bk
\]
for all sufficiently large \(k\).
Because the low \(BC\)-approximant has
\(\min_B h=\min_{BC}h\), its \(B|C\) interface height above the
\(BC\)-minimum is strictly greater than \(bk\). Therefore
\(\widetilde\Pi_{BC}P_{III,3}\widetilde\Pi_{AB}=0\), and
\eqref{eq:colored_low_appendix_two_sided_bound} gives
\begin{equation}
\label{eq:colored_low_appendix_III_case3}
    \|\Pi_{BC}P_{III,3}\Pi_{AB}\|
    \le2\varepsilon_k.
\end{equation}

For \(P_{III,4}\), the high \(AB\)-approximant forces the last
\(\lfloor k/2\rfloor\) sites of \(B\) to be up-steps and the high
\(BC\)-approximant forces the first \(\lfloor k/2\rfloor\) sites to be
down-steps. Their supports are disjoint by
\eqref{eq:colored_low_appendix_forced_overlap}.  Thus
\(\widetilde\Pi_{BC}P_{III,4}\widetilde\Pi_{AB}=0\), and
\eqref{eq:colored_low_appendix_two_sided_bound} gives
\begin{equation}
\label{eq:colored_low_appendix_III_case4}
    \|\Pi_{BC}P_{III,4}\Pi_{AB}\|
    \le2\varepsilon_k.
\end{equation}

Since \(III=P_{III}\phi_{\alpha,\beta}\), the four cases give
\begin{equation}
\label{eq:colored_low_appendix_III_conclusion}
    \|\Pi_{BC}III\|
    \le7\varepsilon_k=o(1).
\end{equation}

\subsection{Conclusion}
\label{subsec:colored_low_reduction_conclusion}

Combining
\eqref{eq:colored_low_appendix_tail_conclusion},
\eqref{eq:colored_low_appendix_II_conclusion}, and
\eqref{eq:colored_low_appendix_III_conclusion} proves
\eqref{eq:colored_low_appendix_bad_norms}, with, for example,
\[
    \tau_k:=17\varepsilon_k.
\]
The sequence is superpolynomially small, hence \(o(1)\), uniformly in the
sector data. No factor counting the possible ordered color words appears:
each diagonal support projection restricts the calculation to mutually
orthogonal relevant sectors, so
Lemma~\ref{lem:colored_subchain_support_transfer} uses the largest sectorwise
error rather than their sum.

Finally, the four vectors
\[
    I_{\mathrm{low}},
    \quad
    I_{\mathrm{tail}},
    \quad
    II,
    \quad
    III
\]
have mutually disjoint computational-basis supports and norms at most one.
Set \(R:=I_{\mathrm{tail}}+II+III\).  Orthogonality gives
\(\|I_{\mathrm{low}}\|,\|R\|\le1\), while
\eqref{eq:colored_low_appendix_bad_norms} gives
\(\|\Pi_{BC}R\|\le\tau_k\).  Therefore
\[
\begin{aligned}
    \left|
        \bra{\phi_{\alpha,\beta}}\Pi_{BC}
        \ket{\phi_{\alpha,\beta}}
        -
        \bra{I_{\mathrm{low}}}\Pi_{BC}
        \ket{I_{\mathrm{low}}}
    \right|
    &\le
    2\|I_{\mathrm{low}}\|\,\|\Pi_{BC}R\|
    +\|R\|\,\|\Pi_{BC}R\|  \\
    &\le3\tau_k=o(1).
\end{aligned}
\]
This proves
\eqref{eq:colored_low_appendix_matrix_reduction} and completes the proof of
Lemma~\ref{lem:colored_low_reduction}.
\end{proof}

\section*{AI declaration}
The main proof framework and key mathematical ideas were developed by the authors, including the factorization approach for the normalization constants and the barrier strategy for the inductive error bounds.

AI tools were used to explore alternative proof strategies, assist with mathematical derivations and numerical experiments, and improve the exposition of the manuscript. This included  substantial assistance in adapting combinatorial arguments from the spin-1 Motzkin chain to the colored setting, as well as suggestions concerning the Perron–Frobenius analysis of the transfer matrix and the continuity argument for the finite-prefix estimates.

The authors evaluated and verified the AI-assisted mathematical arguments and take full responsibility for the correctness of the proofs, computations, and presentation.

\section*{Acknowledgments}
FW acknowledges support from the National Science Foundation
Grant No. NSF-2533522.
The research of ML is supported by the Deutsche Forschungsgemeinschaft (DFG, German Research Foundation) through the grants TRR 352 – Project-ID 470903074 and FOR 5413 – Project-ID 465199066, as well as by the European Union through ERC Starting Grant MathQuantProp, Grant Agreement 101163620.\footnote{Views and opinions expressed are however those of the authors only and do not necessarily
	reflect those of the European Union or the European Research Council Executive Agency. Neither
	the European Union nor the granting authority can be held responsible for them.}

\bibliographystyle{alpha}
\newcommand{\etalchar}[1]{$^{#1}$}

\end{document}